\documentclass[11pt]{article}
\pdfoutput=1
\usepackage{amsmath,amssymb,epsfig,amsfonts}
\usepackage{graphicx}
\usepackage{float}

\usepackage{subcaption}
\usepackage[usenames, dvipsnames]{color}
\usepackage[colorlinks=true,linkcolor=blue,citecolor=blue,urlcolor=blue]{hyperref}
\usepackage[dvipsnames]{xcolor}
\usepackage{cite}
\usepackage{multirow}
\usepackage{slashed}
\usepackage{verbatim} %
\usepackage{enumitem}
\usepackage{rotating}
\usepackage{xcolor}
\usepackage{multirow}
\usepackage{bm}
\usepackage[normalem]{ulem}
\usepackage{cleveref}
\usepackage{booktabs} 
\usepackage{tikz-cd} 
\usepackage{empheq}

\usepackage{tikz}
\usepackage{diagbox}
\usetikzlibrary{positioning}
\usetikzlibrary{calc}
\usetikzlibrary{decorations.pathreplacing,calligraphy}

\usepackage{xstring}
\usetikzlibrary{decorations.pathmorphing} 
\usetikzlibrary{decorations.markings} 
\usetikzlibrary{arrows} 
\usetikzlibrary{shapes} 
\usetikzlibrary{matrix} 
\usetikzlibrary{positioning} 
\usepackage[english]{babel} 
\usepackage[autostyle]{csquotes}
\usepackage{pifont}
\usetikzlibrary{shapes.multipart}

\tikzset{->-/.style={decoration={
  markings,
  mark=at position .5 with {\arrow{>}}},postaction={decorate}}}

\newcommand{\bea}{\begin{eqnarray}}
\newcommand{\eea}{\end{eqnarray}}
\newcommand{\be}{\begin{equation}}
\newcommand{\ee}{\end{equation}}
\newcommand{\ba}{\begin{aligned}}
\newcommand{\ea}{\end{aligned}}
\newcommand{\bit}{\begin{itemize}}
\newcommand{\eit}{\end{itemize}}
\newcommand{\ben}{\begin{enumerate}}
\newcommand{\een}{\end{enumerate}}

\newcommand{\dd}{\mathop{}\!\mathrm{d}}
\DeclareMathOperator{\vol}{vol}
\newcommand{\bZ}{\mathbb{Z}}
\newcommand{\unit}{\textbf{1}}

\newcommand{\Bsym}{\mathfrak{B}^{\text{sym}}}
\newcommand{\Bphys}{\mathfrak{B}^{\text{phys}}}

\newcommand{\bC}{{\mathbb C}}

\newcommand{\bR}{\mathbb{R}}

\newcommand{\cC}{\mathcal{C}}
\newcommand{\cD}{\mathcal{D}}

\newcommand{\cG}{\mathcal{G}}

\newcommand{\cI}{\mathcal{I}}
\newcommand{\cJ}{\mathcal{J}}

\newcommand{\cN}{\mathcal{N}}

\newcommand{\cQ}{\mathcal{Q}}
\newcommand{\cR}{\mathcal{R}}

\newcommand{\cT}{\mathcal{T}}
\newcommand{\cU}{\mathcal{U}}

\newcommand{\ie}{\begin{equation}\begin{aligned}}
\newcommand{\fe}{\end{aligned}\end{equation}}

\protected\def\[#1\]{\begin{equation}\begin{split}#1\end{split}\end{equation}}

\usepackage{empheq}

\newcommand{\MaxwellFusionSheet}[4]{%
  \begin{scope}[shift={(#1,0)}]
    \colorlet{wallink}{#2!75!black}
    \colorlet{walledge}{#2!81!white}
    \fill[#2!12!white] (0,.173) -- (.042,.296) -- (0,.296) -- cycle;
    \draw[walledge!70!white,line width=.6pt] (0,.173) -- (.042,.296);
    \path[top color=#2!13!white,bottom color=#2!18!white]
      (0,.296) -- (0,.729) -- (.061,.862) -- (.061,.524) -- cycle;
    \draw[walledge,line width=.72pt]
      (0,.173) -- (0,.729) -- (.061,.862) -- (.061,.524);
    \draw[wallink,line width=.95pt] (0,.296) -- (.061,.524);
    \draw[wallink,line width=1.15pt,-stealth] (#3,.677) -- (#4,.677);
  \end{scope}%
}

\newcommand{\MaxwellChargeIntertwining}[4]{%
  \begin{tikzpicture}[x=.94\linewidth,y=.285\linewidth,font=\normalsize,
      inner sep=0pt,outer sep=0pt,line join=round]
    \path[use as bounding box] (0,0) rectangle (1,1);
    \definecolor{sliceedge}{RGB}{178,209,228}
    \definecolor{slicefill}{RGB}{226,239,245}
    \definecolor{chargepurple}{RGB}{132,52,190}
    \foreach \offset in {0,.550} {
      \begin{scope}[shift={(\offset,0)}]
        \draw[fill=slicefill,draw=sliceedge,line width=.35pt]
          (.002,.296) -- (.063,.524) -- (.448,.524) -- (.387,.296) -- cycle;
        \node at (.076,.461) {$\tau$};
        \node at (.360,.461) {$#3$};
        \node at (.076,.365) {$A_L$};
        \node at (.360,.365) {$A_R$};
        \draw[stealth-stealth,line width=.65pt] (.112,.136) -- (.268,.136);
        \node at (.190,.075) {$\varepsilon$};
      \end{scope}
    }
    \MaxwellFusionSheet{.110}{chargepurple}{.010}{.051}
    \MaxwellFusionSheet{.270}{#2}{.010}{.051}
    \node[chargepurple] at (.141,.918) {$\cU_{\boldsymbol{\zeta}}$};
    \node[#2!67!black] at (.301,.918) {$\cD_{#1}$};
    \node at (.206,.461) {$\tau$};
    \node at (.206,.365) {$A_L{+}\zeta_1^{(e)}$};
    \MaxwellFusionSheet{.660}{#2}{.010}{.051}
    \MaxwellFusionSheet{.820}{chargepurple}{.010}{.051}
    \node[#2!67!black] at (.691,.918) {$\cD_{#1}$};
    \node[chargepurple] at (.851,.918) {$\cU_{#1\boldsymbol{\zeta}}$};
    \node at (.756,.461) {$#3$};
    \node at (.756,.365) {$A_R{-}#4$};
    \node at (.500,.565) {$\varepsilon\to0$};
    \draw[blue!40!black,line width=1.35pt] (.478,.457) -- (.522,.457)
                                          (.478,.398) -- (.522,.398);
  \end{tikzpicture}%
}

\usepackage{needspace}
\newif\ifreviewred
\reviewredtrue
\newcommand{\reviewink}{\ifreviewred\color{red}\hypersetup{linkcolor=red,citecolor=red,urlcolor=red}\fi}
\DeclareRobustCommand{\revision}[1]{{\reviewink #1}}

\hypersetup{
  pdftitle={Higher-Form Symmetry Enhancement and Condensation Defects},
  pdfauthor={Fabio Apruzzi, Danilo Bonaccorso, Nicola Dondi}
}

\begin{document}

\baselineskip=18pt  %
\numberwithin{equation}{section}  %
\allowdisplaybreaks  %

\thispagestyle{empty}

\begingroup
\vspace*{\stretch{1}}
\begin{center}
{\Huge Enhanced and Asymptotic Symmetries from Higher Gauging and Condensation Defects
\par}

\vspace*{0.8cm}
Fabio Apruzzi$^{1,2}$,\quad Danilo Bonaccorso$^1$,\quad Nicola Dondi$^{1,2}$

 {\it $^1$ Dipartimento di Fisica e Astronomia ``Galileo Galilei",  Universit\`a degli Studi di Padova}\\
 {\it $^2$ INFN Sezione di Padova, Via F. Marzolo 8, 35131 Padova, Italy}
\end{center}
\vspace*{0.7cm}

\noindent
We study the infinite-dimensional enhancement of continuous
higher-form symmetries from the perspective of higher gauging
and the Symmetry Topological Field Theory (SymTFT).
After classifying the conditions under which conserved
higher-form currents generate enhanced symmetry algebras,
we focus on the construction of the corresponding symmetry
operators.
In four-dimensional Maxwell theory, we obtain these operators
by half-space gauging.
Their realization in the five-dimensional SymTFT reveals
a new mechanism for symmetry enhancement: the fusion of dressed
condensation defects generates the enhanced symmetry operators
and reproduces their centrally extended algebra.
By extending the SymTFT construction to manifolds with
corners, we derive the electric and magnetic asymptotic
symmetry operators of Maxwell theory from the fusion
of condensation defects.
Finally, we investigate under which conditions non-invertible
defects can act unitarily on asymptotic states.
\par
\vspace*{\stretch{2}}
\endgroup
\newpage

\tableofcontents

\begingroup
\section{Introduction}
\label{sec:intro}

The description of global symmetries of a quantum field theory
(QFT) in terms of topological operators gives a geometric
characterization of the charged objects \cite{Gaiotto:2014kfa}.
The generators of a $p$-form symmetry are supported on manifolds
of codimension $p+1$ and act on $p$-dimensional operators by linking.
For instance, in four dimensions the generators of a one-form
symmetry are surfaces. They can link a line, but cannot link a
point. Can we nevertheless use these surfaces to construct
symmetry operators which act on local fields?

One way to obtain an operator of the appropriate dimension is to
gauge the one-form symmetry on a three-manifold, i.e.\ to sum over
networks of symmetry surfaces inside it. This is an example of
\emph{higher gauging}. When this gauging is
allowed, the resulting operator is a \emph{condensation
defect} \cite{RoumpedakisSeifnashriShao:2023,Choi:2022zal}.
A closely related construction consists of gauging a one-form
symmetry on one side of the three-manifold. If the gauged theory
is dual to the original one, the interface defines a duality defect
in a single QFT \cite{Choi:2021kmx}. The two operations are related
by fusion. For example, fusing a duality defect obtained by gauging
a finite one-form symmetry with its orientation reverse produces a
condensation defect \cite{Choi:2021kmx,Choi:2022zal}. This gives a
simple way of constructing non-invertible symmetries. We
refer to \cite{Gomes:2023HigherForm,Schafer-Nameki:2023jdn,
BrennanHong:2023,Bhardwaj:2023kri,LuoWangWang:2023,
Shao:2023gho,Iqbal:2024Lectures,Kaidi:2026Lectures}
for reviews of generalized symmetries and their applications.

For continuous symmetries there is another way of obtaining
codimension-one operators, starting directly from the conserved
currents. Consider four-dimensional Maxwell theory. In infinite
volume the photon can be understood as the Goldstone boson of
the spontaneously broken electric and magnetic one-form symmetries
\cite{Gaiotto:2014kfa,Lake:2018dqm,HofmanIqbal:2018}. In the free
theory the currents of the two symmetries are linear combinations
of the field strength $F$ and its Hodge dual $\ast F$. As shown
in \cite{HofmanIqbal:2018}, this allows one to construct infinitely
many conserved charges on a spatial slice. These charges act on
$F$ itself.

The resulting current algebra is a higher-dimensional analogue of
the Abelian Kac--Moody algebra familiar from two-dimensional
conformal field theory. In two dimensions one can multiply a
holomorphic current by a holomorphic function and integrate it
along a contour. In four dimensions the smearing parameters are
one-forms, and holomorphy is replaced by a duality equation for
their exterior derivatives \cite{HofmanIqbal:2018}. The
representation theory of this algebra was used in
\cite{HofmanVitouladitis:2025} to establish a correspondence
between line operators and states. More generally, pairs of
higher-form symmetries with a mixed anomaly give rise to similar
current algebras in a class of theories which need not be conformal
\cite{Vitouladitis:2026,ArbalestrierPaznokasVitouladitis:2026}.

In this paper we ask how these two constructions of
codimension-one operators are related. In particular,
\emph{can we obtain the exponentials of the Kac--Moody charges
by gauging the higher-form symmetries?}
To see the difficulty, put Maxwell theory on $\bR_t\times S^3$
and consider
the Hilbert space in the absence of charged insertions. In the absence of charged insertions, the electric and
magnetic fluxes through any closed two-surface in $S^3$
vanish, since every such surface is homologically trivial. A sum of products of these closed
symmetry operators would therefore act as a multiple of the
identity on the photon states. It could never shift $F$.

Our answer makes use of the \emph{Symmetry Topological Field Theory}
(SymTFT). In this approach one realizes the $d$-dimensional QFT by
placing a topological field theory in $d+1$ dimensions on an
interval \cite{JiWen:2019,KongEtAl:2020,Gaiotto:2020iye,
Apruzzi:2021nmk,Freed:2022qnc,ChatterjeeWen:2022}.
The topological boundary condition at one end specifies the
symmetry, while the physical boundary condition at the other
end contains the local dynamics. For continuous Abelian symmetries
one can use BF theories \cite{Brennan:2024fgj,Antinucci:2024zjp}.
For a related approach using free gauge fields in the bulk see
\cite{Apruzzi:2024htg}.
More generally, we would like to understand to what
extent infinite-dimensional symmetry algebras can be
described within the SymTFT framework.

In particular, the two one-form symmetries of Maxwell theory and
their mixed anomaly admit a common description in terms of two
real two-form gauge fields in five dimensions
\cite{Antinucci:2024zjp}. The photon itself arises upon imposing a
gapless boundary condition
\cite{Antinucci:2024bcm,Bonetti:2025dvm}.

The important point for us is that even when the spatial slice of
the QFT is closed, the surfaces we sum over in the bulk can
\emph{end} on it. We will weight each surface by a phase which
depends on the integral of a smearing one-form along its boundary.
This phase is one for every closed surface. 
We use this observation to construct the enhanced symmetry
operators by flat higher gauging in the SymTFT. We show that
the fusion of condensation defects with different phase dressing
insertions reproduces both the action of the enhanced charges
on the photon and the central extension of their algebra.
There is a qualification to the sense in which the resulting
operators are topological. We can freely deform their support away from
insertions while keeping the smearing forms fixed on spacetime. However, the resulting operator does not commute with the stress tensor. 
The central result of this paper is the fusion rule
\begin{equation}
 \boxed{\cC_f\cC_0=\cU_f\,,}
 \label{eq:intro-main-result}
\end{equation}
which we derive by flat higher gauging in the SymTFT and by half-space gauging directly on the physical theory.
Here $f$ is a pair of exact differential forms that
specify a shift of the bulk BF gauge fields and,
on the physical boundary, of the conserved higher-form
currents. While $\cC_0$ implements charge conjugation,
$\cC_f$ combines charge conjugation with such a shift.
Their fusion gives the enhanced symmetry operator $\cU_f$.
In Maxwell theory, $f$ encodes a classical electromagnetic
wave that the enhanced symmetry adds to the dynamical
electromagnetic field.

The two smearing one-forms that parametrize this wave
specify the boundary conditions of the gauge fields in half-space
gauging and their linear topological pairing, which we call phase dressings, inserted in the SymTFT. The physical
boundary condition determines which smearings give conserved
charges, while the bulk BF coupling fixes the central extension
of their algebra. Electromagnetic duality preserves both the
conservation condition and the charge algebra.

Which other higher-form symmetries admit such an enhancement?
We consider charges linear in the conserved currents, smeared with
differential forms on closed supports. We find that enhancement
is possible only in codimension one and arises either from a chiral
current or from a pair of currents related by Hodge duality.

If the spatial slice has a boundary, even exact smearing forms
can give rise to nonvanishing charges. In Maxwell theory we construct
a junction of the SymTFT supporting both electric and magnetic corner
charges. Taking the junction to future null infinity, we recover
the asymptotic symmetry operators
\cite{He:2014cra,Strominger:2015bla,HosseinzadehSerajSheikhJabbari:2018}
from the fusion of condensation defects. For the
relation between higher-form symmetries, asymptotic charges and
soft theorems, see \cite{Berean-Dutcher:2025ohp,Tizzano:2026rgr,
BrennanEtAl:2026,BereanDutcherCastetParraMartinez:2026}.
The invertibility of a defect at null infinity can depend on
electromagnetic memory. For instance, gauging charge conjugation
gives a defect which, after normalization, acts as the identity
in the zero-memory sector and vanishes in certain sectors with
nonzero memory.

\paragraph{Plan of the paper.}
In section~\ref{sec:sec2} we classify the local conditions for
symmetry enhancement and review the resulting Kac--Moody algebras.
In section~\ref{sec:sec3} we study the action of electromagnetic
duality defects on the enhanced charges of Maxwell theory and
construct the corresponding symmetry operators by half-space gauging.
In section~\ref{sec:sec4} we derive the fusion rules by flat higher
gauging in the SymTFT and specialize to the Maxwell boundary condition.
In section~\ref{sec:sec5} we construct the corner and asymptotic
charges and discuss the invertibility of defects at null infinity.
\endgroup
We conclude in section~\ref{sec:conclusions}.

\section{Symmetry enhancement}
\label{sec:sec2}

When does a conserved $p$-form current give rise to charges independent
of the ordinary $(p-1)$-form symmetry generators? Although this \emph{symmetry enhancement} is known in the context of Abelian gauge theories \cite{HofmanIqbal:2018,Tizzano:2026rgr}, in this section we provide a systematic derivation which unifies various results already discussed in the literature \cite{HofmanVitouladitis:2025,ArbalestrierPaznokasVitouladitis:2026}. 


Our setup consists of a generic QFT with $U(1)^{(p-1)}$ currents on an oriented manifold $M_d$ with metric $g$ and volume form $\vol_d$. We take the number of timelike directions $t=0$ in Euclidean signature and $t=1$ in
Lorentzian signature with $(-,+,\ldots,+)$. The metric induces the bilinear pairing for $p$-forms
\begin{equation}
\langle \alpha_p,\beta_p\rangle
=\frac{1}{p!}\alpha_{\mu_1\ldots\mu_p}\beta^{\mu_1\ldots\mu_p}\, .
\end{equation}
In our convention, with respect to this bilinear product $p$-forms satisfy
\begin{equation}
\alpha_p\wedge\ast\beta_p=\langle\alpha_p,\beta_p\rangle\,\vol_{d},\qquad
\ast^2\alpha_p=(-1)^{p(d-p)+t}\alpha_p,\qquad
\langle\ast\alpha_p,\ast\beta_p\rangle=(-1)^t\langle\alpha_p,\beta_p\rangle .
\end{equation}
Conservation is expressed as $\dd \ast j_p = 0$. Currents are hermitian operators in Lorentzian signature, $j_p^\dagger=j_p$. On a Euclidean product $\bR_\tau\times\Sigma_{d-1}$, Hermitian
conjugation includes the Euclidean time reflection $\cT:\tau\mapsto-\tau$.
Thus hermiticity reads $j_p^\dagger=\cT^*j_p$ and
$(\ast j_p)^\dagger=-\cT^*(\ast j_p)$, since $\cT$ reverses orientation.
For a closed $(d-p)$-cycle we define conserved charges as
\begin{equation}
Q(\Sigma_{d-p}):=\int_{\Sigma_{d-p}}\ast j_p\, , \quad Q(\Sigma_{d-p})^\dagger = - Q(\cT(\Sigma_{d-p}))
\end{equation}
in Euclidean signature \footnote{
More generally, a Riemannian manifold need not admit a reflection
isometry. However, it always possess the map $\cR:M_d\to\overline M_d$ which acts as identity on the base manifold, but reverses orientation. For the relation to Wick rotation see Appendix A of \cite{Freed:2000}. In this case, the hermiticity formulas read
\begin{equation}
j_p|_{M_d}^\dagger = \cR^* j_p|_{\overline{M}_d} , \quad (\ast j_p)_{M_d}^\dagger = - \cR^* (* j_p|_{\overline{M}_d}), \quad Q_{M_d}(\Sigma_{d-p})^\dagger = - Q_{\overline{M}_d}(\Sigma_{d-p})
\label{eq:hermitian-duality}
\end{equation}
}

\subsection{Enhancement with a single current}
\label{sec:single-current-enhancement}

Let us start by assuming $j_p$ to be the only conserved current of the theory with $1\leq p<d$. The mechanism of symmetry enhancement we focus on in this work consists of taking an arbitrary $k$-form $\Xi_k\in\Omega^k(M_d,\bC)$\footnote{This is a classical form and \emph{not} a QFT operator. We consider $\bC$-forms, for which hermiticity conditions involve their complex conjugate. Depending on the signature, these can be restricted to purely real or imaginary.} with $0\leq k<p$, and using it to smear the current $j_p$ on lower-codimension surfaces:
\begin{equation}
\cJ_\Xi:=\Xi_k\wedge\ast j_p,\qquad
\cQ_\Xi(\Sigma):=\int_\Sigma \cJ_\Xi \, .
\label{eq:wedged-charge}
\end{equation}
Here $\Sigma$ is a compact oriented support of dimension $q=d-p+k$,
unless stated otherwise. We first determine when
\eqref{eq:wedged-charge} is invariant under smooth deformations of $\Sigma$.

Take $\partial\Sigma=\emptyset$ and
$\Sigma\subset\operatorname{int}(M_d)$. Keeping $\Xi_k$ fixed,
deform $\Sigma$ infinitesimally along a vector field $X$ such that no insertions are crossed.
Cartan's formula and Stokes' theorem give the charge variation
\[
\delta_X \cQ_\Xi(\Sigma)
=\int_\Sigma\iota_X\dd \cJ_\Xi  .
\]
As $X$ is arbitrary, invariance for all such deformations is
equivalent to the bulk operator identity $\dd \cJ_\Xi=\dd\Xi_k\wedge\ast j_p=0$. Taking $\Xi_k$ to be closed, $\dd\Xi_k=0$ on
$M_d$, is a possibility, but yields only the original $U(1)^{(p-1)}$-charges. Indeed, for $\Xi_k=\dd\lambda_{k-1}$ with $k\geq1$ one has
\begin{equation}
\cQ_{\dd\lambda}(\Sigma)
=\int_\Sigma\dd\bigl(\lambda_{k-1}\wedge\ast j_p\bigr)=0 .
\end{equation}
Thus the new family of charges depends on the closed parameter only through
$[\Xi_k]\in H^k(M_d;\bC)$. To evaluate it on any $\Sigma$, let $\Gamma$ be
a $(d-p)$-cycle with complex coefficients on $\Sigma$ Poincar\'e dual to
$[\Xi_k|_\Sigma]\in H^k(\Sigma;\bC)$. Extending $Q$ by linearity and
placing the dual form last gives
\begin{equation}
\cQ_{[\Xi]}(\Sigma)=(-1)^{k(d-p)}Q(\Gamma).
\label{eq:reduction-on-closed-support}
\end{equation}
A nonzero class can still give zero charge, but these are just the original $U(1)^{(p-1)}$ charges. An independent topological
charge therefore must have $\dd\Xi_k\neq 0$. The conservation condition can equivalently be written as
\begin{equation}\label{eq:condition_conservation}
\dd \cJ_\Xi = 0 \quad \iff \quad \langle \lambda_{p-k-1} \wedge \dd \Xi_k, j_p \rangle = 0 \quad \forall \lambda_{p-k-1} \in \Omega^{p-k-1}(M_d) \, .
\end{equation}
By nondegeneracy of the wedge pairing, wherever $\dd\Xi_k\ne0$, one can choose $\lambda_{p-k-1}$ so that
$\lambda_{p-k-1}\wedge\dd\Xi_k\ne0$, and thus \eqref{eq:condition_conservation}
corresponds to linear relations among components of $j_p$.
It is straightforward to classify such algebraic relations invariant under $G=SO(d)$ or
$SO^+(1,d-1)$, with constant coefficients \footnote{This is a statement about the QFT operator $j_p$, and thus must hold throughout $M_d$ respecting local rotational invariance.}.
A nonzero current can satisfy them only if the representation
of $G$ on complex $p$-forms is reducible. This occurs
only in middle degree, where $\Lambda^p$ splits into two inequivalent
irreducible Hodge eigenspaces. The current must therefore have definite chirality,
\begin{equation}
d=2p,\qquad \ast j_p=\eta j_p,\qquad \eta^2=(-1)^{p+t}.
\end{equation}
For such a current, \eqref{eq:condition_conservation} implies
\begin{equation}
\ast (\lambda_{p-k-1} \wedge \dd \Xi_k ) = (-1)^{p+1} \eta \lambda_{p-k-1} \wedge \dd \Xi_k \quad \forall \lambda_{p-k-1} \in \Omega^{p-k-1}(M_d) \, .
\end{equation}
Choose $\lambda_{p-k-1}$ to be a wedge product of distinct elements of an
orthonormal coframe. Every nonzero component of
$\lambda_{p-k-1}\wedge\dd\Xi_k$ contains all the indices of $\lambda$,
whereas its Hodge dual contains none of them. For $p-k-1>0$ the two
forms must therefore vanish. Varying $\lambda$ gives back the trivial solution $\dd\Xi_k=0$, a nonclosed parameter then requires $k=p-1$, or equivalently $q=d-1$,
and obeys
\begin{equation}\label{eq:one_current_parameters}
\ast \dd \Xi_{p-1} = (-1)^{p+1} \eta \dd \Xi_{p-1} \, .
\end{equation}
Thus {\ifreviewred\color{blue}\fi a} middle-dimensional current can be enhanced to generate an infinite-dimensional $0$-form symmetry, since \eqref{eq:one_current_parameters} has infinitely many local solutions. A further constraint on dimensionality comes from Hermiticity. The Hermitian conjugate of a self-dual current with chirality $\eta$ is a self-dual current with chirality $\bar{\eta} = (-1)^{t+1} \eta$. By consistency, we must have
$1=|\eta|^2=(-1)^{t+1}\eta^2=(-1)^{p+1}$.
Thus $p$ is odd and $d=4n+2$ in both signatures with $n\in \bZ_{\geq 0}$.
Then, \eqref{eq:one_current_parameters} reduces to
$\ast\dd\Xi_{p-1}=\eta\,\dd\Xi_{p-1}$.
In Lorentzian signature $\eta=\pm1$ and $\Xi_{p-1}$ can be taken to be real.
In Euclidean signature $\eta=\pm i$, so no nonclosed solution is real.
 
One should notice that \eqref{eq:one_current_parameters} is a local equation, and there can be global obstruction to the existence of nonclosed solutions. Since any solution satisfies $\dd\ast\dd\Xi_{p-1}=0$,
$\dd\Xi_{p-1}$ is both exact and co-closed. On a compact Riemannian
manifold the Hermitian inner product
\begin{equation}
(\alpha_p,\beta_p)=\int_{M_d}\overline{\alpha_p}\wedge\ast\beta_p
\end{equation}
is positive definite, thus by Stokes' one has
\begin{equation}
\|\dd\Xi_{p-1}\|^2
=\int_{\partial M_d}\overline{\Xi_{p-1}}\wedge\ast\dd\Xi_{p-1}.
\end{equation}
If $\partial M_d=\emptyset$ then $\dd \Xi_{p-1} = 0$ is the only possibility. Similarly, if $\partial M_d \neq \emptyset$, the boundary values of $\Xi_k$ must be such that this integral is non-vanishing. On noncompact manifolds one must
also account for a similar contribution at infinity. In Lorentzian signature
the pairing is indefinite, so the same argument gives no such obstruction.

Subject to the global obstructions discussed above, a single
current $j_p$ can give rise to infinitely many $0$-form charges only
if $d=2p=4n+2$ and $\ast j_p=\eta j_p$. Conservation then gives
$\eta\,\dd j_p=\dd\ast j_p=0$, so that locally
\[
j_p=\dd B_{p-1},\qquad \ast\dd B_{p-1}=\eta\,\dd B_{p-1}.
\]
In Lorentzian signature these are the equations of a chiral boson
in $d=2$ or a chiral $(p-1)$-form gauge field in $d>2$, such as the
chiral two-form in $d=6$ \cite{MezincescuTownsend:2022}.
In the latter case the freedom to choose a local primitive of $j_p$
is precisely the gauge freedom $B_{p-1}\mapsto B_{p-1}+\dd\Lambda_{p-2}$.
In Minkowski space with $d>2$, the same equations imply $\Box j_p=0$.
Under the Wightman axioms the correlators of $j_p$ are therefore
Gaussian (see Appendix C of \cite{BenedettiCasiniMagan:2023} and,
for CFTs, \cite{FriedanKeller:2016}). Lorentz covariance and
chirality fix the two-point function up to normalization.
This uniquely fixes the local correlators of $j_p$ to be those of
the field strength of a free chiral $(p-1)$-form.

\subsection{Enhancement with multiple currents}
\label{sec:multiple-currents}

For finitely many conserved bulk currents, the charge on a closed
support $\Sigma_q$ with $1\leq q<d$ generalizes \eqref{eq:wedged-charge} to
\begin{equation}
\cQ_\Xi(\Sigma_q):=\int_{\Sigma_q}\cJ_\Xi,\qquad
\cJ_\Xi:=\sum_a\Xi^{(a)}_{k_a}\wedge\ast j^{(a)}_{p_a},\qquad
k_a=q+p_a-d .
\label{eq:multiple-current-degrees}
\end{equation}
The sum runs over $a$ with $d-q\leq p_a<d$. As in
section~\ref{sec:single-current-enhancement}, the charge is topological
on every closed bulk support if and only if
\begin{equation}
\dd \cJ_\Xi=\sum_a\dd\Xi^{(a)}\wedge\ast j^{(a)}=0 .
\label{eq:multiple-current-closure}
\end{equation}
Since $p_a-k_a-1=d-q-1$ for all $a$, the analogue of
\eqref{eq:condition_conservation} uses the same test form in every term,
\begin{equation}
\sum_a\langle\lambda\wedge\dd\Xi^{(a)},j^{(a)}\rangle=0
\qquad\forall\,\lambda\in\Omega^{d-q-1}(M_d).
\label{eq:multiple-current-pairing}
\end{equation}
If the current components are jointly independent, varying $\lambda$
forces $\dd\Xi^{(a)}=0$ for every $a$ and \eqref{eq:reduction-on-closed-support}
applies term by term. Enhancement therefore requires a linear relation
among current components, which can now mix different currents.

As in section~\ref{sec:single-current-enhancement}, we require covariance
under $G$, which acts trivially on the current labels.
Only equivalent irreducible components can mix. By the decomposition
of exterior powers and Schur's lemma
\cite{AleskerBernigSchuster:2011,Meinrenken:LieGroups}, the identity
and the Hodge star generate all intertwiners between exterior powers.
After removing linear dependencies within each degree, it therefore
suffices to consider relations of the form
\begin{equation}
\sum_{a:p_a=d-p} c_a\,j^{(a)}
=(-i)^{1-t}\ast \sum_{b:p_b=p} c'_b\,j^{(b)},
\qquad 2p\leq d .
\label{eq:multiple-current-relations}
\end{equation}
with real constants $c_a,c'_b$.\footnote{We normalize the currents over
$\bR$ so that the duality relations below have unit coefficient. For
compact symmetries this choice need not preserve the charge lattice.
In an integral basis a dual pair may instead satisfy
$j^{(1)}_{d-p}=c(-i)^{1-t}\ast j^{(2)}_p$ with a nonzero real constant
$c$, and several pairs may mix. The auxiliary forms transform in the
dual representation, so the local classification is unaffected. See section~\ref{sec:enhanced-charge-algebras}.}
The phase $(-i)^{1-t}$ implements
\eqref{eq:hermitian-duality} up to a real normalization.
For $2p<d$, a real change of basis in each degree reduces
\eqref{eq:multiple-current-relations} to independent pairs of the form
\begin{equation}
j^{(1)}_{d-p} = (-i)^{1-t}\ast j^{(2)}_p \, .
\label{eq:single-dual-pair}
\end{equation}
For $2p=d$, the real linear combinations of Hermitian currents whose
duals under $(-i)^{1-t}\ast$ lie in the same real span form a subspace
preserved by this map. Since $((-i)^{1-t}\ast)^2=(-1)^{p+1}$, a real
change of basis within this subspace gives
\[
\begin{cases}
\ast j_p=\pm i^{1-t}j_p, & d=4n+2,\\[4pt]
j^{(1)}_p=(-i)^{1-t}\ast j^{(2)}_p, & d=4n.
\end{cases}
\]
The first case reduces to the single-current classification carried out in
section~\ref{sec:single-current-enhancement}. In the second case, each
pair splits upon complexification into two currents of opposite
chirality exchanged by Hermitian conjugation \cite{HofmanVitouladitis:2025},
\[
j_p^\pm=j^{(2)}_p\mp i j^{(1)}_p,\qquad
(-i)^{1-t}\ast j_p^\pm=\pm i j_p^\pm.
\]
For any dual pair, the same argument used to derive
\eqref{eq:one_current_parameters} gives
\begin{equation}
\boxed{q=d-1,\qquad
\dd\Xi^{(1)}_{d-p-1}=(-i)^{1-t}\ast\dd\Xi^{(2)}_{p-1}.}
\label{eq:dual-pair-closure}
\end{equation}
In Euclidean signature the two parameters cannot both be real unless
they are closed.
Since both derivatives are exact and co-closed, the global obstructions
discussed in section~\ref{sec:single-current-enhancement} also apply to
the existence of nonclosed parameters $\Xi^{(1)}$ and $\Xi^{(2)}$.

\begin{table}[H]
\centering
\small
\setlength{\arraycolsep}{3pt}
\renewcommand{\arraystretch}{1.4}
\(\begin{array}{@{}c|ccc|cc@{}}
d & (p,p') & q & \text{Parameter relation} & \text{Lorentzian} & \text{Euclidean} \\ \hline
4n+2\; (n\geq 0) & (d/2,\text{---}) & d-1
& \ast\dd\Xi_{p-1}=\eta\,\dd\Xi_{p-1}
& \bR & \bC \\ \hline
4n\; (n\geq 1) & (d/2,d/2) & d-1
& \dd\Xi^{(1)}_{p-1}=(-i)^{1-t}\ast\dd\Xi^{(2)}_{p-1}
& (\bR,\bR) & (\bR,i\bR) \\ \hline
d\geq 3 & (p,d-p) & d-1
& \dd\Xi^{(1)}_{d-p-1}=(-i)^{1-t}\ast\dd\Xi^{(2)}_{p-1}
& (\bR,\bR) & (\bR,i\bR)
\end{array}\)
\par\medskip
\begin{minipage}{\linewidth}
\footnotesize
The entry $(p,\text{---})$ denotes a single chiral current
$\ast j_p=\eta j_p$ with $\eta=\pm i^{1-t}$, and $(p,p')$ denotes a dual pair
$j^{(1)}_{p'}=(-i)^{1-t}\ast j^{(2)}_p$.
The single Euclidean parameter cannot be real. For a pair, the entries
of $(\bR,i\bR)$ can be interchanged. In the chiral basis $j_p^\pm$ for
$d=4n$, a nonclosed chiral parameter can be real only in Euclidean signature.
Outside the cases listed, after removing redundant currents, each parameter
must be closed. Closed parameters can be taken real in either signature.
\end{minipage}
\caption{Local classification of enhanced charges built from Hermitian
currents. In the last row, $1\leq p<d/2$. The last two columns give
reality choices for nonclosed parameters.}
\label{tab:bulk-current-classification}
\end{table}

For the dual pair \eqref{eq:single-dual-pair}, let $F_p:=j^{(2)}_p$,
so that $j^{(1)}_{d-p}=(-i)^{1-t}\ast F_p$. Conservation of $j^{(1)}_{d-p}$ and
$j^{(2)}_p$ gives, respectively,
\[
\dd F_p=0,\qquad \dd\ast F_p=0 .
\]
Locally $F_p=\dd A_{p-1}$, so these are the Bianchi identity and the
equation of motion of source-free Maxwell theory for a $(p-1)$-form
potential \cite{HsiehTachikawaYonekura:2022}.
By \eqref{eq:dual-pair-closure}, the parameter $\Xi^{(2)}_{p-1}$
satisfies the same Maxwell equation as $A_{p-1}$.

\subsection{Kac--Moody algebras of enhanced charges}
\label{sec:enhanced-charge-algebras}

Having classified the enhanced charges in
table~\ref{tab:bulk-current-classification}, we now turn to their
algebra. For a single Maxwell field, this was derived in
\cite{HofmanVitouladitis:2025} for $d=2p$ and in
\cite{ArbalestrierPaznokasVitouladitis:2026} for arbitrary
complementary degrees. In those works, it was shown that enhanced charges commute up to a central term which is fixed by the 't Hooft anomalies of the
ordinary higher-form symmetries \cite{Vitouladitis:2026}.
For completeness, we report the resulting algebras in Minkowski signature. On a spacelike hypersurface $\Sigma$ the charges read
\begin{equation}
\cQ_\Xi=
\begin{cases}
\displaystyle\int_\Sigma \Xi_{p-1}\wedge\ast J_p
& \text{chiral current},\\[8pt]
\displaystyle\int_\Sigma\bigl(
\Xi_{p-1}\wedge\ast J_p+
\widehat\Xi_{d-p-1}\wedge\ast\widehat J_{d-p}\bigr)
& \text{dual pair}.
\end{cases}
\label{eq:enhanced-current-smearing}
\end{equation}
with real smearing forms $\Xi$. For a chiral current $\Xi_{p-1}$ satisfies \eqref{eq:one_current_parameters}, while for {\ifreviewred\color{blue}\fi a} dual pair of currents one has
\begin{equation}
\widehat J_{d-p}=\ast J_p,\qquad
\dd\widehat\Xi_{d-p-1}=\ast\dd\Xi_{p-1}.
\label{eq:paired-basis}
\end{equation}
We couple $J_p$ to a background $A_p$ through
$\int_{M_d} A_p\wedge\ast J_p$, with $H_{p+1}=\dd A_p$ locally, and, for a dual pair, couple $\widehat J_{d-p}$ to $\widehat A_{d-p}$
with $\widehat H_{d-p+1}=\dd\widehat A_{d-p}$ locally. For $d=2p=4n+2$ and $\ast J_p=\eta J_p$ with $\eta=\pm1$,
the anomaly polynomial and the commutator of enhanced charges that follow are
\begin{align}
I_{d+2}&=\frac{\kappa}{4\pi}\,H_{p+1}\wedge H_{p+1}\,,
\label{eq:chiral-anomaly-polynomial}\\
\bigl[\cQ_\Xi,\cQ_{\Xi'}\bigr]
&=-\frac{i\kappa}{2\pi}\int_\Sigma\Xi_{p-1}\wedge\dd\Xi'_{p-1}\,.
\label{eq:chiral-anomaly-bracket}
\end{align}
For a dual pair of currents with a mixed anomaly instead we have, for any $2p\leq d$,
\begin{align}
I_{d+2}&=\frac{\kappa}{2\pi}\,H_{p+1}\wedge\widehat H_{d-p+1}\,,
\label{eq:dual-pair-anomaly-polynomial}\\
\bigl[\cQ_\Xi,\cQ_{\Xi'}\bigr]
&=\frac{i(-1)^p\kappa}{2\pi}\int_\Sigma\bigl(
\Xi_{p-1}\wedge\dd\widehat\Xi'_{d-p-1}
-\Xi'_{p-1}\wedge\dd\widehat\Xi_{d-p-1}\bigr)\,.
\label{eq:dual-pair-anomaly-bracket}
\end{align}
In both cases the central term vanishes by Stokes' theorem if the smearing forms of either charge are closed. Thus the ordinary charges lie in the center of this Kac-Moody-like algebra, while charges with nonclosed smearings can have a
nontrivial commutator. We will recover \eqref{eq:dual-pair-anomaly-bracket}
from the BF action \eqref{eq:bf-action} by computing the boundary
charge algebra \eqref{eq:bf-pairing}. Notice that when multiple currents are present, for $2p<d$ the mixed anomaly matrix in the basis \eqref{eq:paired-basis}
is symmetric, as follows from the two-point functions of the
$J_p^{(i)}$ \cite{BenedettiCasiniMagan:2023,ArbalestrierPaznokasVitouladitis:2026}.
In middle degree the Hodge star preserves the anomaly pairing
\cite{HsiehTachikawaYonekura:2022}. As a consequence, we can choose a real
basis of currents preserving the duality relations in which the algebra splits
into mutually commuting copies of \eqref{eq:chiral-anomaly-bracket}
and \eqref{eq:dual-pair-anomaly-bracket}.\footnote{For compact
symmetries this change of basis need not preserve the charge lattice.}
\par

\section{Condensation defects and enhanced charges in \texorpdfstring{$\text{Maxwell}_4$}{Maxwell 4}}
\label{sec:sec3}

In section~\ref{sec:sec2} we reviewed how enhanced charges appear in Maxwell theory and self-dual gauge theory in various dimensions. In this section we focus on $d=4$ Maxwell theory with non-zero $\theta$-angle and show that the enhanced symmetry operator $\cU_{\boldsymbol{\zeta}}$ is obtained by
fusing a decorated charge-conjugation defect $\cC_{\boldsymbol{\zeta}}$
with the ordinary charge-conjugation defect $\cC$. In section~\ref{sec:sec4}
we generalize this construction using a bulk SymTFT construction of these charges.

\subsection{Recap on Maxwell duality and duality defects}
\label{sec:maxwell-duality}

We consider Maxwell theory for a $U(1)$ one-form connection $A$ on an oriented spin four-manifold  $M_4$
of signature $(-+++)$ \footnote{Compared with the previous section, we suppress form indexes here.}. Its curvature $F$ has quantized periods in $2\pi\bZ$, and the Lorentzian action in our convention reads
\begin{equation}
S_{\mathrm{Maxwell}}[F;\tau]=-\frac{1}{2e^2}\int_{M_4}F\wedge\ast F
-\frac{\theta}{8\pi^2}\int_{M_4}F\wedge F,\qquad
\tau=\frac{\theta}{2\pi}+\frac{2\pi i}{e^2}\,,
\end{equation}
exponentiated as $e^{i S}$ in path integrals. The currents of the $U(1)_e^{(1)}\times U(1)_m^{(1)}$ symmetries are
\[
J_e=\frac{1}{e^2}F-\frac{\theta}{4\pi^2}\ast F,\qquad
J_m=-\frac{1}{2\pi}\ast F .
\]
In the conventions of \eqref{eq:paired-basis}, we have
\[
 J_2=J_m,\qquad
 \widehat J_2=\ast J_m=
 \frac{J_e-\operatorname{Re}\tau\,J_m}{\operatorname{Im}\tau}.
\]
It is well known that equations of motion and Bianchi identity $\dd\ast J_e=\dd\ast J_m=0$
admit an $SL(2,\bR)$ action on the currents and coupling, and subgroup
preserving the Wilson--'t Hooft charge lattice is $SL(2,\bZ)$, the
duality group on spin manifolds \cite{Witten:1995gf}. This duality group can be realized in term of topological defects in the theory, as we will now briefly review. 

\paragraph{Duality walls.} Write $M_4=M_L\sqcup_{\Sigma_3}M_R$, with $\Sigma_3=\partial M_L=-\partial M_R$ spacelike.
We write $\cD_g[A_R,A_L]$ for the kernel of an interface from the
theory on $M_L$ to the one on $M_R$, inserted in path integrals as 
\begin{equation}
\int \cD A_L \cD A_R \, e^{i S_{\rm Maxwell}[F_L ; \tau_L]} \cD_g[A_R,A_L]  e^{i S_{\rm Maxwell}[F_R ; \tau_R]}  \, ,
\end{equation}
which implement the $g \in \text{SL}(2,\bR)$ duality via gluing conditions on currents:
\begin{equation}
\boxed{\quad
\begin{pmatrix}J_{e,R}\\J_{m,R}\end{pmatrix}
=g\begin{pmatrix}J_{e,L}\\J_{m,L}\end{pmatrix},\qquad
\tau_R=g\cdot\tau_L=\frac{a\tau_L+b}{c\tau_L+d}
\quad}
\qquad g=\begin{pmatrix}a&b\\c&d\end{pmatrix}.
\label{eq:maxwell-gluing}
\end{equation}
We can take the standard set of generators for $SL(2,\bR)$:
\begin{equation}
S=\begin{pmatrix}0&-1\\1&0\end{pmatrix},\qquad
T=\begin{pmatrix}1&1\\0&1\end{pmatrix},\qquad
G_\lambda=\begin{pmatrix}\lambda&0\\0&\lambda^{-1}\end{pmatrix},
\qquad \lambda>0 ,
\end{equation}
where $S,T$ generate $SL(2,\bZ)$. The corresponding kernels are the level-one
BF and Chern--Simons couplings \cite{Kapustin:2009av,vandeHeisteeg:2026xry}
\begin{align}
\cD_S[A_R,A_L]&=\exp\left[\frac{i}{2\pi}\int_{\Sigma_3}A_L\wedge F_R\right],
\label{eq:S-kernel}\\*
\cD_T[A_R,A_L]&=\delta[A_R-A_L]\,
\exp\left[-\frac{i}{4\pi}\int_{\Sigma_3}A_R\wedge F_R\right].
\label{eq:T-kernel}
\end{align}
We write the phases in local potentials and understand the delta
function as equality of connections up to gauge, including holonomies. Equivalently, to define these defects, one can gauge the trivial electric subgroup $\bZ_1^e$
for $S$ or the trivial magnetic subgroup $\bZ_1^m$ with discrete torsion
for $T$ on half space \cite{Paznokas:2025auw}, similarly to how $T$-duality is realized in the compact boson \cite{Argurio:2024ewp}. Following the half-space gauging construction of
\cite{Choi:2021kmx,Kaidi:2022cpf}, and its generalization
to rational electromagnetic duality interfaces
\cite{Apruzzi:2025byj}, we leave the action on $M_L$
unchanged, and the $M_R$ actions read
\begin{align}
S^R_S&=S_{\mathrm{Maxwell}}^R[F-\Phi_2;\tau_L]
+\frac{1}{2\pi}\int_{M_R}\Phi_2\wedge\dd\Psi_1\,,
\label{eq:S-half-space}\\*
S^R_T&=S_{\mathrm{Maxwell}}^R[F;\tau_L]
+\frac{1}{2\pi}\int_{M_R}\Phi_2\wedge
\Big(\dd\Psi_1-F+\frac12\Phi_2\Big)\,.
\label{eq:T-half-space}
\end{align}
In both cases we
trivialize the two-form gauge field $\Phi_2$ on $\Sigma_3$ and leave the multiplier $\Psi_1$, a $U(1)$ connection, free there. Set $A_R=-\Psi_1$ in \eqref{eq:S-half-space} and
$A_R=A$, $a=\Psi_1-A_R$ in \eqref{eq:T-half-space}.
Integrating out $\Phi_2$ gives $S_{\mathrm{Maxwell}}^R[F_R;\tau_R]$
plus the respective boundary terms
\[
\begin{aligned}
-\frac{1}{2\pi}\int_{M_R}F\wedge F_R
&=\frac{1}{2\pi}\int_{\Sigma_3}A_L\wedge F_R\,,\\
\frac{1}{4\pi}\int_{M_R}(F_R\wedge F_R-\dd a\wedge\dd a)
&=\frac{1}{4\pi}\int_{\Sigma_3}(a\wedge\dd a-A_R\wedge F_R)\,.
\end{aligned}
\]
The first gives \eqref{eq:S-kernel}. For $T$, continuity of $A$ gives
the delta function in \eqref{eq:T-kernel}, while $a$ contributes a
decoupled $U(1)_1$ Chern--Simons factor.

\paragraph{Rescalings $G_\lambda$.}
For $\lambda=M/N$ with $M,N$ positive and coprime, gauging
$\bZ_N^e\times\bZ_M^m$ without discrete torsion sends
$\tau_L$ to $\lambda^2\tau_L$ (see Appendix A of \cite{Niro:2022ctq}).
Composing the two elementary gauging interfaces of
\cite{Cordova:2023ent,Apruzzi:2025byj} gives
\begin{equation}
\cD_{G_{M/N}}[A_R,A_L]
=\int\mathcal D a_1\,\exp\left[\frac{i}{2\pi}\int_{\Sigma_3}
a_1\wedge(N F_L-M F_R)\right] \, ,
\label{eq:maxwell-rational-wall}
\end{equation}
with the compact multiplier $a_1$ imposing $N A_L\simeq M A_R$,
including the flat component of the connections. To discuss the local
gluing for real $\lambda>0$, consider instead the curvature kernel
\begin{equation}
\cD_{G_\lambda}[A_R,A_L]
=\int\mathcal D a_1\,\exp\left[\frac{i}{2\pi}\int_{\Sigma_3}
a_1\wedge(F_L-\lambda F_R)\right].
\label{eq:maxwell-real-wall}
\end{equation}
Motivated by the noncompact edge modes of
\cite{Arbalestrier:2025jsg}, we take $a_1$ in \eqref{eq:maxwell-real-wall}
to be a real one-form. We use this kernel only in the sector
$[\ast J_e]=[\ast J_m]=0$ on both sides, omitting torsion and flat
holonomies. The closed modes of $a_1$ then decouple. Varying the total
action gives
\[
F_L=\lambda F_R\,,\qquad \ast J_{e,R}=\lambda\ast J_{e,L}\,,
\]
which are the gluing conditions \eqref{eq:maxwell-gluing} for
$G_\lambda$ with $\tau_R=\lambda^2\tau_L$.

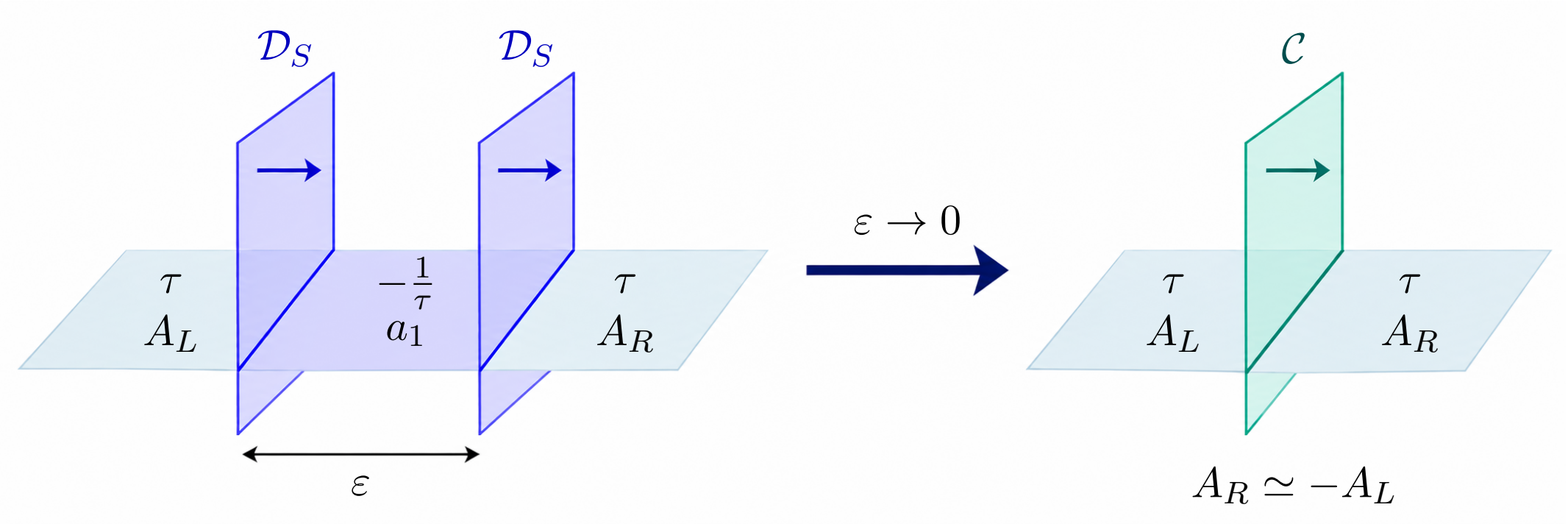
\begin{figure}[H]
\centering
\begin{tikzpicture}[font=\normalsize]
\node[anchor=south west,inner sep=0pt,outer sep=0pt] (walls) at (0,0)
  {\includegraphics[width=.90\linewidth]{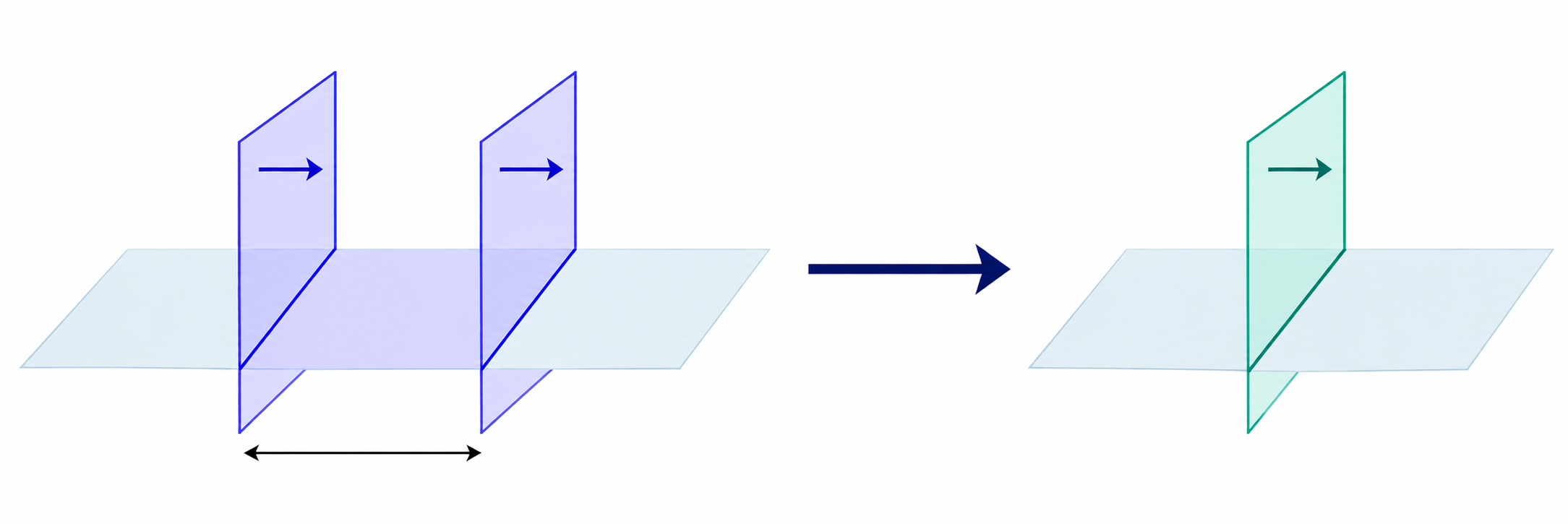}};
\begin{scope}[x={(walls.south east)},y={(walls.north west)}]
  \foreach \pos in {0.183,0.337}
    \node[blue!75!black] at (\pos,0.910) {$\mathcal D_S$};
  \node[teal!60!black] at (0.827,0.910) {$\mathcal C$};
  \foreach \leftpos/\rightpos in {0.110/0.400,0.750/0.901} {
    \node at (\leftpos,0.461) {$\tau$};
    \node at (\rightpos,0.461) {$\tau$};
    \node at (\leftpos,0.365) {$A_L$};
    \node at (\rightpos,0.365) {$A_R$};
  }
  \node at (0.260,0.461) {$-\frac{1}{\tau}$};
  \node at (0.260,0.365) {$a_1$};
  \node at (0.231,0.075) {$\varepsilon$};
  \node at (0.580,0.582) {$\varepsilon\to0$};
  \node at (0.827,0.075) {$A_R\simeq-A_L$};
\end{scope}
\end{tikzpicture}
\caption{Fusion of two equally oriented $S$ walls. As $\varepsilon\to0$,
the intermediate connection $a_1$ imposes $A_R\simeq-A_L$.}
\label{fig:charge-conjugation-fusion}
\end{figure}

\paragraph{Charge conjugation.}
Orientation reversal gives the inverse of each of the $S$ and $T$
walls \cite{vandeHeisteeg:2026xry}. For two equally oriented $S$ walls, shown in figure~\ref{fig:charge-conjugation-fusion},
integrating over the intermediate connection $a_1$ gives
\begin{equation}
(\cD_S^2)[A_R,A_L]=
\int\mathcal D a_1\,\exp\left[\frac{i}{2\pi}\int_{\Sigma_3}
a_1\wedge(F_L+F_R)\right]
=\delta[A_R+A_L]\equiv\cC[A_R,A_L].
\label{eq:maxwell-cc}
\end{equation}
The integral over fluctuations sets $F_R=-F_L$, and the sum over bundles
fixes the flat part of $A_R+A_L$. Thus $\cC$ implements $S^2=-I_2$
at fixed $\tau$ and $\cC^2=\unit$.

\Needspace{8\baselineskip}
\subsection{Abelian Kac--Moody symmetry enhancement}
\label{sec:maxwell-enhancement}

We now specialize the chiral decomposition of
section~\ref{sec:multiple-currents} to the currents $J_e,J_m$
\cite{HofmanIqbal:2018,HofmanVitouladitis:2025,Tizzano:2026rgr} and review the construction of enhanced charges in $d=4$ Maxwell theory. 
Since $\ast^2=-1$ on two-forms, the projectors
split the field strength into two currents of definite chirality,
\begin{align}
P&=\tfrac12(1+i\ast),&
j_2&=J_e-\tau J_m=\frac{2}{e^2}PF,&
\ast j_2&=-ij_2,
\label{eq:maxwell-projectors}\\*
\bar P&=\tfrac12(1-i\ast),&
\bar j_2&=J_e-\bar\tau J_m=\frac{2}{e^2}\bar PF,&
\ast\bar j_2&=i\bar j_2 .
\label{eq:maxwell-chiral-currents}
\end{align}
The $\theta$ dependence cancels in both combinations, and for a globally
defined complex one-form $\Xi_1$ we define the enhanced charges
\begin{equation}
\cQ_\Xi=\int_{\Sigma_3}\Xi_1\wedge\ast j_2,\quad
\bar{\cQ}_{\bar\Xi}=\int_{\Sigma_3}\bar\Xi_1\wedge\ast\bar j_2,\quad
\bigl[\cQ_\Xi,\bar{\cQ}_{\bar\Xi'}\bigr]
=\frac{i(\tau-\bar\tau)}{2\pi}\int_{\Sigma_3}
\Xi_1\wedge\dd\bar\Xi'_1\,\unit\, ,
\label{eq:maxwell-generalized-charges}
\end{equation}
which are conserved when $P \dd \Xi_1 = 0$ or, equivalently, $\ast \dd \Xi_1 = i \dd \Xi_1$. To describe the action of duality on these charges, it is more convenient to use a doublet of real one-forms:
\begin{equation}
\boldsymbol{\zeta}:=
\begin{pmatrix}\zeta_1^{(m)}\\ \zeta_1^{(e)}\end{pmatrix}
=\operatorname{Re}\begin{pmatrix}\tau\Xi_1\\ \Xi_1\end{pmatrix}.
\end{equation}
In this basis the constraint $P \dd \Xi_1 = 0$ becomes
\begin{equation}
\boxed{\quad\dd\boldsymbol{\zeta}=\mathsf I_\tau\ast\dd\boldsymbol{\zeta}\quad},
\qquad
\mathsf I_\tau=\frac{1}{\operatorname{Im}\tau}
\begin{pmatrix}
-\operatorname{Re}\tau & |\tau|^2\\
-1 & \operatorname{Re}\tau
\end{pmatrix} \, ,
\label{eq:maxwell-twisted}
\end{equation}
While the charges in the complex basis are related to the ones in the real one as
\begin{equation}
\begin{aligned}
\cQ_{\boldsymbol{\zeta}}\,{:}\!
&=\operatorname{Re}\cQ_\Xi=\int_{\Sigma_3}\bigl(\zeta_1^{(e)}\wedge\ast J_e
-\zeta_1^{(m)}\wedge\ast J_m\bigr),\\[6pt]
\cQ_{\mathsf I_\tau\boldsymbol{\zeta}}
&=\operatorname{Im}\cQ_\Xi =\frac{1}{\operatorname{Im}\tau}\int_{\Sigma_3}\Big[
\bigl(\operatorname{Re}\tau\,\zeta_1^{(e)}-\zeta_1^{(m)}\bigr)\wedge\ast J_e
-\bigl(|\tau|^2\zeta_1^{(e)}-\operatorname{Re}\tau\,\zeta_1^{(m)}\bigr)\wedge\ast J_m
\Big].
\end{aligned}
\label{eq:maxwell-real-charges}
\end{equation}
In this basis, the commutator becomes 
\begin{equation}
\bigl[\cQ_{\boldsymbol{\zeta}},\cQ_{\boldsymbol{\eta}}\bigr]
=\frac{i}{2\pi}\int_{\Sigma_3}\boldsymbol{\zeta}^{\mathsf T}\wedge
\boldsymbol{\Omega}\,\dd\boldsymbol{\eta}\,,\qquad
\boldsymbol{\Omega}:=\begin{pmatrix}0&1\\-1&0\end{pmatrix}.
\label{eq:maxwell-real-charge-algebra}
\end{equation}
This follows from \eqref{eq:dual-pair-anomaly-bracket} upon expressing
the currents in the integral basis $(J_e,J_m)$, in which the mixed
anomaly has level one. Finally, we denote the exponentiated charges by
\begin{equation}
\cU_{\boldsymbol{\zeta}}(\Sigma_3)=\exp\bigl(i\cQ_{\boldsymbol{\zeta}}(\Sigma_3)\bigr).
\label{eq:zeta-operator}
\end{equation}

\subsection{Duality transformations of Kac--Moody charges}
\label{sec:maxwell-charge-duality}

In Maxwell theory the distinction between electric and magnetic
one-form symmetry generators depends on the choice of duality frame.
For instance, $S$-duality maps a purely magnetic generator to a purely
electric one. On the other hand, the enhanced charges
(\ref{eq:maxwell-real-charges}) involve both currents, with the
conservation of the charge relying on a cancellation between their
contributions. Thus, if there is a duality transformation which trivializes one of the two parameters $(\zeta^{(e)}_1, \zeta^{(m)}_1)$, we would have found a duality frame in which the corresponding enhanced charge reduces to an ordinary one. This obviously should not happen, and we will verify this directly by comparing the two possible orders of fusion with the duality defects introduced
in section~\ref{sec:maxwell-duality},
\[
\cD_g\,\cU_{\boldsymbol{\zeta}}^{(\tau)}
\qquad\text{and}\qquad
\cU_{\boldsymbol{\zeta}'}^{(\tau')}\,\cD_g\,.
\]
This ordering applies equally well to invertible and non-invertible duality defects. Inserting $\cU_{\zeta}^{(\tau)}$ in the Maxwell path integral on $\Sigma_3$ such that $M_4 = M_L \sqcup_{\Sigma_3} M_R$, as done with the duality defects reviewed previously, one obtains the interface kernel of $\cU_\zeta^{(\tau)}$:
\begin{equation}
\cU_{\boldsymbol{\zeta}}^{(\tau)}[A_R,A_L]
=\delta[A_R-A_L-\zeta_1^{(e)}]\,
\exp\left[-\frac{i}{4\pi}\int_{\Sigma_3}
\zeta_1^{(m)}\wedge(F_R+F_L)\right].
\label{eq:maxwell-charge-kernel}
\end{equation}
Notice that the gluing enforced by the functional $\delta$-function is \emph{not} $A_L \simeq A_R$ since $\zeta_1^{(e)}$ is not closed, and thus not a gauge transformation. Combining with the kernel of the duality wall, one obtains the two orderings
\begin{equation}
\begin{aligned}
(\cD_g\,\cU_{\boldsymbol{\zeta}}^{(\tau)})
&=\cD_g[A_R,A_L+\zeta_1^{(e)}]\,
\exp\left[-\frac{i}{2\pi}\int_{\Sigma_3}
\zeta_1^{(m)}\wedge\left(F_L+\tfrac12\dd\zeta_1^{(e)}\right)\right],\\
(\cU_{\boldsymbol{\zeta}'}^{(\tau')}\,\cD_g)
&=\cD_g[A_R-\zeta_1^{(e)\prime},A_L]\,
\exp\left[-\frac{i}{2\pi}\int_{\Sigma_3}
\zeta_1^{(m)\prime}\wedge\left(F_R-\tfrac12\dd\zeta_1^{(e)\prime}\right)\right].
\end{aligned}
\label{eq:fusion-rule}
\end{equation}
We will now compare these two expressions for the generators $S,T,G_\lambda$.

\paragraph{$S$ transformation.}
Substituting \eqref{eq:S-kernel} in the first line of \eqref{eq:fusion-rule}
gives
\begin{equation}
(\cD_S\,\cU_{\boldsymbol{\zeta}}^{(\tau)})=\cD_S[A_R,A_L]\,
\exp\left\{\frac{i}{2\pi}\int_{\Sigma_3}\left[
\zeta_1^{(e)}\wedge F_R-\zeta_1^{(m)}\wedge F_L
-\tfrac12\zeta_1^{(m)}\wedge\dd\zeta_1^{(e)}\right]\right\}.
\label{eq:maxwell-s-fusion-phase}
\end{equation}
Integrating the last two terms by parts and absorbing the
$F_L$ term into the BF coupling, we obtain
\[
(\cD_S\,\cU_{\boldsymbol{\zeta}}^{(\tau)})[A_R,A_L]
=\cD_S[A_R-\zeta_1^{(m)},A_L]\,
\exp\left[\frac{i}{2\pi}\int_{\Sigma_3}
\zeta_1^{(e)}\wedge\left(F_R-\tfrac12\dd\zeta_1^{(m)}\right)\right].
\]
Comparing with the second line of \eqref{eq:fusion-rule} gives
$(\zeta_1^{(m)\prime},\zeta_1^{(e)\prime})=(-\zeta_1^{(e)},\zeta_1^{(m)})$, which implies
\begin{equation}
\boxed{\qquad
\cD_S\,\cU_{\boldsymbol{\zeta}}^{(\tau)}
=\cU_{S\boldsymbol{\zeta}}^{(-1/\tau)}\,\cD_S .
\qquad}
\label{eq:maxwell-s-charge-fusion}
\end{equation}
Applying this relation twice and using \eqref{eq:maxwell-cc} gives the expected fusion rule with the charge conjugation defect $\cC$: 
$\cC\,\cU_{\boldsymbol{\zeta}}=\cU_{-\boldsymbol{\zeta}}\,\cC$
since $S^2=-I_2$.

\begin{figure}[H]
\centering
\MaxwellChargeIntertwining{S}{blue}{-\frac{1}{\tau}}{\zeta_1^{(m)}}
\caption{The two orders in \eqref{eq:maxwell-s-charge-fusion}.
The $S$ wall sends $(\zeta_1^{(m)},\zeta_1^{(e)})$ to
$(-\zeta_1^{(e)},\zeta_1^{(m)})$.}
\label{fig:maxwell-s-charge-fusion}
\end{figure}

\paragraph{$T$ transformation.}
Substituting \eqref{eq:T-kernel} in the first line of \eqref{eq:fusion-rule}
and using $F_R=F_L+\dd\zeta_1^{(e)}$ on the support of the delta function gives
\begin{equation}
(\cD_T\,\cU_{\boldsymbol{\zeta}}^{(\tau)})
=\delta[A_R-A_L-\zeta_1^{(e)}]\,
\exp\left\{-\frac{i}{4\pi}\int_{\Sigma_3}\left[
A_R\wedge F_R+\zeta_1^{(m)}\wedge(F_R+F_L)\right]\right\}.
\label{eq:maxwell-t-fusion-phase}
\end{equation}
Expanding the Chern--Simons term about $A_L$ and integrating by parts
gives the additional term $\zeta_1^{(e)}\wedge(F_R+F_L)$ in the integrand.
Combining it with the magnetic contribution, we obtain
\[
(\cD_T\,\cU_{\boldsymbol{\zeta}}^{(\tau)})[A_R,A_L]
=\cD_T[A_R-\zeta_1^{(e)},A_L]\,
\exp\left[-\frac{i}{2\pi}\int_{\Sigma_3}
(\zeta_1^{(m)}+\zeta_1^{(e)})\wedge\left(F_R-\tfrac12\dd\zeta_1^{(e)}\right)\right].
\]
Comparing with the second line of \eqref{eq:fusion-rule} gives
$(\zeta_1^{(m)\prime},\zeta_1^{(e)\prime})
=(\zeta_1^{(m)}+\zeta_1^{(e)},\zeta_1^{(e)})$, which implies
\begin{equation}
\boxed{\qquad
\cD_T\,\cU_{\boldsymbol{\zeta}}^{(\tau)}
=\cU_{T\boldsymbol{\zeta}}^{(\tau+1)}\,\cD_T .
\qquad}
\label{eq:maxwell-t-charge-fusion}
\end{equation}

\begin{figure}[H]
\centering
\MaxwellChargeIntertwining{T}{red}{\tau{+}1}{\zeta_1^{(e)}}
\caption{The two orders in \eqref{eq:maxwell-t-charge-fusion}.
The $T$ wall sends $(\zeta_1^{(m)},\zeta_1^{(e)})$ to
$(\zeta_1^{(m)}+\zeta_1^{(e)},\zeta_1^{(e)})$.}
\label{fig:maxwell-t-charge-fusion}
\end{figure}

\paragraph{$G_\lambda$ transformation.}
Both rescaling kernels \eqref{eq:maxwell-rational-wall} and
\eqref{eq:maxwell-real-wall} satisfy
\begin{equation}
\cD_{G_\lambda}[A_R,A_L+\zeta_1^{(e)}]
=\cD_{G_\lambda}[A_R-\zeta_1^{(e)}/\lambda,A_L]\,.
\label{eq:maxwell-g-kernel-shift}
\end{equation}
On the support of the shifted kernel, $F_L+\dd\zeta_1^{(e)}=\lambda F_R$.
Using these two relations in the first line of \eqref{eq:fusion-rule} gives
\begin{equation}
(\cD_{G_\lambda}\,\cU_{\boldsymbol{\zeta}}^{(\tau)})[A_R,A_L]
=\cD_{G_\lambda}[A_R-\zeta_1^{(e)}/\lambda,A_L]\,
\exp\left[-\frac{i}{2\pi}\int_{\Sigma_3}
\lambda\zeta_1^{(m)}\wedge\left(F_R-\tfrac{1}{2\lambda}\dd\zeta_1^{(e)}\right)\right].
\label{eq:maxwell-g-fusion-phase}
\end{equation}
Comparing with the second line of \eqref{eq:fusion-rule} gives
$(\zeta_1^{(m)\prime},\zeta_1^{(e)\prime})
=(\lambda\zeta_1^{(m)},\zeta_1^{(e)}/\lambda)$, which implies
\begin{equation}
\boxed{\qquad
\cD_{G_\lambda}\,\cU_{\boldsymbol{\zeta}}^{(\tau)}
=\cU_{G_\lambda\boldsymbol{\zeta}}^{(\lambda^2\tau)}\,\cD_{G_\lambda} .
\qquad}
\label{eq:maxwell-g-charge-fusion}
\end{equation}

\begin{figure}[H]
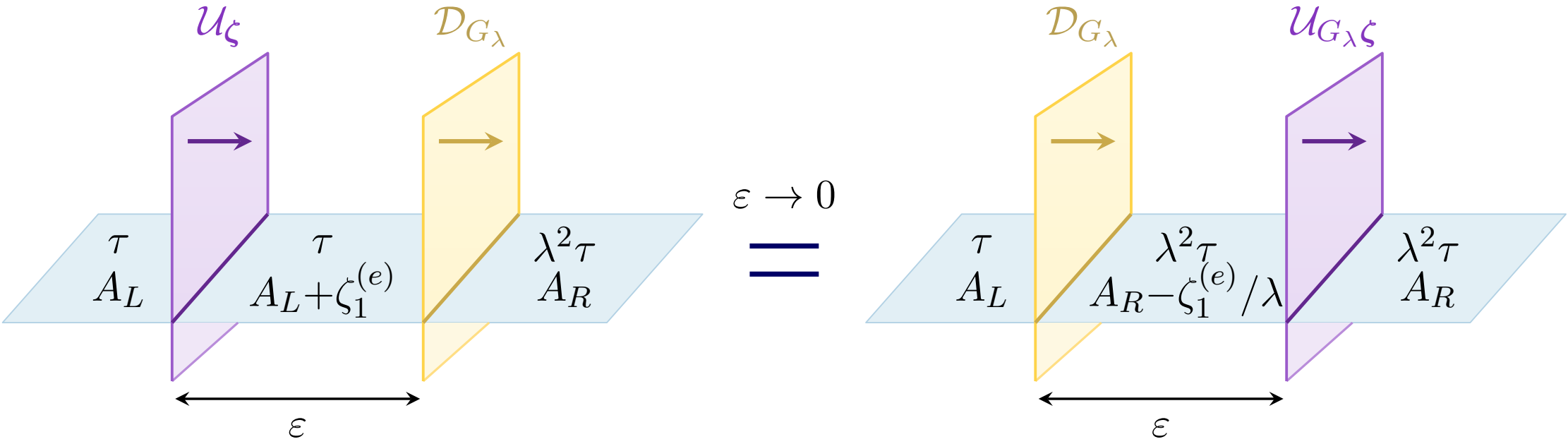

\centering
\MaxwellChargeIntertwining{G_\lambda}{yellow!60!orange}{\lambda^2\tau}{\zeta_1^{(e)}/\lambda}
\caption{The two orders in \eqref{eq:maxwell-g-charge-fusion}.
The rescaling wall sends $(\zeta_1^{(m)},\zeta_1^{(e)})$ to
$(\lambda\zeta_1^{(m)},\zeta_1^{(e)}/\lambda)$.}
\label{fig:maxwell-g-charge-fusion}
\end{figure}

\paragraph{General transformation.}
Let $\cD_g$ be a composition of the above duality defects, with
$g\in SL(2,\bR)$ the corresponding product of matrices. Iterating
the fusion rules derived above, we obtain
\begin{equation}
\boxed{\qquad
\cD_g\,\cU_{\boldsymbol{\zeta}}^{(\tau)}
=\cU_{g\boldsymbol{\zeta}}^{(g\cdot\tau)}\,\cD_g,
\qquad g\cdot\tau=\frac{a\tau+b}{c\tau+d}.
\qquad}
\label{eq:maxwell-charge-intertwining}
\end{equation}
Notice that the identities
\begin{equation}
\mathsf I_{\tau'}=g\mathsf I_\tau g^{-1},\qquad
g^{\mathsf T}\boldsymbol{\Omega}g=\boldsymbol{\Omega}
\end{equation}
ensure that both the conservation condition
(\ref{eq:maxwell-twisted}) and the charge algebra
(\ref{eq:maxwell-real-charge-algebra}) are preserved under duality. As expected, enhanced charges and their algebra are preserved by duality transformations. In the next section, we show that the enhanced symmetry operator $\cU_\zeta$ itself can be constructed via half-space gauging, consistently with the above fusion rules with duality defects.

\subsection{Abelian Kac--Moody charges from half-space gauging}
\label{sec:enhanced-half-space}

We now construct the operator \eqref{eq:zeta-operator} by changing the boundary
conditions of the auxiliary gauge fields that implement the double-gauging constructing the charge conjugation defect $\cC = S^2$. The resulting
defect, which we denote $\cC_{\boldsymbol{\zeta}}$, is defined via the following half-space action:
\begin{equation}
\begin{aligned}
S^R_{\boldsymbol{\zeta}}={}&S_{\mathrm{Maxwell}}^R[F_R-\Phi_{2,e};\tau]\\
&+\frac{1}{2\pi}\int_{M_R}\Big[
 \Phi_{2,e}\wedge\dd\Psi_{1,e}
 +\Phi_{2,m}\wedge(\dd\Psi_{1,m}-F_R+\Phi_{2,e})\Big]+S_{\Sigma_3},\\
S_{\Sigma_3}={}&\frac{1}{2\pi}\int_{\Sigma_3}\Big[
 \zeta_1^{(e)}\wedge\dd\Psi_{1,e}+\zeta_1^{(m)}\wedge\dd\Psi_{1,m}
 +\kappa\,\zeta_1^{(m)}\wedge\dd\zeta_1^{(e)}\Big].
\end{aligned}
\label{eq:enhanced-half-space-action}
\end{equation}
The last term depends only on the boundary data, and for the moment that is where one-forms $\boldsymbol{\zeta}=(\zeta_1^{(m)},\zeta_1^{(e)})^{\mathsf T}$ are defined. The arbitrary coefficient $\kappa \in \bR$ will be fixed later. The one-form gauge transformations leaving this action invariant are
\[
\begin{aligned}
A_R&\mapsto A_R+\lambda_{1,e},&
\Phi_{2,e}&\mapsto\Phi_{2,e}+\dd\lambda_{1,e},\\
\Psi_{1,e}&\mapsto\Psi_{1,e}-\lambda_{1,m},&
\Phi_{2,m}&\mapsto\Phi_{2,m}+\dd\lambda_{1,m},
\end{aligned}
\qquad \lambda_{1,e}|_{\Sigma_3}=\lambda_{1,m}|_{\Sigma_3}=0 .
\]
The bulk equations of motion obtained by varying each component fields are
\begin{equation}
\begin{aligned}
\delta\Psi_{1,e}:\quad &\dd\Phi_{2,e}=0,\\
\delta\Psi_{1,m}:\quad &\dd\Phi_{2,m}=0,\\
\delta\Phi_{2,m}:\quad &\dd\Psi_{1,m}=F_R-\Phi_{2,e},\\
\delta\Phi_{2,e}:\quad &\dd\Psi_{1,e}+\Phi_{2,m}
=-\left(\frac{2\pi}{e^2}\ast+\frac{\theta}{2\pi}\right)(F_R-\Phi_{2,e}),\\
\delta A_R:\quad &\dd\left[\left(\frac{2\pi}{e^2}\ast+\frac{\theta}{2\pi}\right)
(F_R-\Phi_{2,e})+\Phi_{2,m}\right]=0.
\end{aligned}
\label{eq:enhanced-half-space-eom}
\end{equation}
As expected from the one-form gauge redundancy above, not all equations of motions are independent, but the first and last one can be obtained directly from the third and fourth one. The $\Sigma_3$-localized variation instead gives
\begin{equation}
\begin{aligned}
\delta\Psi_{1,e}:\quad &\dd\zeta_1^{(e)}-\Phi_{2,e}|_{\Sigma_3}=0,\\
\delta\Psi_{1,m}:\quad &\dd\zeta_1^{(m)}-\Phi_{2,m}|_{\Sigma_3}=0,\\
\delta A:\quad &\left.\left[\dd\Psi_{1,e}
+\left(\frac{2\pi}{e^2}\ast+\frac{\theta}{2\pi}\right)F_L\right]\right|_{\Sigma_3}=0.
\end{aligned}
\label{eq:enhanced-half-space-boundary}
\end{equation}
In the last line we included the Maxwell action on $M_L$, set
$\delta A_L|_{\Sigma_3}=\delta A_R|_{\Sigma_3}=\delta A$ and used
the $\Phi_{2,e}$ equation in \eqref{eq:enhanced-half-space-eom}.
Thus the boundary equations impose
\begin{equation}
\boxed{\qquad
\Phi_{2,e}|_{\Sigma_3}=\dd\zeta_1^{(e)},\qquad
\Phi_{2,m}|_{\Sigma_3}=\dd\zeta_1^{(m)} .
\qquad}
\label{eq:enhanced-trivializations}
\end{equation}
Hence $\zeta_1^{(e)}$ and $\zeta_1^{(m)}$ specify the trivializations on
the chosen slice. To derive the corresponding wall action, we leave
$\Psi_{1,e}$ and $\Psi_{1,m}$ free at the interface.
Since $\Phi_{2,m}$ enters linearly and without derivatives, we have
\begin{equation*}
\int\mathcal D\Phi_{2,m}\,
\exp\left[\frac{i}{2\pi}\int_{M_R}
\Phi_{2,m}\wedge(\dd\Psi_{1,m}-F_R+\Phi_{2,e})\right]
\propto\delta[\dd\Psi_{1,m}-F_R+\Phi_{2,e}] .
\end{equation*}
The delta function sets $\Phi_{2,e}=F_R-\dd\Psi_{1,m}$ in the integral
over $\Phi_{2,e}$, leaving
\begin{equation*}
S^R_{\boldsymbol{\zeta}}
=S_{\mathrm{Maxwell}}^R[\dd\Psi_{1,m};\tau]
+\frac{1}{2\pi}\int_{M_R}(F_R-\dd\Psi_{1,m})\wedge\dd\Psi_{1,e}
+S_{\Sigma_3} .
\end{equation*}
Varying $\Psi_{1,m}$ in the reduced action and using
\eqref{eq:enhanced-half-space-eom}, we recover the boundary condition
$\Phi_{2,m}|_{\Sigma_3}=\dd\zeta_1^{(m)}$. Moreover, by the Bianchi identity, $(F_R-\dd\Psi_{1,m})\wedge\dd\Psi_{1,e}
=\dd[\Psi_{1,e}\wedge(F_R-\dd\Psi_{1,m})]$ locally. Then, using $\partial M_R=-\Sigma_3$, $F_R|_{\Sigma_3}=F_L$ and
flux quantization, we obtain
\[
\frac{1}{2\pi}\int_{M_R}(F_R-\dd\Psi_{1,m})\wedge\dd\Psi_{1,e}
=-\frac{1}{2\pi}\int_{\Sigma_3}\Psi_{1,e}\wedge(F_L-\dd\Psi_{1,m})
\quad\bmod 2\pi .
\]
Adding $S_{\Sigma_3}$ and integrating the term
$\zeta_1^{(e)}\wedge\dd\Psi_{1,e}$ by parts on $\Sigma_3$ gives the half-space action
\begin{equation}
\begin{aligned}
S^R_{\boldsymbol{\zeta}}={}&S_{\mathrm{Maxwell}}^R[\dd\Psi_{1,m};\tau]\\
&{}+{}\frac{1}{2\pi}\int_{\Sigma_3}\Big[
-\Psi_{1,e}\wedge(F_L-\dd\Psi_{1,m}-\dd\zeta_1^{(e)})
+\zeta_1^{(m)}\wedge(\dd\Psi_{1,m}+\kappa\,\dd\zeta_1^{(e)})\Big].
\end{aligned}
\label{eq:enhanced-reduced-half-space-action}
\end{equation}
We now relabel $A_R=-\Psi_{1,m}$ and $a_1=-\Psi_{1,e}|_{\Sigma_3}$, so that we can obtain the wall action in compact form as the following kernel:
\begin{equation}
\cC_{\boldsymbol{\zeta}}[A_R,A_L]
=\int\mathcal D a_1\,\exp\left\{\frac{i}{2\pi}\int_{\Sigma_3}
\Big[a_1\wedge(F_L+F_R-\dd\zeta_1^{(e)})
-\zeta_1^{(m)}\wedge(F_R-\kappa\,\dd\zeta_1^{(e)})\Big]\right\}.
\label{eq:enhanced-composed-phase}
\end{equation}
It is now obvious that setting $\boldsymbol{\zeta} = 0$ gives ordinary charge conjugation $\cC_0 \equiv \cC$. The defect we proposed is thus a version of charge conjugation in which inhomogeneous boundary condition on the auxiliary gauge field has been imposed. In half-space gauging constructions, one typically imposes homogeneous
Dirichlet boundary conditions on the auxiliary gauge fields
\cite{Choi:2022zal,Kan:2024fuu}. With the inhomogeneous boundary conditions
considered here, topologicality is no longer automatic, but needs to be established. 

In order to find under which conditions $\cC_\zeta$ as defined is topological, we must first extend $(\zeta_1^{(e)}, \zeta_1^{(m)})$ to be defined away from $\Sigma_3$\footnote{For the proof it is sufficient to extend them in a small collar neighbourhood of $\Sigma_3$. However, to match with the construction of enhanced charges we will consider them as defined on the whole  $M_4$.}. Integrating over $a_1$ in \eqref{eq:enhanced-composed-phase}
as in \eqref{eq:maxwell-cc} gives
\begin{equation*}
\cC_{\boldsymbol{\zeta}}[A_R,A_L]
=\delta[A_R+A_L-\zeta_1^{(e)}]\,
\exp\left[-\frac{i}{2\pi}\int_{\Sigma_3}
\zeta_1^{(m)}\wedge(F_R-\kappa\,\dd\zeta_1^{(e)})\right].
\end{equation*}
The delta function then imposes $A_R\simeq-A_L+\zeta_1^{(e)}$.
Extending $\boldsymbol{\zeta}$ to the whole spacetime, we can therefore
glue the two connections into a single connection
\begin{equation*}
A=\begin{cases}
-A_L+\zeta_1^{(e)} & \text{on } M_L,\\
A_R & \text{on } M_R .
\end{cases}
\end{equation*}
In terms of $F=\dd A$, the full action reads
\begin{equation*}
\begin{aligned}
S[\Sigma_3]={}&S_{\mathrm{Maxwell}}^L[-F+\dd\zeta_1^{(e)};\tau]
+S_{\mathrm{Maxwell}}^R[F;\tau]-\frac{1}{2\pi}\int_{\Sigma_3}
\zeta_1^{(m)}\wedge(F-\kappa\,\dd\zeta_1^{(e)}) .
\end{aligned}
\end{equation*}
We now deform $\Sigma_3$ to $\Sigma_3'$ inside $M_R$ without
crossing any insertions, keeping $\boldsymbol{\zeta}$ fixed. The region
$V_4$ swept out by the defect, with $\partial V_4=\Sigma_3'-\Sigma_3$,
now belongs to $M_L$.
Comparing the two actions at fixed $A$, we obtain
\begin{equation*}
\begin{aligned}
S[\Sigma_3']-S[\Sigma_3]
={}&S_{\mathrm{Maxwell}}^{V_4}[-F+\dd\zeta_1^{(e)};\tau]
-S_{\mathrm{Maxwell}}^{V_4}[F;\tau]-\frac{1}{2\pi}\int_{\partial V_4}
\zeta_1^{(m)}\wedge(F-\kappa\,\dd\zeta_1^{(e)}) .
\end{aligned}
\end{equation*}
Expanding the Maxwell terms and applying Stokes' theorem with $\dd F=0$,
we find
\begin{equation}
\begin{aligned}
S[\Sigma_3']-S[\Sigma_3]=\frac{1}{2\pi}\int_{V_4}\Bigg[
&F\wedge\left(\frac{2\pi}{e^2}\ast\dd\zeta_1^{(e)}
+\frac{\theta}{2\pi}\dd\zeta_1^{(e)}-\dd\zeta_1^{(m)}\right)\\
&-\frac12\dd\zeta_1^{(e)}\wedge
\left(\frac{2\pi}{e^2}\ast\dd\zeta_1^{(e)}
+\frac{\theta}{2\pi}\dd\zeta_1^{(e)}-2\kappa\,\dd\zeta_1^{(m)}\right)
\Bigg] .
\end{aligned}
\label{eq:enhanced-action-difference}
\end{equation}
Topologicality requires this difference to vanish for arbitrary local
deformations. Since $F$ is arbitrary at each point, its coefficient
must vanish, giving precisely the condition \eqref{eq:maxwell-twisted},
\begin{equation*}
\dd\zeta_1^{(m)}=\frac{\theta}{2\pi}\dd\zeta_1^{(e)}
+\frac{2\pi}{e^2}\ast\dd\zeta_1^{(e)} .
\end{equation*}
The vanishing condition of the remaining terms reads
$(\kappa-\tfrac12)\dd\zeta_1^{(e)}\wedge\dd\zeta_1^{(m)}=0$. Requiring this condition for all admissible profiles fixes $\kappa=1/2$. If these conditions are satisfied, then $\cC_{\boldsymbol{\zeta}}$ is topological and can be shown to square to unity $\cC_{\boldsymbol{\zeta}}^2=\unit$. With this choice, a change of integration variable $a_1 \mapsto a_1+\zeta_1^{(m)}/2$ gives the symmetric kernel
\begin{equation}
\cC_{\boldsymbol{\zeta}}[A_R,A_L]
=\int\mathcal D a_1\,\exp\left\{\frac{i}{2\pi}\int_{\Sigma_3}
\Big[a_1\wedge(F_L+F_R-\dd\zeta_1^{(e)})
+\tfrac12\zeta_1^{(m)}\wedge(F_L-F_R)\Big]\right\}.
\label{eq:maxwell-decorated-conjugation}
\end{equation}
The appearance of the condition suggests a close relation with the enhanced symmetry operator $\cU_{\boldsymbol{\zeta}}$. In fact, a straightforward calculation leads to the following fusion rule with the ordinary charge-conjugation defect:
\begin{equation}
(\cC_{\boldsymbol{\zeta}}\cC)[A_R,A_L]
=\delta[A_R-A_L-\zeta_1^{(e)}]\,
\exp\left[-\frac{i}{4\pi}\int_{\Sigma_3}
\zeta_1^{(m)}\wedge(F_R+F_L)\right].
\label{eq:maxwell-fused-kernel}
\end{equation}
Comparison with \eqref{eq:maxwell-charge-kernel} establishes
\begin{equation}
\boxed{\qquad
\cC_{\boldsymbol{\zeta}}\cC=\cU_{\boldsymbol{\zeta}},\qquad
\cC\cC_{\boldsymbol{\zeta}}=\cU_{-\boldsymbol{\zeta}} .
\qquad}
\label{eq:enhanced-four-gaugings}
\end{equation}
The inhomogeneous boundary conditions for the auxiliary fields thus define
a decorated charge-conjugation defect $\cC_{\boldsymbol{\zeta}}$. Fusing it
with the ordinary charge-conjugation defect gives the enhanced symmetry
operator $\cU_{\boldsymbol{\zeta}}$.

\section{Bulk SymTFT}
\label{sec:sec4}

We now derive the fusion rule \eqref{eq:enhanced-four-gaugings}
from a bulk symmetry topological field theory (SymTFT).
The key observation is that a bulk gauge transformation can act on
the boundary states. We identify the corresponding charge in
section~\ref{sec:bf-charges} and construct a pair of condensation
defects in sections~\ref{sec:bf-condensation} and \ref{sec:bf-fusion}.
Their termination determines whether the transformation survives fusion. For the Maxwell singleton of section~\ref{sec:bf-maxwell}, this gives
\eqref{eq:bf-maxwell-fusion}.
If the physical slice itself has a boundary, the same construction
yields the corner operators in \eqref{eq:corner-fusion}.

\subsection{The BF theory and its boundary charges}
\label{sec:bf-charges}

Let $Y_{d+1}$ be an oriented manifold with physical boundary $M_d$.
We consider the $\bR\times\bR$ BF theory of two gauge fields
$B_p$ and $\widehat B_q$, with
$p+q=d$ and $p,q\geq1$ \cite{Bonetti:2025dvm,Paznokas:2025auw,Antinucci:2024zjp}.
The action and gauge transformations are
\begin{equation}
S_{\rm BF}=\frac{1}{2\pi}\int_{Y_{d+1}}\dd B_p\wedge\widehat B_q ,
\qquad
\begin{aligned}
B_p&\mapsto B_p+\dd\alpha_{p-1},\\
\widehat B_q&\mapsto\widehat B_q+\dd\widehat\alpha_{q-1}.
\end{aligned}
\label{eq:bf-action}
\end{equation}
Both fields are globally defined differential forms. Their equations of
motion are $\dd B_p=\dd\widehat B_q=0$, which single out two families of topological operators
\begin{equation}
W_x(\Sigma_p)=\exp\left(i x\int_{\Sigma_p}B_p\right),\qquad
\widehat W_y(\Sigma_q)=\exp\left(i y\int_{\Sigma_q}\widehat B_q\right),
\qquad x,y\in\bR ,
\label{eq:bf-holonomies}
\end{equation}
supported on closed cycles \cite{Bonetti:2025dvm}. Following the
higher gauging construction of \cite{RoumpedakisSeifnashriShao:2023},
we sum over networks of these operators on a hypersurface.
For continuous symmetries we use the prescription of
\cite{Paznokas:2025auw}.

\begin{figure}[h]
\centering
\begin{tikzpicture}[x=1cm,y=1cm,font=\normalsize,line join=round,line cap=round,
   inner sep=1.5pt,outer sep=0pt]
 \definecolor{slicefill}{RGB}{226,239,245}
 \definecolor{sliceedge}{RGB}{178,209,228}
 \colorlet{physface}{RoyalBlue!85!black}
 \colorlet{sliceink}{teal!78!black}
 \path[top color=sliceedge!85,bottom color=sliceedge!85,
       middle color=slicefill!45]
   (1.55,1.18)--(12.45,1.18)
   arc[start angle=90,end angle=-90,x radius=.86cm,y radius=1.18cm]
   --(1.55,-1.18)
   arc[start angle=-90,end angle=-270,x radius=.86cm,y radius=1.18cm]
   --cycle;
 \foreach \y in {-1.18,1.18}
   \draw[physface!45!sliceedge,line width=.65pt] (1.55,\y)--(12.45,\y);
 \foreach \x in {1.55,12.45}{
   \draw[physface!35!sliceedge,line width=.55pt,densely dashed]
     (\x,1.18) arc[start angle=90,end angle=270,x radius=.86cm,y radius=1.18cm];
   \draw[physface!45!sliceedge,line width=.65pt]
     (\x,1.18) arc[start angle=90,end angle=-90,x radius=.86cm,y radius=1.18cm];
 }
 \foreach \x in {.12,13.88} \node[physface] at (\x,0) {$\cdots$};
 \node at (4.12,0) {$Y_{d+1}=\bR_t\times X_d$};
 \node[physface] at (4.12,1.78) {$M_d=\bR_t\times\Sigma_{d-1}$};
 \draw[physface,line width=.55pt] (4.12,1.53)--(3.77,1.18);
 \fill[physface] (3.77,1.18) circle (1.15pt);
 \draw[blue!40!black,line width=.85pt,-stealth] (8.50,1.78)--(11.45,1.78)
   node[right=2pt] {$t$};
 \path[top color=teal!10,bottom color=teal!22]
   (7,0) ellipse [x radius=.86cm,y radius=1.18cm];
 \draw[sliceink,densely dashed,line width=.8pt]
   (7,1.18) arc[start angle=90,end angle=270,x radius=.86cm,y radius=1.18cm];
 \draw[sliceink,line width=1.2pt]
   (7,1.18) arc[start angle=90,end angle=-90,x radius=.86cm,y radius=1.18cm];
 \node[sliceink] at (7,0) {$X_d$};
 \draw[sliceink,line width=.55pt] (7.86,0)--(8.92,0)
   node[right=2pt] {$\Sigma_{d-1}=\partial X_d$};
 \fill[sliceink] (7.86,0) circle (1.35pt);
\end{tikzpicture}
\caption{Bulk-boundary configuration we consider in our SymTFT construction. Each fixed-time slice $\Sigma_{d-1}$ is extended in the SymTFT bulk by a spacelike slice $X_d$. The time direction is common for both the physical boundary on $M_d$ and the full bulk $Y_{d+1}$.}
\label{fig:bf-slicing}
\end{figure}
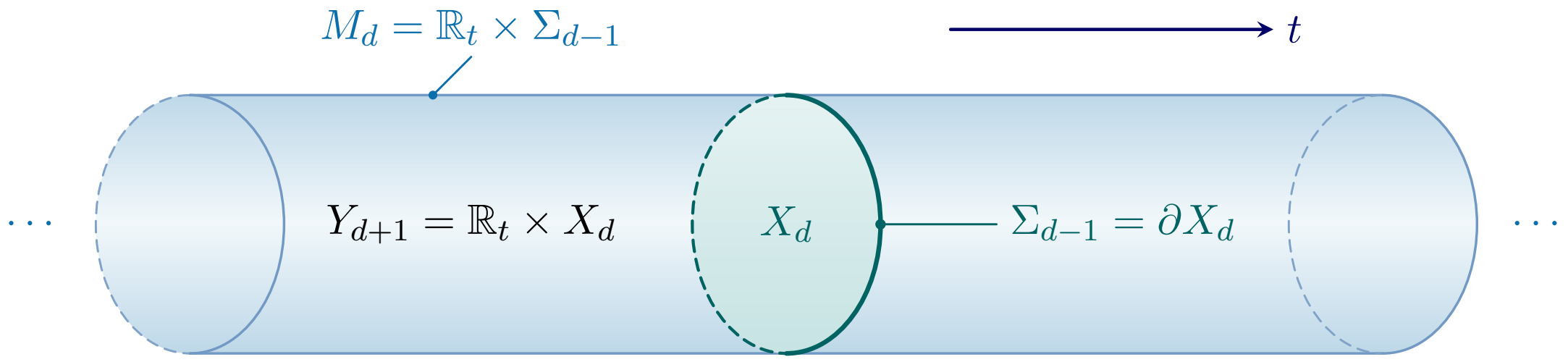

To connect these higher gauging defects to the enhanced symmetry operators discussed in the previous section for $d=4$ Maxwell theory, it is convenient to formulate the SymTFT in Hamiltonian language. We work
in Lorentzian signature on the physical boundary and extend
the physical time coordinate $t$ into the bulk. We write
$Y_{d+1}=\bR_t\times X_d$ and
$M_d=\bR_t\times\Sigma_{d-1}$, where $X_d$ is the compact
bulk hypersurface at fixed time and
$\Sigma_{d-1}=\partial X_d$ is the corresponding spatial
slice of the physical boundary. The corresponding configuration is depicted in figure \ref{fig:bf-slicing}. 
To lighten the notation, in what follows we suppress the
subscripts on $X$ and $\Sigma$. Decomposing the BF fields as
\[
 B_p=\dd t\wedge b_t+b,\qquad
 \widehat B_q=\dd t\wedge\widehat b_t+\widehat b ,
\]
the action becomes
\begin{equation}
 S_{\rm BF}=-\frac{1}{2\pi}\int\dd t\int_X
 \Big[(\dot b-\dd b_t)\wedge\widehat b
       +(-1)^{p+1}\dd b\wedge\widehat b_t\Big] .
\label{eq:bf-split}
\end{equation}
Here $\dd$ is the spatial component of the exterior derivative. The time components act as Lagrange multipliers for $\dd b=\dd\widehat b=0$, while the momentum conjugate to $b$ is
$-\widehat b/(2\pi)$. Thus given test forms $r_p \in \Omega^p(X)$ and $s_q\in \Omega^q(X)$ on $X$, the canonical commutator implies
\begin{equation}
 \left[\int_X b\wedge s_q,\int_X r_p\wedge\widehat b\right]
 =-2\pi i\int_X r_p\wedge s_q\,\unit .
\label{eq:bf-canonical}
\end{equation}
Now consider a pair of exact forms
$f=(f_p,\widehat f_q)=(\dd\lambda_{p-1},\dd\mu_{q-1})$ and define the operators
\begin{equation}
 \cQ_f(X)=\frac{1}{2\pi}\int_X
 \big(f_p\wedge\widehat b-b\wedge\widehat f_q\big),\qquad
 \cU_f(X)=e^{i\cQ_f(X)} .
\label{eq:bf-generator}
\end{equation}
By \eqref{eq:bf-canonical}, the $\cU_f$ operator implements gauge shifts on the $(b,\hat{b})$ fields, namely $\cU_f^{-1}(b,\widehat b)\cU_f=(b,\widehat b)+f$. Since $X$ has a boundary, the charge $\cQ_f$ can be equivalently written, integrating by parts, as
\begin{equation}
\begin{aligned}
 2\pi\cQ_f(X)={}&(-1)^p\int_X
   \big(\lambda_{p-1}\wedge\dd\widehat b+\dd b\wedge\mu_{q-1}\big)\\
 &+\int_\Sigma
   \big(\lambda_{p-1}\wedge\widehat b-(-1)^p b\wedge\mu_{q-1}\big).
\end{aligned}
\label{eq:bf-gauss}
\end{equation}
On a closed slice the generator vanishes by the Gauss constraints. In fact, these are the generator of gauge transformations, and there is no charge associated to them. However, when $\partial X\ne\varnothing$, this charge is non-trivial and changes under gauge transformations which do not vanish at the boundary:
\begin{equation}
 \delta_{\alpha,\widehat\alpha}\cQ_f
 =\frac{1}{2\pi}\int_\Sigma
 \big((-1)^p f_p\wedge\widehat\alpha_{q-1}
             -\alpha_{p-1}\wedge\widehat f_q\big).
\label{eq:bf-charge-variation}
\end{equation}
Whether $\cQ_f$ defines a physical operator thus depends on which transformations we quotient by at $\Sigma$. This choice is fixed once we impose a boundary condition compatible with the variational problem \cite{Harlow:2019yfa}. An example is $b_t|_\Sigma=\widehat b_t|_\Sigma=0$, which makes the boundary variation vanish. 
Gauge transformations correspond to parameters which vanish on $M_d$, while time-independent spatial parameters with nonzero boundary values preserve
the boundary conditions but are not gauge transformations. In fact, their generators reduce to the second line of
\eqref{eq:bf-gauss} and can act nontrivially on physical states.

To be more concrete, let $X$ be a ball. Then $\Sigma=\partial X$ is a single
connected sphere, and there are no nontrivial bulk cohomology classes
in degrees $p$ and $q$. Then the constraints are solved by
$b=\dd P_{p-1}$ and $\widehat b=\dd\widehat P_{q-1}$ for some forms $P, \hat{P}$. Then, the kinetic term
in \eqref{eq:bf-split} reduces to
\begin{equation}
 -\frac{1}{2\pi}\int\dd t\int_\Sigma
       \dot P_{p-1}\wedge\dd\widehat P_{q-1}.
\label{eq:bf-edge-kinetic}
\end{equation}
It follows that the momentum conjugate to the boundary value of $P_{p-1}$ is
$-\dd\widehat P_{q-1}/(2\pi)$. Each potential is defined modulo
closed forms. Flatness gives $\dot b=\dd b_t$ and
$\dot{\widehat b}=\dd\widehat b_t$, so the boundary data are constant
in time. The Maxwell boundary condition will give them a nontrivial
Hamiltonian.

The fact that the $\cQ_f$ charges themselves transform under boundary-supported gauge transformations indicates a non-trivial commutator among them. In fact, taking a second charge with parameters $h=(\dd\lambda'_{p-1},\dd\mu'_{q-1})$, the canonical commutator \eqref{eq:bf-canonical} gives
\begin{equation}
\begin{aligned}
 [\cQ_f,\cQ_h]&=iK_X(f,h)\,\unit , \quad \\
 K_X(f,h)&=\frac{1}{2\pi}\int_X
 \big(h_p\wedge\widehat f_q-f_p\wedge\widehat h_q\big)\\
 &=\frac{1}{2\pi}\int_\Sigma
 \big(\lambda'_{p-1}\wedge\dd\mu_{q-1}
       -\lambda_{p-1}\wedge\dd\mu'_{q-1}\big)\,
 \equiv K_\Sigma(f,h) .
\end{aligned}
\label{eq:bf-pairing}
\end{equation}
The central term obtained closely resembles the one for enhanced charges following from the mixed anomaly of Maxwell theory, discussed in
section~\ref{sec:enhanced-charge-algebras}. The only difference at this point, is the lack of relations of the type \eqref{eq:paired-basis} between components of the $f,h$ parameters. This must be provided by the particular boundary condition chosen, which determines whether enhanced charges are non-trivially realized. Before discussing this aspect, we provide a construction of these charges by higher gauging in the SymTFT bulk, which closely mimics the half-space gauging construction in Maxwell theory carried out in \ref{sec:enhanced-half-space}.

\subsection{phase dressing-dressed condensation defects}
\label{sec:bf-condensation}

We now construct $\cU_f$ by higher gauging on the bulk spacelike slice $X$. A network of the operators \eqref{eq:bf-holonomies} is specified by a pair of forms $u=(u_p,\widehat u_q)$ (not necessarily exact) as follows
\[
 \cU_u(X)=\exp\left[\frac{i}{2\pi}\int_X
       \big(u_p\wedge\widehat b-b\wedge\widehat u_q\big)\right].
\]
For instance, a $q$-cycle $\Sigma_q\subset X$ with
$u_p=2\pi y\,\delta_{\Sigma_q}$ and $\widehat u_q=0$ gives
$\cU_u=\widehat W_y(\Sigma_q)$, where $\delta_{\Sigma_q}$ is its
Poincar\'e dual, satisfying
$\int_X\delta_{\Sigma_q}\wedge\widehat b=\int_{\Sigma_q}\widehat b$. The commutators computed in the previous section fix their fusion to
\begin{equation}
 \cU_u\cU_v=e^{-\frac i2 K_X(u,v)}\cU_{u+v}.
\label{eq:bf-weyl}
\end{equation}
where $K_X$ is the bulk pairing in \eqref{eq:bf-pairing}. In order to define the higher-gauging condensation defect, we sum over flat networks, $\dd u_p=\dd\widehat u_q=0$, weighting each
configuration by a topological linear pairing, which we call phase dressing, of the additive group of network fields,
\begin{equation}
 \cC_{X,f}=\cN\int\cD u\,
       e^{-\frac i2 K_X(f,u)}\,\cU_u .
\label{eq:bf-phase dressing}
\end{equation}
The undecorated defect corresponds to $f=0$. By \eqref{eq:bf-weyl} \footnote{The factor of $1/2$ in the phase dressing is chosen so that fusion with
$\cC_{X,0}$ produces a shift by $f$ for the physical termination
considered below.},
\[
 \cC_{X,0}=\cN\int\cD u\,\cU_u,\qquad
 \cU_{f/2}\,\cC_{X,0}\,\cU_{f/2}^{-1}=\cC_{X,f}.
\]
In fact, for flat networks and exact $f$, Stokes'
theorem gives the linear topological pairing between the flat higher-form gauge fields that we integrate over in the condensation procedure and the fixed background smaering forms that parametrize the enhanced symmetry transformation,
\[
 K_X(f,u)=\frac{1}{2\pi}\int_\Sigma
 \big((-1)^p u_p\wedge\mu_{q-1}-\lambda_{p-1}\wedge\widehat u_q\big).
\]
This phase dressing is thus sensitive only to the boundary of the network. The boundary conditions on the networks and the normalization in the
contractible case are fixed in section~\ref{sec:bf-fusion}.

For the remainder of this section, we provide an alternative action formulation of the defect $\cC_{X,f}$ cutting the bulk
$Y_{d+1}$ along $X$ at $t=0$. We denote by $b_L$ and $b_R$ the limits
of $b$ as $t\to0^-$ and $t\to0^+$, respectively. We write
$\Delta b=b_R-b_L$ and $\bar b=(b_R+b_L)/2$, and similarly for the
other fields and gauge parameters. Introducing real Lagrange multipliers $\chi_{p-1}$ and
$\widehat\chi_{q-1}$ for flatness, the defect action on $X$ is
\begin{equation}
\begin{aligned}
 S_X[f]=\frac{1}{2\pi}\int_X\Big[
   &-\Delta b\wedge\overline{\widehat b}
    +u_p\wedge\big(\overline{\widehat b}
                  +\dd\widehat\chi_{q-1}-\tfrac12\widehat f_q\big)\\
   &-\big(\bar b+\dd\chi_{p-1}-\tfrac12 f_p\big)
           \wedge\widehat u_q\Big].
\end{aligned}
\label{eq:bf-wall}
\end{equation}
Bulk fields passing through the defect are subject of matching conditions following from
stationarity of the total action bulk+defect action:
\[
 S_{\rm tot}=S_{\rm BF}+S_X[f],\qquad
 \left.\delta S_{\rm tot}\right|_X
 =\left.\delta S_{\rm BF}\right|_X+\delta S_X[f]=0 .
\]
Here $S_{\rm BF}$ includes the two bulk regions on either side of $X$,
and its boundary variation on $X$ is
\[
 \begin{aligned}
 \left.\delta S_{\rm BF}\right|_X
 &=\frac{1}{2\pi}\int_X
 \big(\delta b_R\wedge\widehat b_R-\delta b_L\wedge\widehat b_L\big)\\
 &=\frac{1}{2\pi}\int_X
 \big(\delta\Delta b\wedge\overline{\widehat b}
     +\delta\bar b\wedge\Delta\widehat b\big).
 \end{aligned}
\]
The variation proportional to $\delta\Delta b$ cancels. Varying the
averages, the two network fields and the multipliers then gives
\begin{equation}
\begin{aligned}
 \Delta b&=u_p ,&
 \bar b&=\tfrac12 f_p-\dd\chi_{p-1},&
 \dd u_p&=0 ,\\
 \Delta\widehat b&=\widehat u_q ,&
 \overline{\widehat b}&=\tfrac12\widehat f_q-\dd\widehat\chi_{q-1},&
 \dd\widehat u_q&=0 .
\end{aligned}
\label{eq:bf-matching}
\end{equation}
For $f=0$, the average equations in \eqref{eq:bf-matching} give
\[
 b_R=-b_L-2\dd\chi_{p-1},\qquad
 \widehat b_R=-\widehat b_L-2\dd\widehat\chi_{q-1}.
\]
In the interior this is charge conjugation up to a gauge transformation.
For exact $f$, redefining the multipliers by
$\chi_{p-1}\mapsto\chi_{p-1}-\lambda_{p-1}/2$ and
$\widehat\chi_{q-1}\mapsto\widehat\chi_{q-1}-\mu_{q-1}/2$ removes $f$
from the matching conditions. 

\subsection{Boundary conditions and fusion}
\label{sec:bf-fusion}

\begin{figure}[h]
\centering
\resizebox{\linewidth}{!}{%
\begin{tikzpicture}[x=1cm,y=1cm,font=\normalsize,
   line join=round,line cap=round,
   inner sep=2pt,outer sep=0pt]

 \definecolor{slicefill}{RGB}{226,239,245}
 \definecolor{sliceedge}{RGB}{178,209,228}
 \colorlet{wall}{teal!78!black}
 \colorlet{netu}{blue!76!black}
 \colorlet{netv}{red!78!black}

 \foreach \offset/\lift in {0/1.55,7.35/0}{
  \begin{scope}[shift={(\offset,0)}]

   \ifdim\lift pt>0pt

    \draw[fill=slicefill,draw=sliceedge,line width=.4pt]
      (0,0)--(4.10,0)--(6.70,1.50)
      --(2.60,1.50)--cycle;

   \else

    \draw[fill=slicefill!75!white,
          draw=sliceedge,line width=.4pt]
      (0,0)--(2.05,0)--(4.65,1.50)
      --(2.60,1.50)--cycle;

    \draw[fill=slicefill,draw=sliceedge,line width=.4pt]
      (2.05,0)--(4.10,0)--(6.70,1.50)
      --(4.65,1.50)--cycle;

   \fi

   \begin{scope}[shift={(2.05,\lift)},
      x={(2.60cm,1.50cm)},y={(0cm,1cm)}]

    \pgfmathsetmacro{\wallheight}{3.35-\lift}

    \path[top color=teal!10,bottom color=teal!19,
          draw=teal!75,line width=.65pt]
      (0,0)--(1,0)--(1,\wallheight)
      --(0,\wallheight)--cycle;

    \draw[wall,line width=1.15pt]
      (0,0)--(1,0);

    \node[wall,above=5pt] at (.5,\wallheight)
      {$\cC_{X,f}$};

    \ifdim\lift pt>0pt

     \node[wall,left=5pt] at (0,0) {$\Sigma$};

     \foreach \pos/\ink/\op in {
       .25/netu/{\widehat W_y},
       .75/netv/{W_x}
     }{
      \begin{scope}[shift={(\pos,0)}]

       \draw[\ink,line width=.95pt]
         (0,.25)
         .. controls (-.23,.25) and (-.23,1.50)
         .. (0,1.50)
         .. controls (.23,1.50) and (.23,.25)
         .. (0,.25)--cycle;

       \node[\ink] at (0,.875) {$\op$};

      \end{scope}
     }

    \else

     \node[wall,below=5pt] at (0,0) {$\Sigma$};

     \foreach \pos/\ink/\op in {
       .25/netu/{\widehat W_y},
       .75/netv/{W_x}
     }{
      \begin{scope}[shift={(\pos,0)}]

       \draw[\ink,line width=.95pt]
         (-.14,0)
         .. controls (-.14,.65) and (-.20,1.45)
         .. (-.20,2.00)
         .. controls (-.20,2.95) and (.20,2.95)
         .. (.20,2.00)
         .. controls (.20,1.45) and (.14,.65)
         .. (.14,0);

       \node[\ink] at (0,1.70) {$\op$};

       \foreach \endpt in {-.14,.14}
        \filldraw[fill=\ink,draw=white,line width=.5pt]
          (\endpt,0) circle (2.1pt);

      \end{scope}
     }

    \fi

   \end{scope}

   \node at (5.60,1.13) {$M_d$};

   \ifdim\lift pt=0pt
    \node at (1.55,.58) {$L$};
    \node at (4.05,.43) {$R$};
   \fi

   \ifdim\lift pt>0pt

    \node at (3.35,-.92)
      {$u_p|_\Sigma=\widehat u_q|_\Sigma=0$};

   \else

    \node at (3.35,-.92)
      {$\chi_{p-1}|_\Sigma
        =\widehat\chi_{q-1}|_\Sigma=0$};

   \fi

  \end{scope}
 }

\end{tikzpicture}%
}
\caption{Two terminations of the condensation defect
on $X$ (teal).
On the left, $\Sigma=\partial X$ lies in the interior.
The symmetry operators cannot end there and the phase dressing
is trivial.
On the right, $\Sigma$ lies on the physical boundary $M_d$,
locally separating it into two regions $L$ and $R$.
The symmetry operators can now end on $\Sigma$ and the
phase dressing can be nontrivial.}
\label{fig:bf-terminations}
\end{figure}
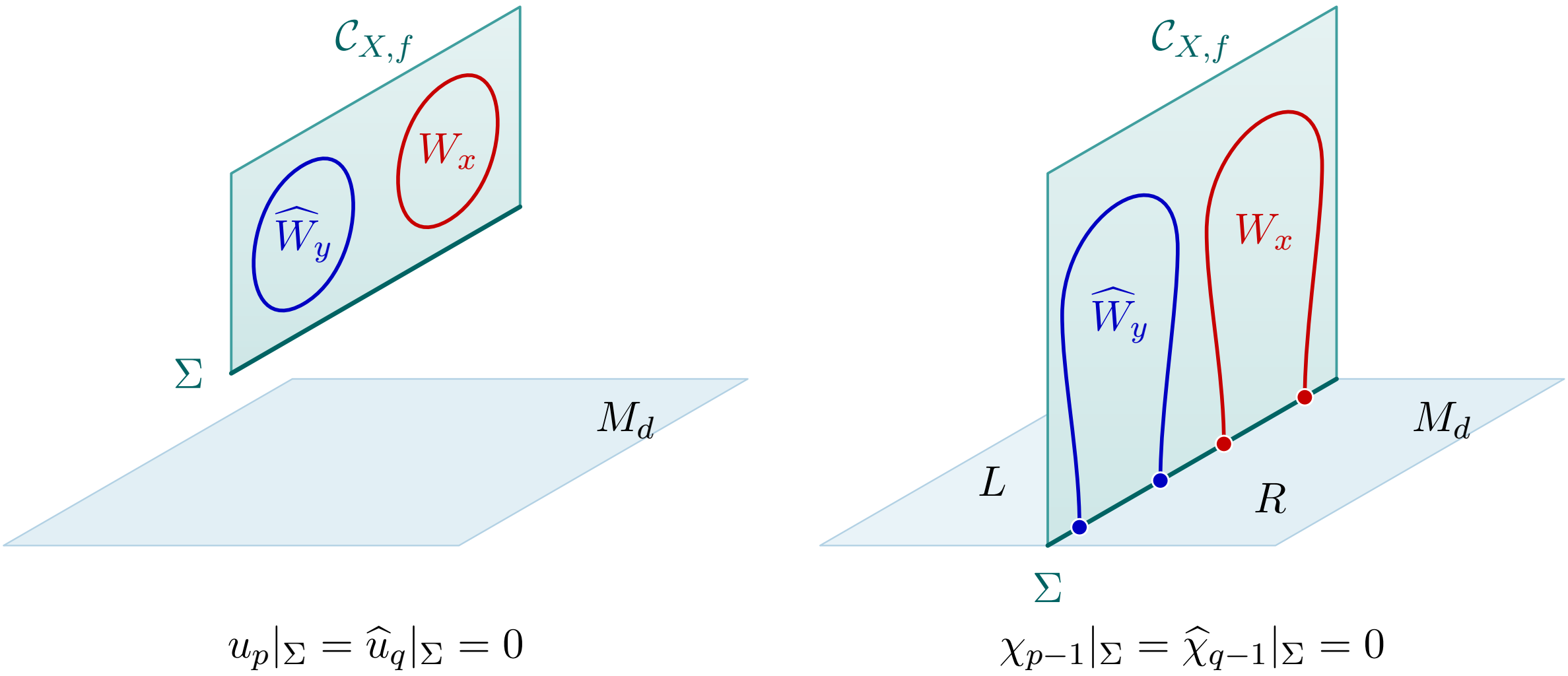

The effect of the decoration depends on whether $\Sigma=\partial X$
lies in the interior of the SymTFT bulk or on the physical boundary
$M_d$, as shown in figure~\ref{fig:bf-terminations}.

\paragraph{Termination in the interior.}
Suppose first that $X$ is a subregion of a larger spatial slice, with
$\Sigma=\partial X$ in its interior. Since $b$ and $\widehat b$ are
closed on the full slice, their jumps, extended by zero outside $X$,
must also be closed. Let $\Theta_X$ be the Heaviside step function,
equal to one inside $X$ and zero outside it. Then
\[
 \dd(\Theta_X u_p)=\Theta_X\dd u_p+\dd\Theta_X\wedge u_p .
\]
The second term is supported on $\Sigma$. Requiring it to vanish for both jumps gives
\[
 u_p|_\Sigma=\widehat u_q|_\Sigma=0 .
\]
The same equations follow by freely varying the boundary values of
the multipliers in \eqref{eq:bf-wall}. Their boundary values cannot
be fixed at an interior termination without restricting bulk gauge
transformations. The phase dressing is then trivial, $K_X(f,u)=0$, as
follows directly from its boundary expression above. On a ball,
$H^p(X,\Sigma;\bR)=H^q(X,\Sigma;\bR)=0$, so all such networks are pure
gauge and the normalized fusion reduces to the identity defect.

More generally, the flat networks modulo relative gauge transformations
are labelled by $H^p(X,\Sigma;\bR)\oplus H^q(X,\Sigma;\bR)$.
In the product of two condensations, set $w=u+v$ in
\eqref{eq:bf-weyl}. Integrating over $v$ gives a Fourier delta imposing
$K_X(w,v)=0$ for every relative class $v$. By Poincar\'e--Lefschetz
duality this is equivalent to the vanishing of the images of both
components of $w$ in absolute cohomology. Thus $w$ admits primitives
whose restrictions $\rho_{p-1},\widehat\rho_{q-1}$ to $\Sigma$ are
closed. Applying \eqref{eq:bf-gauss} to these primitives gives
\begin{equation}
 \cC_{X,f}\cC_{X,h}\propto
 \int\cD[\rho]\,\cD[\widehat\rho]\,
 \exp\left[\frac{i}{2\pi}\int_\Sigma
 \big(\rho_{p-1}\wedge\widehat b-(-1)^p b\wedge\widehat\rho_{q-1}\big)\right].
\label{eq:bf-interior-fusion}
\end{equation}
The brackets denote closed forms modulo restrictions of closed forms
on $X$. Up to the formal group volume, the right-hand side is the
identity if $b$ and $\widehat b$ are exact on $X$, as on a ball. For
nontrivial topology it can instead impose a constraint on bulk flux
sectors. Thus the interior fusion is independent of $f$ and $h$, but
need not be the identity on the full bulk Hilbert space.

\paragraph{Termination on the physical boundary.}
Let now $\Sigma$ lie on the physical boundary $M_d$. Under independent
gauge transformations on the two sides of $X$, the jump and average
equations in \eqref{eq:bf-matching} are preserved by
\[
 \begin{aligned}
 u_p&\mapsto u_p+\dd\Delta\alpha_{p-1},&
 \chi_{p-1}&\mapsto\chi_{p-1}-\bar\alpha_{p-1},\\
 \widehat u_q&\mapsto\widehat u_q+\dd\Delta\widehat\alpha_{q-1},&
 \widehat\chi_{q-1}&\mapsto
     \widehat\chi_{q-1}-\overline{\widehat\alpha}_{q-1}.
 \end{aligned}
\]
For the gauge redundancies, the parameters vanish on $M_d$. Substituting
these transformations
in \eqref{eq:bf-wall}, and dropping total derivatives on $X$ whose
boundary integrals vanish, gives the gauge variation
\[
 \delta_{\rm gauge} S_X[f]= -\frac{1}{2\pi}\int_X
 \big(b_R\wedge\dd\widehat\alpha_{q-1,R}
      -b_L\wedge\dd\widehat\alpha_{q-1,L}\big)
 =-\left.\delta_{\rm gauge} S_{\rm BF}\right|_X .
\]
Thus $\left.\delta_{\rm gauge}S_{\rm tot}\right|_X=0$.
For arbitrary variations, after imposing \eqref{eq:bf-matching}, the
remaining contribution from the defect to the total variation is
\[
 \left.\delta S_X[f]\right|_\Sigma
 =\frac{1}{2\pi}\int_\Sigma
 \big((-1)^p u_p\wedge\delta\widehat\chi_{q-1}
       -\delta\chi_{p-1}\wedge\widehat u_q\big).
\]
Since $\bar\alpha_{p-1}|_\Sigma=
\overline{\widehat\alpha}_{q-1}|_\Sigma=0$, the boundary values of the
multipliers are gauge invariant. We can therefore make this variation
vanish by fixing them to zero,
\begin{equation}
 \chi_{p-1}|_\Sigma=\widehat\chi_{q-1}|_\Sigma=0
\label{eq:bf-termination}
\end{equation}
and leave the boundary values of $u_p,\widehat u_q$ free. Since the
pullback to $\Sigma$ commutes with the exterior derivative,
\[
 \dd\chi_{p-1}|_\Sigma=\dd\widehat\chi_{q-1}|_\Sigma=0,\qquad
 2\bar b|_\Sigma=f_p|_\Sigma,\qquad
 2\overline{\widehat b}|_\Sigma=\widehat f_q|_\Sigma,
\]
where the last two equations follow from \eqref{eq:bf-matching}.
Thus the defect implements the affine reflection on $\Sigma$,
\begin{equation}
 \boxed{\quad b_R=-b_L+\dd\lambda_{p-1},\qquad
 \widehat b_R=-\widehat b_L+\dd\mu_{q-1}.\quad}
\label{eq:bf-reflection}
\end{equation}
The redefinition of the multipliers that removes $f$ in the bulk
would change \eqref{eq:bf-termination} for generic boundary smearings.
This is why the phase dressing survives at the physical boundary.

To compute the operator, take $X$ to be a ball , so that there is
only one boundary component $\Sigma$ and the closed network fields
and spatial BF fields are exact on $X$. Suppressing form degrees, integrating over $\overline{\widehat b}$ sets $u_p=\Delta b$.
Write $\widehat u_q=-2\dd a$ and $b_{L,R}=\dd P_{L,R}$, with $a$ a
$(q-1)$-form. The terms
involving the multipliers vanish by flatness and
\eqref{eq:bf-termination}. Stokes' theorem then gives the boundary action
\begin{equation}
 I_f[P_R,P_L,a]=\frac{1}{2\pi}\int_\Sigma
 \left[(P_R+P_L-\lambda)\wedge\dd a
       -\frac12(P_R-P_L)\wedge\dd\mu\right].
\label{eq:bf-edge-action}
\end{equation}
The integral over $a$ fixes $P_R+P_L=\lambda$ modulo closed forms. The kernel of this defect can then be written as
\begin{equation}
 \langle P_R|\cC_f|P_L\rangle
 =\delta[P_R+P_L-\lambda]\,
  \exp\left[-\frac{i}{4\pi}\int_\Sigma
                 (P_R-P_L)\wedge\dd\mu\right]\, ,
\label{eq:bf-kernel}
\end{equation}
where all delta functions act on potentials modulo closed forms.

\paragraph{Fusion.}
For comparison, inserting $\cU_f$ in \eqref{eq:bf-edge-kinetic}
gives the action on the cut
\[
 \frac{1}{2\pi}\int_\Sigma
 \big[(\lambda-\Delta P)\wedge\dd\widehat P-\bar P\wedge\dd\mu\big].
\]
Integrating over $\widehat P$ sets $\Delta P=\lambda$ and leaves
the phase determined by the second term. Placing $\cC_h$ on the incoming side and $\cC_f$ on the outgoing side,
as in figure~\ref{fig:bf-reflections},
In the limit of vanishing separation, the first kernel fixes the
intermediate potential $P_I=\lambda'-P_L$. The second then gives
$P_R-P_L=\lambda-\lambda'$. On this support the two phases combine as
\begin{equation*}
\begin{aligned}
 &(P_R-P_I)\wedge\dd\mu+(P_I-P_L)\wedge\dd\mu'\\
 &\qquad=(P_R+P_L)\wedge\dd(\mu-\mu')
             -\lambda'\wedge\dd\mu+\lambda\wedge\dd\mu' .
\end{aligned}
\end{equation*}
The first term reproduces the phase of the translation by $f-h$.
The last two terms give the central phase. Thus we obtain the fusion rules 
\begin{equation}
 \boxed{\quad
 \cC_f\cC_h=e^{\frac i2 K_\Sigma(f,h)}\cU_{f-h},\qquad
 \cC_f^2=\unit,\qquad \cC_f\cC_0=\cU_f .
 \quad}
\label{eq:bf-fusion}
\end{equation}
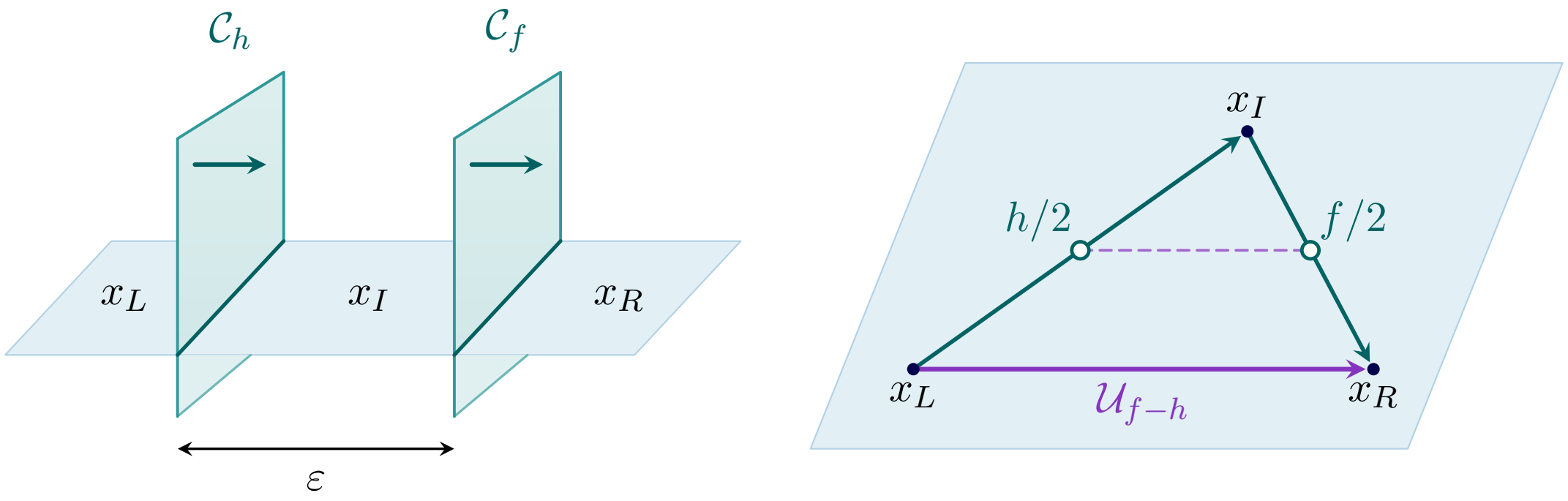
\begin{figure}[h]
\centering
\begin{tikzpicture}[x=1cm,y=1cm,font=\normalsize,line join=round,line cap=round,
   inner sep=1.5pt,outer sep=0pt]
 \definecolor{slicefill}{RGB}{226,239,245}
 \definecolor{sliceedge}{RGB}{178,209,228}
 \definecolor{chargepurple}{RGB}{132,52,190}
 \colorlet{wall}{teal!78!black}
 \draw[fill=slicefill,draw=sliceedge,line width=.4pt]
   (0,1.338)--(.96,2.368)--(6.65,2.368)--(5.69,1.338)--cycle;
 \begin{scope}[x=15.74cm,y=4.52cm]
   \MaxwellFusionSheet{.099}{teal}{.010}{.051}
   \MaxwellFusionSheet{.258}{teal}{.010}{.051}
 \end{scope}
 \node[wall] at (2.04,4.27) {$\cC_h$};
 \node[wall] at (4.54,4.27) {$\cC_f$};
 \node at (1.08,1.85) {$x_L$};
 \node at (3.29,1.85) {$x_I$};
 \node at (5.55,1.85) {$x_R$};
 \draw[stealth-stealth,line width=.65pt] (1.56,.49)--(4.06,.49);
 \node at (2.81,.20) {$\varepsilon$};
 \begin{scope}[shift={(7.28,0)}]
  \draw[fill=slicefill,draw=sliceedge,line width=.4pt]
    (0,.49)--(1.40,3.98)--(6.80,3.98)--(5.40,.49)--cycle;
  \coordinate (L) at (.93,1.21);
  \coordinate (I) at (3.95,3.36);
  \coordinate (R) at (5.09,1.21);
  \coordinate (H) at ($(L)!.5!(I)$);
  \coordinate (F) at ($(I)!.5!(R)$);
  \draw[chargepurple!75,densely dashed,line width=.68pt] (H)--(F);
  \draw[wall,line width=1.05pt,-stealth,shorten >=2pt] (L)--(I);
  \draw[wall,line width=1.05pt,-stealth,shorten >=2pt] (I)--(R);
  \draw[chargepurple,line width=1.2pt,-stealth,shorten >=2pt] (L)--(R);
  \foreach \point in {L,I,R} \fill[blue!30!black] (\point) circle (1.6pt);
  \foreach \point in {H,F}
   \filldraw[fill=white,draw=wall,line width=.9pt] (\point) circle (2.2pt);
  \node[wall,above left=1pt] at (H) {$h/2$};
  \node[wall,above right=1pt] at (F) {$f/2$};
  \node[below=2pt] at (L) {$x_L$};
  \node[above=2pt] at (I) {$x_I$};
  \node[below=2pt] at (R) {$x_R$};
  \node[chargepurple,below=2pt] at ($(L)!.5!(R)$) {$\cU_{f-h}$};
 \end{scope}
\end{tikzpicture}
\caption{Fusion of two decorated defects. For
$x=(b,\widehat b)|_\Sigma$, the first reflection gives $x_I=h-x_L$
and the second gives $x_R=f-x_I$. The phase-space diagram on the right
shows that $x_R-x_L=f-h$ is twice the displacement between the two
centers. The central phase in \eqref{eq:bf-fusion} drops out of the
action on the fields.}
\label{fig:bf-reflections}
\end{figure}
Equation \eqref{eq:bf-fusion} thus provides an
interpretation of the enhanced symmetry operators in
terms of higher gauging. The defects $\cC_f$ and $\cC_0$
gauge the same higher-form symmetries on $X$, but with
different weights for the symmetry networks.
Upon fusion, the condensation is undone, while the
relative phase dressing produces the enhanced symmetry
transformation $\cU_f$. Its centrally extended algebra
is inherited from the mixed anomaly of the higher-form
symmetries. Finally, notice that for the boundary condition $b_t=\widehat b_t=0$ on $M_d$,
flatness implies that the boundary values of $b$ and $\widehat b$
are time independent. At fixed smearing, both defects and hence
their fusion product $\cU_f$ are therefore invariant under
displacements along $\partial_t$ away from other insertions.

\subsection{The Maxwell singleton}
\label{sec:bf-maxwell}

We now take $d=4$, $p=q=2$ and ask which of the boundary generators
in \eqref{eq:bf-gauss} remain conserved in Maxwell theory realized as relative theory of the $\bR \times \bR$ BF SymTFT. Following \cite{Bonetti:2025dvm}, we then replace the boundary condition
on the time components by a metric-dependent one. On the Lorentzian
boundary $M_4$ we add
\begin{equation}
 S_{\rm phys}=-\frac{1}{2e^2}\int_{M_4}B_2\wedge\ast B_2
              -\frac{\theta}{8\pi^2}\int_{M_4}B_2\wedge B_2 .
\label{eq:bf-singleton-action}
\end{equation}
The variation of $B_2$ is free on $M_4$. The boundary term in the
variation of $S_{\rm BF}+S_{\rm phys}$ is
\[
 \frac{1}{2\pi}\int_{M_4}\delta B_2\wedge
 \left(\widehat B_2-\frac{\theta}{2\pi}B_2
                  -\frac{2\pi}{e^2}\ast B_2\right).
\]
Identifying $B_2|_{M_4}=F$, we obtain
\begin{equation}
 \boxed{\quad
 B_2|_{M_4}=F=2\pi\ast J_m,\qquad
 \widehat B_2|_{M_4}=\frac{\theta}{2\pi}F+\frac{2\pi}{e^2}\ast F
                  =2\pi\ast J_e .
 \quad}
\label{eq:bf-singleton}
\end{equation}
while bulk flatness gives $\dd F=\dd\ast F=0$. We restrict to the sector
without electric or magnetic flux, with trivial bundle and flat
modes removed. Thus $F=\dd A$ and $P_1=A|_{\Sigma_3}$.
For example, on a slab
$M_4\times[z_0,z_1]$ with $B_2|_{z_0}=0$ and physical boundary at
$z_1$, the potential is obtained directly from the bulk field,
\begin{equation}
 A=\int_{z_0}^{z_1}\iota_{\partial_z} B_2\,\dd z,\qquad
 \dd A=B_2|_{z_1}-B_2|_{z_0}=F .
\label{eq:bf-maxwell-potential}
\end{equation}
The second equality follows from Cartan's identity and $\dd B_2=0$. The kinetic term evaluated on the singleton boundary \eqref{eq:bf-edge-kinetic} gives the canonical momentum
$\Pi=-\widehat b/(2\pi)=-\ast J_e|_{\Sigma_3}$, in agreement with \eqref{eq:bf-singleton}. To see how it enters the Hamiltonian,
take the product metric on $\bR_t\times\Sigma_3$ and denote the
spatial Hodge star by $\ast_\Sigma$. The spatial part of
\eqref{eq:bf-singleton} gives
\begin{equation}
 \widehat b-\frac{\theta}{2\pi}b
 =-\frac{2\pi}{e^2}\ast_\Sigma b_t.
 \label{eq:bf-singleton-spatial}
\end{equation}
To obtain the Hamiltonian, we combine the boundary term
$\frac{1}{2\pi}\int_{\Sigma_3} b_t\wedge\widehat b$
arising from \eqref{eq:bf-split} with the Maxwell boundary
Lagrangian in \eqref{eq:bf-singleton-action}.
The field $b_t$ enters algebraically and can therefore be
eliminated using \eqref{eq:bf-singleton-spatial}.
The resulting Hamiltonian is 
\begin{equation}
 H=\frac{1}{4\pi}\int_{\Sigma_3}\left[
 \frac{2\pi}{e^2}b\wedge\ast_\Sigma b+
 \frac{e^2}{2\pi}\left(\widehat b-\frac{\theta}{2\pi}b\right)
 \wedge\ast_\Sigma\left(\widehat b-\frac{\theta}{2\pi}b\right)\right].
\label{eq:bf-maxwell-hamiltonian}
\end{equation}

\paragraph{Conserved charges.}
In the notation of \eqref{eq:maxwell-real-charges}, let
$\lambda_1=\zeta_1^{(e)}$ and $\mu_1=\zeta_1^{(m)}$.
Substituting \eqref{eq:bf-singleton} into \eqref{eq:bf-gauss} yields
\begin{equation}
 \cQ_f\big|_{\rm Gauss}
 =\int_{\Sigma_3}\Big(\zeta_1^{(e)}\wedge\ast J_e
                     -\zeta_1^{(m)}\wedge\ast J_m\Big)
 =\cQ_{\boldsymbol{\zeta}} .
\label{eq:bf-maxwell-charge}
\end{equation}
Thus $(\lambda_1,\mu_1)$ smear $(J_e,-J_m)$. This accounts for
the sign of the off-diagonal entry in section~\ref{sec:bf-charges}. To compute the commutator of two charges
$\cQ_{\boldsymbol{\zeta}}$ and $\cQ_{\boldsymbol{\eta}}$,
we identify $h=(\dd\eta_1^{(e)},\dd\eta_1^{(m)})$.
Using \eqref{eq:bf-pairing} and integrating by parts on
$\Sigma_3$, which has no boundary, we obtain
\[
 K_{\Sigma_3}(f,h)=\frac{1}{2\pi}\int_{\Sigma_3}
 \Big(\eta_1^{(e)}\wedge\dd\zeta_1^{(m)}
     -\zeta_1^{(e)}\wedge\dd\eta_1^{(m)}\Big)
 =\frac{1}{2\pi}\int_{\Sigma_3}\boldsymbol{\zeta}^{\mathsf T}
       \wedge\boldsymbol{\Omega}\,\dd\boldsymbol{\eta}.
\]
We then recover the central extension
\eqref{eq:maxwell-real-charge-algebra} from the symplectic structure induced on the physical
boundary by the bulk BF action, as encoded in the kinetic
term \eqref{eq:bf-edge-kinetic}.

We now ask which of these charges generate transformations
that preserve the Maxwell boundary condition.
Extending the smearings to $M_4$, the transformations generated
by $\cQ_f$ are
\[
 B_2\mapsto B_2+\dd\zeta_1^{(e)},\qquad
 \widehat B_2\mapsto\widehat B_2+\dd\zeta_1^{(m)}.
\]
Requiring the transformed fields to satisfy the boundary
condition \eqref{eq:bf-singleton} gives
\begin{equation}
 \boxed{\quad
 \dd\zeta_1^{(m)}
  =\frac{\theta}{2\pi}\dd\zeta_1^{(e)}
   +\frac{2\pi}{e^2}\ast\dd\zeta_1^{(e)}
 \quad\Longleftrightarrow\quad
 \dd\boldsymbol{\zeta}=\mathsf I_\tau\ast\dd\boldsymbol{\zeta}.
 \quad}
\label{eq:bf-maxwell-selection}
\end{equation}
Here $\mathsf I_\tau$ is the matrix defined in
\eqref{eq:maxwell-twisted}. This is precisely the condition
for the integrand of \eqref{eq:bf-maxwell-charge} to be closed
for every source-free Maxwell configuration. By Stokes' theorem, the charge $\cQ_{\boldsymbol{\zeta}}$
is therefore independent of time, with the spacetime profile
$\boldsymbol{\zeta}$ held fixed and provided there is no flux
through spatial infinity. From the SymTFT perspective, the conservation of the enhanced
Maxwell charges is equivalent to the requirement that the corresponding bulk gauge transformations preserve the physical
boundary condition.

\paragraph{Condensation on the Maxwell boundary.}
For $P_1=A|_{\Sigma_3}$, integrating by parts in
\eqref{eq:bf-edge-action} gives
\begin{equation}
 I_{\boldsymbol{\zeta}}=\frac{1}{2\pi}\int_{\Sigma_3}\Big[
 a_1\wedge\big(F_L+F_R-\dd\zeta_1^{(e)}\big)
 +\frac12\zeta_1^{(m)}\wedge(F_L-F_R)\Big] .
\label{eq:bf-maxwell-reflection}
\end{equation}
This is precisely the wall \eqref{eq:maxwell-decorated-conjugation} of
section~\ref{sec:enhanced-half-space}. The relative coefficient of the
two couplings follows from the midpoint prescription in the BF theory.
In particular, fusing with $\cC=\cC_{\boldsymbol{0}}$ sets
$A_I=-A_L$ in the decorated kernel and gives
\begin{equation}
 \langle A_R|\cC_{\boldsymbol{\zeta}}\cC|A_L\rangle
 =\delta[A_R-A_L-\zeta_1^{(e)}]\,
  \exp\left[-\frac{i}{4\pi}\int_{\Sigma_3}
          \zeta_1^{(m)}\wedge(F_R+F_L)\right],
\label{eq:bf-maxwell-translation}
\end{equation}
in agreement with \eqref{eq:maxwell-fused-kernel}. More generally,
\eqref{eq:bf-fusion} becomes
\begin{equation}
 \boxed{\quad
 \cC_{\boldsymbol{\zeta}}\cC_{\boldsymbol{\eta}}
 =\exp\left[\frac{i}{4\pi}\int_{\Sigma_3}
 \boldsymbol{\zeta}^{\mathsf T}\wedge\boldsymbol{\Omega}\,
 \dd\boldsymbol{\eta}\right]\cU_{\boldsymbol{\zeta}-\boldsymbol{\eta}},
 \qquad
 \cC_{\boldsymbol{\zeta}}\cC=\cU_{\boldsymbol{\zeta}} .
 \quad}
\label{eq:bf-maxwell-fusion}
\end{equation}
For an admissible spacetime profile the reflection acts by
$F_R=-F_L+\dd\zeta_1^{(e)}$. Charge conjugation preserves the stress
tensor, whereas a generic shift by a Maxwell solution changes it.
Conservation of $\cQ_{\boldsymbol{\zeta}}$ ensures invariance under
deformations of the support at fixed spacetime profile, away from
insertions and in the absence of flux through any other boundary.

\section{From corner charges to asymptotic symmetries}
\label{sec:sec5}

We now extend the construction of section~\ref{sec:sec4}
to Maxwell theory on a spatial slice with boundary.
In section~\ref{sec:bf-corner} we construct a junction of the SymTFT
supporting both electric and magnetic corner charges and derive
the fusion rule \eqref{eq:corner-fusion}. In section~\ref{sec:bf-asymptotic} we take the junction to null
infinity and obtain the asymptotic symmetry operators from this
fusion rule. Finally, in section~\ref{sec:bf-asymptotic-invertibility} we show
how the invertibility of a defect at null infinity can depend on
the electromagnetic memory sector.

\subsection{Corner charges from the SymTFT}
\label{sec:bf-corner}
\begingroup
\ifreviewred\setlength{\emergencystretch}{3em}\fi
\renewcommand{\reviewink}{\ifreviewred\color{blue}\hypersetup{linkcolor=blue,citecolor=blue,urlcolor=blue}\fi}

We now take the physical spacetime $M_4=\bR_t\times\Sigma_3$
to have a timelike boundary $\bR_t\times S$. For related constructions
of SymTFTs on manifolds with boundaries and corners, see
\cite{CordovaHolfesterOhmori:2024,ChoiRayhaunZheng:2024,BhardwajCopettiPajerSchaferNameki:2024,CveticEtAl:2024,GarciaEtxebarriaHuertasUranga:2024,Bonetti:2025dvm}.
We also take $\Sigma_3$ to be a round ball with
$S=\partial\Sigma_3\simeq S^2$ and use the product metric.
In the conventions of \eqref{eq:bf-maxwell-charge}, let
$\zeta_1^{(e)}=\dd\epsilon$ and $\zeta_1^{(m)}=\dd\eta$,
where $\epsilon,\eta$ are smooth time-independent functions
on $S$, extended into the ball.
Since $\dd\boldsymbol{\zeta}=0$, the condition
\eqref{eq:bf-maxwell-selection} is automatically satisfied. However, this does not trivialize the enhanced charges, since $\Sigma_3$ has a boundary. In fact, in the absence of sources, Stokes' theorem applied to
the Maxwell integral in \eqref{eq:bf-maxwell-charge} gives
\begin{equation}
 \cQ_{\boldsymbol{\zeta}}(\Sigma_3)
 =\underbrace{\oint_S\epsilon\,\ast J_e}_{Q_e[\epsilon]}
  +\underbrace{\left(-\oint_S\eta\,\ast J_m\right)}_{Q_m[\eta]}
 =\frac{1}{2\pi}\oint_S\big(\epsilon\,\widehat b-\eta\,b\big).
\label{eq:corner-charge}
\end{equation}
Here $b=F|_{\Sigma_3}$ and
$\widehat b=(\frac{\theta}{2\pi}F+\frac{2\pi}{e^2}\ast F)|_{\Sigma_3}$.
To interpret the two terms in \eqref{eq:corner-charge} as symmetry generators we need a symmetry boundary
condition that retains both conjugate coordinates, as well as patching conditions at the corners of the SymTFT bulk. 
For related constructions of the Maxwell phase space
with electric and magnetic boundary degrees of freedom,
see \cite{FreidelPranzetti:2018,HosseinzadehSerajSheikhJabbari:2018,MathieuTeh:2021}.

\paragraph{The SymTFT junction.} We now specialize the geometry introduced in
section~\ref{sec:bf-charges} to
$X_4=\Sigma_3\times I$, with $I=[z_0,z_1]$.
Here $z$ parametrizes the extra SymTFT direction,
distinct from the physical time coordinate $t$.
The full five-dimensional bulk is therefore
$Y_5=\bR_t\times\Sigma_3\times I$. The Maxwell field lives
on $\Bphys=M_4\times\{z_1\}$ while the symmetry boundary is $\Bsym=M_4\times\{z_0\}$.
At fixed time, the symmetry face
at $z_0$ and the lateral face $\Gamma=S\times I$ form
$D=(\Sigma_3\times\{z_0\})\cup\Gamma$, with $\partial D=-S$.
The Maxwell and lateral faces meet at the junction
$\mathrm{J}=\bR_t\times S$ as in figure~\ref{fig:bf-corner}.
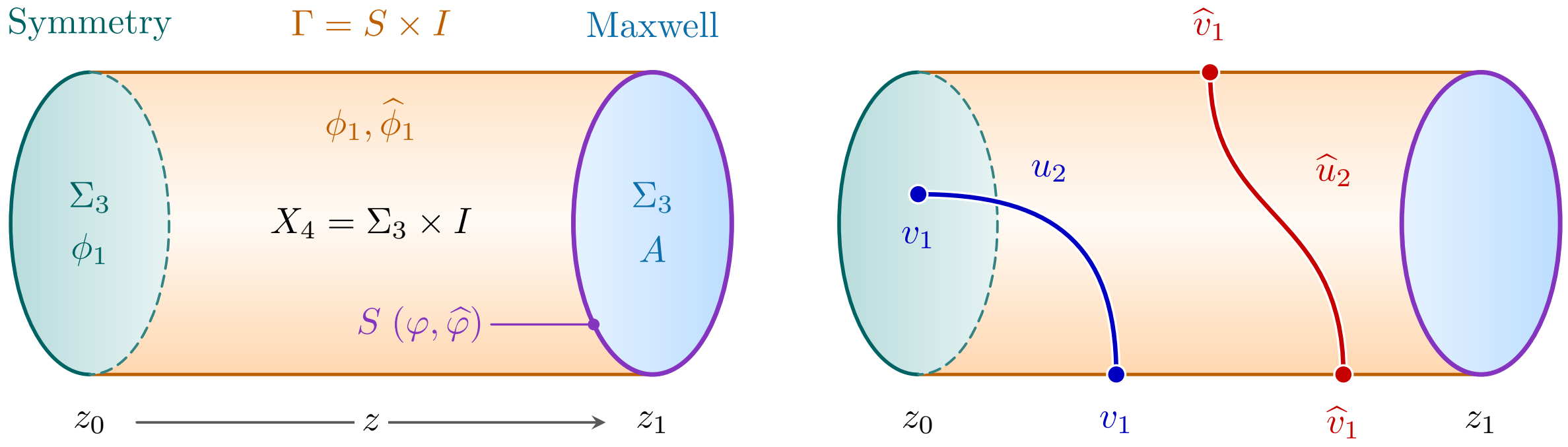
\begin{figure}
\resizebox{\linewidth}{!}{%
\begin{tikzpicture}[x=1cm,y=1cm,font=\small,line join=round,line cap=round,
   inner sep=2pt,outer sep=0pt]
 \definecolor{chargepurple}{RGB}{132,52,190}
 \colorlet{symface}{teal!78!black}
 \colorlet{physface}{RoyalBlue!85!black}
 \colorlet{sideface}{orange!74!black}
 \colorlet{netu}{blue!76!black}
 \colorlet{netv}{red!78!black}
 \foreach \offset in {0,7.95}{
  \begin{scope}[shift={(\offset,0)}]
   \path[top color=orange!23,bottom color=orange!31,middle color=orange!4]
     (0,1.45)--(5.4,1.45)
     arc[start angle=90,end angle=-90,x radius=.76cm,y radius=1.45cm]
     --(0,-1.45)
     arc[start angle=-90,end angle=-270,x radius=.76cm,y radius=1.45cm]
     --cycle;
   \foreach \y in {-1.45,1.45}
     \draw[sideface,line width=.9pt] (0,\y)--(5.4,\y);
   \path[left color=teal!28,right color=teal!10]
     (0,0) ellipse [x radius=.76cm,y radius=1.45cm];
   \draw[symface,line width=1pt] (0,1.45)
     arc[start angle=90,end angle=270,x radius=.76cm,y radius=1.45cm];
   \draw[symface!80,densely dashed,line width=.7pt] (0,1.45)
     arc[start angle=90,end angle=-90,x radius=.76cm,y radius=1.45cm];
   \path[left color=RoyalBlue!10,right color=RoyalBlue!26,
         draw=chargepurple,line width=1.25pt]
     (5.4,0) ellipse [x radius=.76cm,y radius=1.45cm];
   \node at (0,-1.91) {$z_0$};
   \node at (5.4,-1.91) {$z_1$};
  \end{scope}
 }
 \node[symface] at (0,1.91) {Symmetry};
 \node[sideface] at (2.70,1.91) {$\Gamma=S\times I$};
 \node[physface] at (5.4,1.91) {Maxwell};
 \node[symface] at (0,.25) {$\Sigma_3$};
 \node[symface] at (0,-.25) {$\phi_1$};
 \node[physface] at (5.4,.25) {$\Sigma_3$};
 \node[physface] at (5.4,-.25) {$A$};
 \node[sideface] at (2.70,.99) {$\phi_1,\widehat\phi_1$};
 \node at (2.70,0) {$X_4=\Sigma_3\times I$};
 \node[chargepurple] (junction) at (3.17,-.97)
   {$S\;(\varphi,\widehat\varphi)$};
 \draw[chargepurple,line width=.6pt] (junction.east)--(4.835,-.97);
 \fill[chargepurple] (4.835,-.97) circle (1.6pt);
 \draw[black!65,-stealth,line width=.7pt] (.45,-1.91)--(4.95,-1.91)
   node[midway,fill=white,text=black] {$z$};
 \begin{scope}[shift={(7.95,0)}]
  \draw[netu,line width=1.2pt,preaction={draw=white,line width=2.4pt}]
    (0,.28) .. controls (1.25,.28) and (1.90,-.16) .. (1.90,-1.45);
  \draw[netv,line width=1.2pt,preaction={draw=white,line width=2.4pt}]
    (2.80,1.45) .. controls (2.80,.02) and (4.08,.14) .. (4.08,-1.45);
  \foreach \pos/\ink in {{(0,.28)}/netu,{(1.90,-1.45)}/netu,
                         {(2.80,1.45)}/netv,{(4.08,-1.45)}/netv}
    \filldraw[fill=\ink,draw=white,line width=.6pt] \pos circle (2.5pt);
  \node[netu] at (1.26,.50) {$u_2$};
  \node[netu] at (0,-.14) {$v_1$};
  \node[netu] at (1.90,-1.91) {$v_1$};
  \node[netv] at (3.99,.51) {$\widehat u_2$};
  \node[netv] at (2.80,1.91) {$\widehat v_1$};
  \node[netv] at (4.08,-1.91) {$\widehat v_1$};
 \end{scope}
\end{tikzpicture}%
}
\caption{Three-dimensional sections of $X_4=\Sigma_3\times I$ at fixed time.
The symmetry face (teal) and the lateral face $\Gamma$ (orange) form $D$.
The purple rim represents the junction sphere $S\simeq S^2$ where $\Gamma$
meets the Maxwell face (blue). On the right, the dots mark the endpoints
of the $u_2$ network on $D$ and of the $\widehat u_2$ network on $\Gamma$,
with endpoint fields $v_1$ and $\widehat v_1$, respectively.}
\label{fig:bf-corner}
\end{figure}
We add to the BF action and the Maxwell boundary action
\eqref{eq:bf-singleton-action} the following action on the
topological faces:
\begin{equation}
\begin{aligned}
 2\pi S_{\rm top}
 &=-\int_{\bR_t\times D}(B_2-\dd\phi_1)\wedge\widehat B_2\\
 &\quad-\int_{\bR_t\times\Gamma}
 (B_2-\dd\phi_1)\wedge(\widehat B_2-\dd\widehat\phi_1).
\end{aligned}
\label{eq:corner-faces}
\end{equation}
Here $B_2,\widehat B_2$ are the real BF fields and $\phi_1$,
$\widehat\phi_1$ are $U(1)$ connections on trivial bundles.
The connection $\phi_1$ of the symmetry boundary
\cite{Paznokas:2025auw} is extended over $\bR_t\times D$,
while $\widehat\phi_1$ lives only on $\bR_t\times\Gamma$.
Under the bulk gauge transformations \eqref{eq:bf-action} and their
own $U(1)$ gauge transformations, they transform as
\[
 \phi_1\mapsto\phi_1+\alpha_1+\dd s,\qquad
 \widehat\phi_1\mapsto\widehat\phi_1+\widehat\alpha_1+\dd\widehat s .
\]
Here $s$ and $\widehat s$ are scalar gauge parameters. Requiring $\delta(S_{\rm BF}+S_{\rm phys}+S_{\rm top})=0$
for variations supported in the interiors of the topological faces gives
\[
 B_2|_{\bR_t\times D}=\dd\phi_1,\qquad
 \widehat B_2|_{\bR_t\times\Gamma}=\dd\widehat\phi_1.
\]
On the round sphere, define the scalars $\varphi$ and
$\widehat\varphi$ by separating the gradient part of each
connection:
\[
 \dd_S\ast_S(\phi_1|_S-\dd_S\varphi)=0,\qquad
 \dd_S\ast_S(\widehat\phi_1|_S-\dd_S\widehat\varphi)=0.
\]
Here $\dd_S$ and $\ast_S$ are the exterior derivative and
Hodge star on $S$. To retain the electric flux, we fix the time
component of $\phi_1$ at the junction, since varying it freely
would set $\widehat b|_S=0$. We couple the magnetic flux to
$\widehat\varphi$ by adding the junction term
\begin{equation}
 S_{\rm J}=\frac{1}{2\pi}\int\dd t\oint_S
           \dot{\widehat\varphi}\,\dd_S\phi_1 .
\label{eq:corner-junction}
\end{equation}
We now vary the full action
$S_{\rm BF}+S_{\rm phys}+S_{\rm top}+S_{\rm J}$.
After imposing the flatness conditions
$\dd B_2=\dd\widehat B_2=0$ following from \eqref{eq:bf-action},
the Maxwell boundary condition \eqref{eq:bf-singleton},
and the boundary conditions on the topological faces
following from \eqref{eq:corner-faces}, the only remaining
spatial boundary contribution is at the junction $\mathrm{J}$.
With fixed time endpoints, stationarity requires
\begin{equation}
 \begin{aligned}
 &\left.\delta(S_{\rm BF}+S_{\rm phys}
             +S_{\rm top}+S_{\rm J})\right|_{\mathrm{J}}\\
 &\quad=\frac{1}{2\pi}\int\dd t\oint_S
 \big[\delta\phi_1\wedge
   \big(\dd_S\dot{\widehat\varphi}-\widehat b_t\big)
       -\delta\widehat\varphi\,\dot b\big]
 =0.
 \end{aligned}
\label{eq:corner-variation}
\end{equation}
Varying the spatial components of $\phi_1$ on $S$ and
$\widehat\varphi$ independently gives
$\dot b|_S=0$ and $\widehat b_t|_S=\dd_S\dot{\widehat\varphi}$.
Flatness gives $\dot{\widehat b}|_S=\dd_S\widehat b_t=0$.
The two flux densities can be nonzero, but each is conserved
pointwise. This junction singles out the time direction.

To identify the transformations generated by \eqref{eq:corner-charge},
we first reduce the kinetic term of the BF action. At fixed time,
flatness $\dd b=0$ in \eqref{eq:bf-split} implies $b=\dd P_1$,
since $X_4$ is contractible.
The boundary condition $b|_D=\dd\phi_1$ following from
\eqref{eq:corner-faces} then gives
$\dd(P_1|_D-\phi_1)=0$.
Since $D$ is also contractible, $P_1|_D-\phi_1$ is exact
and can be removed by a gauge choice for $P_1$.
We can therefore set $P_1|_D=\phi_1$.
Identifying $A=P_1|_{\Sigma_3}$, we obtain
$A|_S=\phi_1|_S$.

Integrating the bulk BF term by parts cancels the contribution
on $D$ against \eqref{eq:corner-faces}, so the terms of the
reduced Lagrangian containing the time derivatives of $A$ and
$\widehat\varphi$ are
\begin{equation}
 2\pi L_{\rm kin}=-\int_{\Sigma_3}\dot A\wedge\widehat b
                    +\oint_S\dot{\widehat\varphi}\,b .
\label{eq:corner-kinetic}
\end{equation}
The first term is the BF kinetic term \eqref{eq:bf-edge-kinetic}
on the Maxwell face $\Bphys$. The second comes
from the junction action \eqref{eq:corner-junction}, using
$\dd_S\phi_1=b|_S$.
We extend $\varphi$ from $S$ into $\Sigma_3$ and write $A=A'+\dd\varphi$.
Using $\dd\widehat b=0$ and Stokes' theorem in \eqref{eq:corner-kinetic},
we obtain the contribution of the two corner scalars
\begin{equation}
 L_{\rm corner}=\frac{1}{2\pi}\oint_S
 \big(-\dot\varphi\,\widehat b+\dot{\widehat\varphi}\,b\big).
\label{eq:corner-momenta}
\end{equation}
%
We quotient by transformations preserving the boundary conditions
with $\alpha_1=\widehat\alpha_1=0$ on $\Bphys$ and $s=\widehat s=0$
on $S$ modulo constants. The time-independent boundary values
$(s,\widehat s)|_S=(\epsilon,\eta)$ instead shift
$(\varphi,\widehat\varphi)$ and leave $F$ fixed. In the convention
$\cU^{-1}A\cU=A+\dd\epsilon$, the kinetic term
\eqref{eq:corner-momenta} identifies $Q_e[\epsilon]$ and $Q_m[\eta]$
in \eqref{eq:corner-charge} as the generators of shifts of
$\varphi$ and $\widehat\varphi$, respectively. They commute since
each shift preserves both fluxes.

\Needspace{7\baselineskip}
To check that the fluxes are independent, take static Maxwell fields
\begin{equation*}
 b=\ast_\Sigma\dd V,\qquad b_t=\dd W,\qquad
 \widehat b=\frac{\theta}{2\pi}b-\frac{2\pi}{e^2}\ast_\Sigma\dd W ,
\end{equation*}
with $V,W$ harmonic on the ball. In this example we set the fixed time
component of $\phi_1$ to zero at the junction.
Let $r$ be the radial coordinate on the ball and
$\mathrm{vol}_S$ the area form on $S$. The two flux densities are
\[
 b|_S=(\partial_r V)|_S\,\mathrm{vol}_S,\qquad
 \widehat b|_S=
 \left(\frac{\theta}{2\pi}\partial_r V
      -\frac{2\pi}{e^2}\partial_r W\right)\bigg|_S
      \mathrm{vol}_S.
\]
Thus any choice of the two flux densities determines the
normal derivatives of $V$ and $W$ at $S$. The only constraint
on these data is that each total flux vanishes, by Gauss' law.
For each spherical harmonic $Y_{\ell m}$ with $\ell\geq1$,
the desired normal derivatives can be obtained independently
by taking $V$ and $W$ proportional to $r^\ell Y_{\ell m}$.
The junction equations hold with
$\dot\varphi=W|_S$ and
$\dot{\widehat\varphi}=(\frac{\theta}{2\pi}W+\frac{2\pi}{e^2}V)|_S$
modulo constants. Thus every nonconstant angle mode in
\eqref{eq:corner-momenta} pairs with an independent flux.

\paragraph{Condensation and fusion.}
We now recover the corner transformations by fusing condensation
defects. Since $\dd\boldsymbol{\zeta}=0$, the bulk phase dressing in
\eqref{eq:bf-phase dressing} is trivial. We therefore introduce a
phase dressing depending on the endpoints of the networks.
To this end, we allow the flat network fields $u_2,\widehat u_2$
to end on $D$ and $\Gamma$, respectively, as shown in
figure~\ref{fig:bf-corner}.
We introduce the endpoint one-forms $v_1$ on $D$ and
$\widehat v_1$ on $\Gamma$, satisfying
\begin{equation}
 u_2|_D=\dd v_1,\qquad
 \widehat u_2|_\Gamma=\dd\widehat v_1 .
\label{eq:corner-networks}
\end{equation}
At fixed time, the network fields obey the same flatness
conditions and boundary conditions on the topological faces
of $X_4$ as the BF fields.
As in the derivation of \eqref{eq:corner-kinetic}, we solve
these conditions and express the physical and network fields
in terms of their independent data on $\Sigma_3$ and $S$:
\[
 x=(A,\widehat b,\widehat\varphi),\qquad
 u=(w_1,\widehat u_2|_{\Sigma_3},\sigma).
\]
Here $w_1$ is constructed in the same way as $A$:
we write $u_2$ as the exterior derivative of a one-form
on $X_4$, choose this one-form to coincide with $v_1$ on $D$,
and denote its restriction to $\Sigma_3$ by $w_1$.
In particular,
\[
 \dd w_1=u_2|_{\Sigma_3},\qquad w_1|_S=v_1|_S.
\]
The scalar $\sigma$ is defined by the exact part
$\dd_S\sigma$ of $\widehat v_1|_S$, in analogy with
$\widehat\varphi$.
We identify configurations differing by a gradient of
$A$ or $w_1$ whose pullback to $S$ vanishes.
The scalars $\widehat\varphi$ and $\sigma$ are defined
modulo constants.
These data determine the networks modulo gauge transformations.
Indeed, since $X_4$ and $\Sigma_3$ are contractible, two flat network
fields with the same pullback to $\Sigma_3$ differ by an exact form
whose primitive can be chosen to vanish on $\Sigma_3$.
Once the bulk network fields coincide, any remaining
differences between the endpoint one-forms are exact,
since $H^1(D)=H^1(\Gamma)=0$.
The corresponding scalar boundary values on $S$ are fixed
modulo constants by $w_1$ and $\sigma$.

Conversely, every such configuration on $\Sigma_3$ and $S$
admits an extension into $X_4$.
For instance, writing
$\widehat u_2|_{\Sigma_3}=\dd\beta_1$, we can choose
\[
 \widehat u_2=\dd\big(\rho(z)\beta_1\big),\qquad
 \rho(z_0)=0,\qquad \rho(z_1)=1.
\]
The corresponding endpoint field on $\Gamma$ is
$\widehat v_1=(\rho(z)\beta_1)|_\Gamma$ up to a gradient,
which can be chosen to reproduce any given $\sigma$.

To construct the network insertion, we first extract the
symplectic structure from the kinetic term
\eqref{eq:corner-kinetic}. For two configurations $x$ and $y$,
with $b_x=\dd A_x$, we define
\[
 \mathcal P_x(y)=\frac{1}{2\pi}\left(
 -\int_{\Sigma_3} A_y\wedge\widehat b_x
 +\oint_S\widehat\varphi_y\,b_x\right),
 \qquad
 \omega(x,y)=\mathcal P_x(y)-\mathcal P_y(x).
\]
Here $\mathcal P$ is the symplectic potential,
so that $L_{\rm kin}=\mathcal P_x(\dot x)$,
and $\omega$ is the associated symplectic pairing.
Explicitly,
\[
 \begin{aligned}
 2\pi\omega(x,y)
 &=\int_{\Sigma_3}
 \left(A_x\wedge\widehat b_y-A_y\wedge\widehat b_x\right)\\
 &\quad+\oint_S
 \left(\widehat\varphi_y\,b_x-\widehat\varphi_x\,b_y\right).
 \end{aligned}
\]
For the fusion calculation we need $\omega$ to be nondegenerate
modulo gauge transformations. Suppose that $\omega(x,y)=0$ for every
admissible $y$. Varying $A_y$ and $\widehat b_y=\dd\beta_1$
independently, with $A_y$ and $\beta_1$ supported in the interior
of $\Sigma_3$, gives $\widehat b_x=b_x=0$ after integration by parts.
Since $\Sigma_3$ is contractible, $A_x=\dd\varphi_x$ and hence
\[
 2\pi\omega(x,y)=\oint_S
 \big(\varphi_x\,\widehat b_y-\widehat\varphi_x\,b_y\big)=0
 \qquad\forall\,y.
\]
The two flux densities on $S$ can be varied independently subject
only to vanishing total fluxes. Thus $\varphi_x$ and $\widehat\varphi_x$
are constant on $S$. Conversely, these configurations pair trivially
with every $y$, so the kernel consists precisely of the gauge
directions we quotient out.
In this notation the corner transformations and their generator
\eqref{eq:corner-charge} take the form
\[
 \begin{aligned}
 x&\mapsto x+f_\partial,\qquad f_\partial=(\dd\epsilon,0,\eta),\\
 \omega(f_\partial,x)
 &=\frac{1}{2\pi}\oint_S
 \big(\epsilon\,\widehat b-\eta\,b\big)
 =Q_e[\epsilon]+Q_m[\eta].
 \end{aligned}
\]
In analogy with \eqref{eq:bf-phase dressing}, we weight each
network by the phase dressing $\exp[i\omega(f_\partial,u)/2]$,
namely
\begin{equation}
 \exp\left[\frac{i}{4\pi}\oint_S
  (\epsilon\,\widehat u_2-\eta\,u_2)\right].
\label{eq:corner-phase dressing}
\end{equation}
As in section~\ref{sec:bf-condensation}, we write
$\Delta x=x_R-x_L$ and $\bar x=(x_R+x_L)/2$.
Following \eqref{eq:bf-wall}, we combine the kinetic term across
the defect, the network insertion and the phase dressing
\eqref{eq:corner-phase dressing} to obtain
\begin{equation}
\begin{aligned}
 I_{(\epsilon,\eta)}
 &=\mathcal P_{\bar x}(\Delta x)+\omega(u,\bar x)
   +\tfrac12\omega(f_\partial,u)\\
 &=\mathcal P_{\bar x}(\Delta x)+\omega(u,\bar x-f_\partial/2).
\end{aligned}
\label{eq:corner-symplectic-wall}
\end{equation}
Since the network variables are integrated over and
$\omega$ is nondegenerate on the space of gauge-inequivalent
configurations, their variation imposes
\[
 \omega(\delta u,\bar x-f_\partial/2)=0
 \quad\Longrightarrow\quad
 x_R+x_L=f_\partial.
\]
In terms of the physical fields and the corner scalar,
the matching conditions are therefore
\[
 A_R=-A_L+\dd\epsilon,\qquad
 \widehat b_R=-\widehat b_L,\qquad
 \widehat\varphi_R=-\widehat\varphi_L+\eta.
\]
This reflection preserves the Maxwell and junction
equations, since it reverses both fields and shifts the angles
by time-independent functions.

To compute the normalized fusion, we proceed as in
section~\ref{sec:bf-fusion}.\footnote{We regulate the
functional integrals by restricting the physical and network
fields to the same finite-dimensional subspace on which
$\omega$ is nondegenerate, including the corner transformations
under consideration and their conjugate flux modes.}
The network insertion is
\begin{equation}
 \mbox{{$\displaystyle
    \cU_u=\exp[i\omega(u,x)],
 $}}
\end{equation}
The commutator of the generators and the corresponding fusion relations are
\[
 [\omega(u,x),\omega(v,x)]
 =-i\omega(u,v)\,\unit,\qquad
 \cU_u\cU_v=e^{\frac{i}{2}\omega(u,v)}\cU_{u+v}.
\]
The decorated and undecorated condensation defects
are therefore
\[
 \cC_{(\epsilon,\eta)}
 =\cN\int\cD u\,e^{\frac{i}{2}\omega(f_\partial,u)}\cU_u,
 \qquad
 \cC=\cN\int\cD u\,\cU_u.
\]
Using the fusion relations and translating the integration variable
by $f_\partial$, we find
\[
 \cU_{f_\partial}\cC
 =\cN\int\cD u\,e^{\frac i2\omega(f_\partial,u)}\cU_{u+f_\partial}
 =\cC_{(\epsilon,\eta)},
\]
where we used $\omega(f_\partial,f_\partial)=0$.
To fix $\cN$, set $w=u+v$ in the product $\cC^2$.
At finite mode number, nondegeneracy of $\omega$ gives
$\int\cD u\,e^{\frac i2\omega(u,w)}\propto\delta[w]$.
Thus $\cC^2$ is proportional to the identity.
Normalizing $\cC^2=\unit$ as in \eqref{eq:bf-fusion}, we obtain
\begin{equation}
 \boxed{\quad \cC_{(\epsilon,\eta)}\,\cC\revision{=\cU_{f_\partial}}
 =\exp\!\big[i\big(Q_e[\epsilon]+Q_m[\eta]\big)\big]
 =\cU_{\boldsymbol{\zeta}}(\Sigma_3) .\quad}
\label{eq:corner-fusion}
\end{equation}
Thus the fusion of the two condensation defects produces
precisely the operator generating the electric and magnetic
corner transformations derived from the junction kinetic term.
This establishes the normalized fusion at finite mode number.
The continuum statement assumes a unitary representation of the
fusion relations with normalized charge conjugation as in
section~\ref{sec:bf-fusion}.

At finite radius the junction conditions \eqref{eq:corner-variation}
ensure that both corner charges are conserved. At null infinity,
radiation can change the charges from one cut to the next, as we
will see in \eqref{eq:scri-balance}.

\endgroup

\Needspace{8\baselineskip}
\subsection{Asymptotic charges from condensation defects}
\label{sec:bf-asymptotic}

The electric and magnetic asymptotic charges and their
realization on an extended Maxwell phase space have been
studied extensively in the literature
\cite{FreidelPranzetti:2018,Henneaux:2020nze}.
We now take the junction of section~\ref{sec:bf-corner} to null
infinity and determine how the operator in \eqref{eq:corner-fusion}
acts on the asymptotic phase space.
We consider source-free Maxwell theory in Minkowski space with
vanishing total electric and magnetic fluxes. Let $R=|\mathbf x|$
and $U=t-R$ be the radial coordinate and retarded time,
respectively. Future null infinity $\cI^+$ is the boundary reached
by outgoing light rays, taking $R\to\infty$ at fixed $U$ and
fixed angles. We denote by $S\simeq S^2$ the sphere at fixed $U$ on
$\cI^+\simeq\bR_U\times S^2$, and by $S_-$ the sphere in the limit
$U\to-\infty$. For Hamiltonian descriptions of electromagnetic soft
symmetries and the asymptotic phase space, see
\cite{HosseinzadehSerajSheikhJabbari:2018,RielloSchiavina:2023}.

\paragraph{The junction at null infinity.}
As in section~\ref{sec:bf-charges}, we decompose the pullbacks of the
BF fields to $\cI^+$ as
\[
 B_2=\dd U\wedge b_U+b,\qquad
 \widehat B_2=\dd U\wedge\widehat b_U+\widehat b,
\]
where $b_U,\widehat b_U$ are one-forms and $b,\widehat b$ are
two-forms on $S$. The Maxwell boundary condition
\eqref{eq:bf-singleton} and bulk flatness give
\begin{equation}
 \begin{aligned}
 \widehat b_U&=\frac{\theta}{2\pi}b_U
              -\frac{2\pi}{e^2}\ast_S b_U,\\
 \partial_U b&=\dd_S b_U,\qquad
 \partial_U\widehat b=\dd_S\widehat b_U,
 \end{aligned}
\label{eq:scri-singleton}
\end{equation}
where $\ast_S$ is the Hodge star on the unit sphere
and $\dd_S$ is its exterior derivative.

The one-form $b_U$ describes outgoing radiation, while $b$ and
$\widehat b$ are the magnetic and electric flux densities (with the
$\theta$ shift included in $\widehat b$). We assume
\[
 b_U=0\quad\text{for }U\notin[U_1,U_2],\qquad
 b=\widehat b=0\quad\text{for }U>U_2.
\]
By \eqref{eq:scri-singleton}, both flux densities are constant in
$U$ in the absence of radiation. Their values on $S_-$ are thus
those before the radiation.

For two spheres $S_1,S_2$ bounding a portion
$\mathcal N\subset\cI^+$, Stokes' theorem gives
\begin{equation}
 \left.\frac{1}{2\pi}\oint_S(\epsilon\,\widehat b-\eta\,b)
 \right|_{S_1}^{S_2}
 =\frac{1}{2\pi}\int_{\mathcal N}
 (\dd\epsilon\wedge\widehat B_2-\dd\eta\wedge B_2) .
\label{eq:scri-balance}
\end{equation}
Here $\epsilon,\eta$ are independent of $U$ and
$\partial\mathcal N=S_2-S_1$. Equation \eqref{eq:scri-balance} gives the change in the corner
charges \eqref{eq:corner-charge} due to radiation between the two cuts.

Imposing the junction conditions \eqref{eq:corner-variation}
throughout $\cI^+$ would exclude radiation. Indeed,
\[
 \partial_U b=\partial_U\widehat b=0
 \quad\Longrightarrow\quad
 \dd_S b_U=\dd_S\ast_S b_U=0
 \quad\Longrightarrow\quad b_U=0,
\]
where the last implication follows from $H^1(S^2;\bR)=0$.
We therefore impose the junction conditions only before the
radiation reaches the boundary of the ball. At time $t=T$,
we choose the radius of $\Sigma_3$ to be $T+U_0$, so that
\[
 U|_{\partial\Sigma_3}=-U_0.
\]
For sufficiently large $U_0$, the outgoing radiation is inside
the ball but has not yet reached its boundary. We keep the
radius fixed and impose the junction conditions for a short
time interval around $T$. Taking first $T\to\infty$ at fixed
$U_0$ and then $U_0\to\infty$, the boundary of the ball
approaches $S_-$.\footnote{At fixed
$U_0$ and spherical harmonic, the fluxes of regular outgoing
solutions differ from their asymptotic values by $O(1/T)$.
To impose the junction exactly at finite $T$, we interpolate the
Maxwell potentials and velocities near the boundary to the static
solutions of section~\ref{sec:bf-corner} with the same early fluxes,
preserving the Gauss constraints. The interpolation region is wider
than the time interval of the junction, so finite propagation speed
keeps the fields static near the boundary. We restrict to outgoing
modes for which this modification vanishes in the limit.}
In contrast, taking $R\to\infty$ at fixed $t$ would approach
spatial infinity.

\begin{figure}[h]
\centering
\resizebox{\textwidth}{!}{%
\begin{tikzpicture}[x=1cm,y=1cm,font=\small,
    line cap=round,line join=round]

\colorlet{radiation}{orange!75!black}
\colorlet{slice}{teal!78!black}
\colorlet{junction}{RoyalBlue!85!black}
\colorlet{endpoint}{purple!80!black}


\begin{scope}

 \node[font=\small\bfseries] at (3.2,5.9)
 {(a) Finite-radius junction};

 \fill[orange!20]
 (0,.5)--(4.5,5)--(3.8,5)--(0,1.2)--cycle;

 \draw[radiation] (0,.5)--(4.5,5);
 \draw[radiation] (0,1.2)--(3.8,5);

 \node[radiation,above] at (4.5,5) {$U_1$};
 \node[radiation,above] at (3.8,5) {$U_2$};

 \node[radiation,rotate=45] at (1.6,2.45)
 {Outgoing radiation};

 \draw[-stealth] (0,0)--(6.6,0)
 node[right] {$R$};

 \draw[-stealth] (0,0)--(0,5.35)
 node[above] {$t$};

 \draw[junction,dashed,-stealth]
 (1.2,0)--(6.2,5);

 \node[junction,rotate=45,below] at (2.1,.9)
 {$U=-U_0$};

 \draw[slice,line width=1.5pt]
 (0,2.2)--(3.4,2.2);

 \node[slice,below] at (1.7,2.2)
 {$\Sigma_3$};

 \node[left] at (0,2.2) {$T$};

 \draw[densely dotted]
 (3.4,1.85)--(3.4,0);

 \node[below] at (3.4,0)
 {$T+U_0$};

 \draw[junction,line width=2.5pt]
 (3.4,1.85)--(3.4,2.55);

 \node[junction,right] at (3.4,2.2)
 {$\mathrm J$};

 \draw[slice,dashed,opacity=.5]
 (0,3.65)--(4.85,3.65);

 \draw[junction,line width=2.5pt,opacity=.6]
 (4.85,3.3)--(4.85,4);

 \draw[junction,-stealth,line width=.9pt]
 (3.65,2.45)--(4.60,3.40)
 node[midway,right] {$T\to\infty$};

\end{scope}


\begin{scope}[shift={(7.8,0)},xscale=1.4]

 \node[font=\small\bfseries] at (1.35,5.9)
 {(b) Asymptotic limit};

 \draw[gray]
 (0,0)--(0,5.4)--(2.7,2.7)--cycle;

 \node[above] at (0,5.4) {$i^+$};
 \node[below] at (0,0) {$i^-$};
 \node[left] at (0,1.9) {$R=0$};

 \draw[junction,line width=1.2pt]
 (0,5.4)--(2.7,2.7);

 \node[junction,above right] at (1.35,4.05)
 {$\cI^+$};

 \node[gray,below right] at (1.35,1.35)
 {$\cI^-$};

 \fill[orange!20]
 (0,2.8)--(1.3,4.1)--(.875,4.525)
 --(0,3.65)--cycle;

 \draw[radiation]
 (0,2.8)--(1.3,4.1);

 \draw[radiation]
 (0,3.65)--(.875,4.525);

 \node[radiation,font=\scriptsize,align=center]
 at (.45,3.75) {Outgoing\\radiation};

 \draw[junction,dashed]
 (0,1.1)--(2.15,3.25);

 \draw[slice,line width=1.5pt]
 (0,3.7)..controls (.45,3.38) and (.98,3.00)..
 (1.45,2.55);

 \node[slice,below] at (.65,3.15)
 {$\Sigma_3$};

 \draw[junction,line width=2.5pt]
 (1.50,2.32)--(1.40,2.78);

 \node[junction,below] at (1.50,2.32)
 {$\mathrm J$};

 \draw[junction,-stealth,line width=1pt]
 (1.53,2.63)--(2.07,3.17);

 \fill[junction]
 (2.15,3.25) circle (1.5pt);

 \node[junction,above right,font=\scriptsize]
 at (2.15,3.25) {$U=-U_0$};

 \node[junction,below right,font=\scriptsize]
 at (1.7,2.75) {$T\to\infty$};

 \draw[endpoint,-stealth,line width=1.5pt]
 (2.23,3.17)--(2.61,2.79);

 \node[endpoint,right,font=\scriptsize]
 at (2.30,3.15) {$U_0\to\infty$};

 \fill[endpoint]
 (2.7,2.7) circle (2.5pt);

 \node[endpoint,right] at (2.7,2.7)
 {$S_-$};

 \node[below] at (2.7,2.7)
 {$i^0$};

\end{scope}

\end{tikzpicture}%
}
\caption{The junction construction at null infinity.
Left: the junction $\mathrm J$ is imposed on the boundary
of the spatial ball $\Sigma_3$ before the outgoing radiation
reaches it.
Right: taking $T\to\infty$ at fixed $U_0$ brings the boundary
of the ball to $\cI^+$ at $U=-U_0$. The subsequent limit
$U_0\to\infty$ brings it to $S_-$, the past endpoint of
future null infinity.
The angular directions are suppressed.}
\label{fig:bf-asymptotic-junction}
\end{figure}
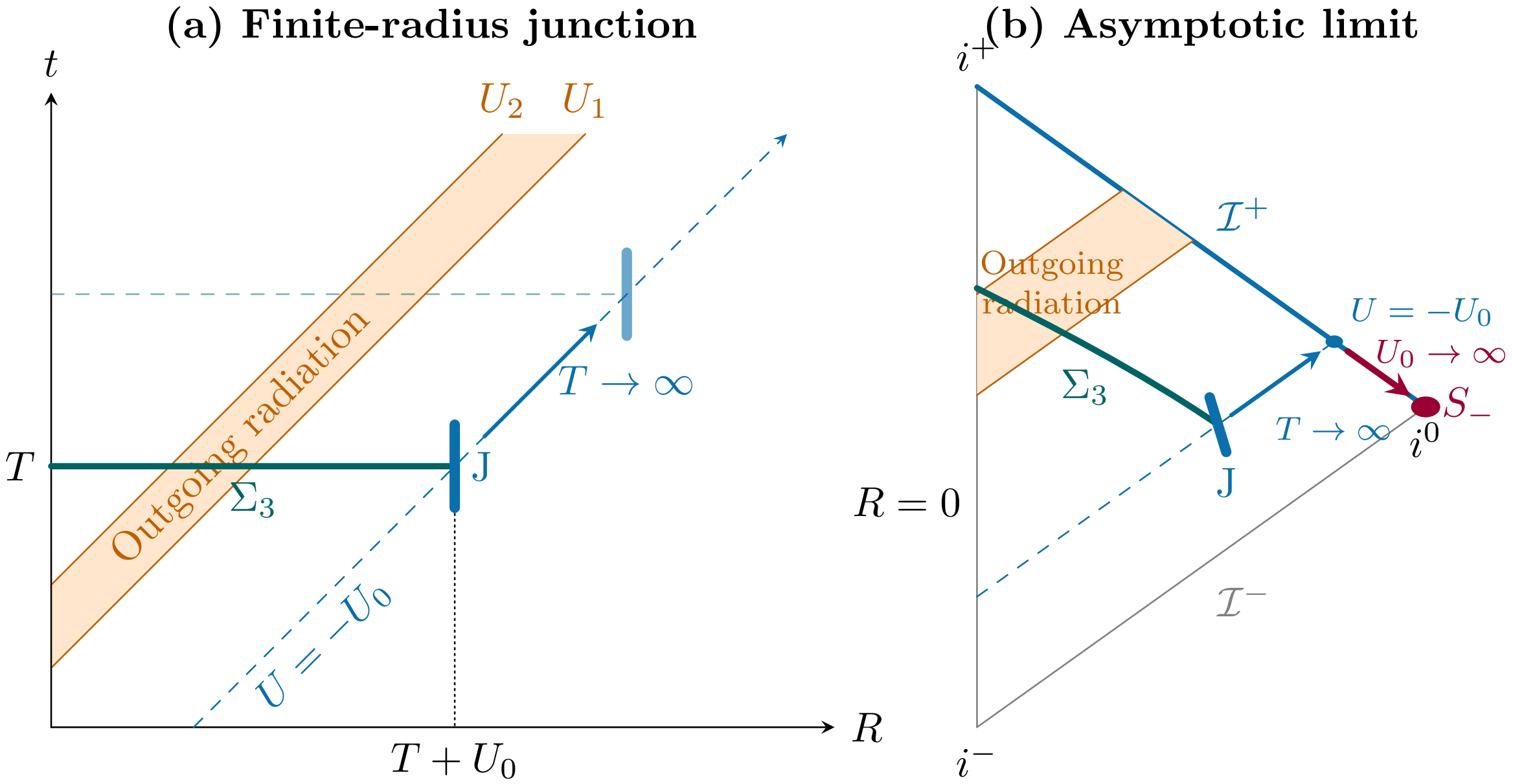
The limiting spatial slice has orientation opposite to $\cI^+$
and boundary $S_-$. In the gauge $A_U=0$ we have
\[
 b=\dd_S A,\qquad b_U=\partial_U A.
\]
We restrict to the outgoing modes for which the finite-radius
symplectic pairing has a nondegenerate limit, with symplectic
potential obtained from \eqref{eq:corner-kinetic}:
\begin{equation}
 \mathcal P_x(y)=\frac{1}{2\pi}\left(
 -\int_{-\infty}^{+\infty}\dd U\oint_S A_y\wedge\widehat b_{U,x}
 +\oint_{S_-}\widehat\varphi_y\,b_x\right).
\label{eq:scri-potential}
\end{equation}
As before, $\omega(x,y)=\mathcal P_x(y)-\mathcal P_y(x)$.
The exact part of $A|_{S_-}$ is $\dd_S\varphi$, and
$\widehat\varphi$ is the second corner scalar inherited from the
junction. Both scalars are defined modulo constants. Integrating
\eqref{eq:scri-singleton} and using the vanishing late fluxes gives
\[
 \begin{aligned}
 b|_{S_-}&=-\dd_S\int_{-\infty}^{+\infty}\dd U\,b_U,\\
 \left(\widehat b-\frac{\theta}{2\pi}b\right)\bigg|_{S_-}
 &=\frac{2\pi}{e^2}\dd_S\ast_S
       \int_{-\infty}^{+\infty}\dd U\,b_U.
 \end{aligned}
\]
The co-exact and exact parts of the integrated one-form determine
$b$ and $\widehat b-\frac{\theta}{2\pi}b$, respectively, on $S_-$.
The two early fluxes can thus be varied independently, subject to
$\oint_{S_-}b=\oint_{S_-}\widehat b=0$. Since their late values
vanish, they encode the magnetic and electric memory.
As in section~\ref{sec:bf-corner}, we consider
\[
 f_\partial=(\dd_S\epsilon,0,\eta),\qquad
 \varphi\mapsto\varphi+\epsilon,\qquad
 \widehat\varphi\mapsto\widehat\varphi+\eta,
\]
with $F$ fixed. From \eqref{eq:scri-potential} we obtain
\begin{equation}
 \begin{aligned}
 \omega(f_\partial,x)
 &=-\mathcal P_x(f_\partial)\\
 &=\frac{1}{2\pi}\left(
 \int_{-\infty}^{+\infty}\dd U\oint_S\dd_S\epsilon\wedge\widehat b_U
 -\oint_{S_-}\eta\,b\right)\\
 &=\frac{1}{2\pi}\oint_{S_-}(\epsilon\,\widehat b-\eta\,b)
 =Q_e[\epsilon]+Q_m[\eta].
 \end{aligned}
\label{eq:scri-generators}
\end{equation}
In the last line we used \eqref{eq:scri-singleton} and the
vanishing late fluxes. The asymptotic charges therefore generate
independent shifts of the two corner scalars at fixed $F$.
The magnetic generator comes from the junction term
\eqref{eq:corner-junction}.

\paragraph{Fusion at null infinity.}
We take the same limit in \eqref{eq:corner-fusion}, restricting the
physical and network fields to the same finite-dimensional space
of outgoing modes, including $f_\partial$.\footnote{Generic
finite-radius networks need not have outgoing limits. We retain
only modes for which the symplectic pairing converges and remains
nondegenerate. In particular, incoming modes and modes with angular
momentum growing with $T$ are not included.}
The network fields satisfy \eqref{eq:scri-singleton}, and the
phase dressing \eqref{eq:corner-phase dressing} becomes
\[
 \exp\left[\frac{i}{2}\omega(f_\partial,u)\right]
 =\exp\left[\frac{i}{4\pi}\oint_{S_-}
 (\epsilon\,\widehat u_2-\eta\,u_2)\right].
\]
With the potential \eqref{eq:scri-potential}, the wall action
\eqref{eq:corner-symplectic-wall} gives
\[
 \begin{aligned}
 I_{(\epsilon,\eta)}
 &=\mathcal P_{\bar x}(\Delta x)+\omega(u,\bar x-f_\partial/2),\\
 \omega(\delta u,\bar x-f_\partial/2)&=0
 \quad\Longrightarrow\quad x_R+x_L=f_\partial.
 \end{aligned}
\]
The same normalized fusion as in \eqref{eq:corner-fusion}
therefore gives
\begin{equation}
 \boxed{\quad \cC_{(\epsilon,\eta)}\,\cC
 =\exp\left[\frac{i}{2\pi}\oint_{S_-}
 (\epsilon\,\widehat b-\eta\,b)\right].\quad}
\label{eq:scri-fusion}
\end{equation}
This realizes the asymptotic charges through condensation fusion
on the chosen finite set of outgoing modes.

\paragraph{Action of the asymptotic operators.}
Representations with different memories are inequivalent
\cite{Prabhu:2022zcr}. In a sector with fixed early fluxes, the right-hand side of
\eqref{eq:scri-fusion} acts on the radiative states by a phase,
equal to one for zero memory. On a direct integral over memory
sectors, this phase acts by multiplication.
For the Hamiltonian interpretation of memory in terms
of superselection sectors, see also \cite{RielloSchiavina:2023}.

We now return to the extended phase space, where the memory
can vary.
To separate the radiation from the memory along the lines of the canonical
decomposition discussed in \cite{Bousso:2017dny}, we parametrize
the magnetic and electric flux densities as
\begin{equation}
 b=\dd_S\ast_S\dd_S\psi_m,\qquad
 \widehat b-\frac{\theta}{2\pi}b
 =\frac{2\pi}{e^2}\dd_S\ast_S\dd_S\psi_e.
\end{equation}
The scalars $\psi_{e,m}$ are defined modulo constants,
which we fix by requiring their average on $S$ to vanish.
Using \eqref{eq:scri-singleton}, the radiation is given by
\[
 b_U=\ast_S\dd_S\partial_U\psi_m
      -\dd_S\partial_U\psi_e.
\]
The early values $\psi_{e,m}|_{S_-}$ determine the memory.
To separate these from the remaining radiative degrees
of freedom, we introduce an auxiliary smooth function
$h(U)$ satisfying
\[
 h(-\infty)=1,\qquad h(+\infty)=0,\qquad
 \int\dd U\,h'=-1,
\]
where $h'=\partial_U h$ has compact support.
Subtracting the memory profile, we define
\[
 \psi_{e,m}^h=\psi_{e,m}-h\,\psi_{e,m}|_{S_-},
 \qquad
 \lim_{U\to\pm\infty}\psi_{e,m}^h=0.
\]
The scalars $\psi_{e,m}^h$ thus describe radiation
with vanishing memory. Substituting this decomposition into the symplectic
pairing obtained from \eqref{eq:scri-potential} gives
mixed terms between the memory and the radiation
$\psi_{e,m}^h$. These terms can be removed by redefining
the corner scalars as
\begin{equation}
 \begin{aligned}
 \varphi^h&=\varphi+2\int\dd U\,h'\psi_e^h,\\
 \widehat\varphi^h&=\widehat\varphi+\int\dd U\,h'
 \left(\frac{\theta}{\pi}\psi_e^h
       -\frac{4\pi}{e^2}\psi_m^h\right).
 \end{aligned}
 \label{eq:scri-dressed}
\end{equation}
The dressed scalars $\varphi^h,\widehat\varphi^h$ are
conjugate to the early electric and magnetic fluxes,
respectively, and commute with the radiation
$\psi_{e,m}^h$. Their form thus follows from the
symplectic structure induced by the SymTFT and the
junction term. The choice of $h$ only specifies the
decomposition between memory and radiation.

Since the dressed corner scalars are conjugate to
the early electric and magnetic fluxes, the asymptotic
charges $Q_e[\epsilon]+Q_m[\eta]$ generate the shifts
\[
 \varphi^h\mapsto\varphi^h+\epsilon,\qquad
 \widehat\varphi^h\mapsto\widehat\varphi^h+\eta,
\]
leaving the radiation $\psi_{e,m}^h$ and the memory
unchanged. We thus recover the corner transformations
of section~\ref{sec:bf-corner}, now acting on the
dressed scalars. 

Since the shifts generated by $Q_e[\epsilon]$ and $Q_m[\eta]$
preserve both fluxes,
$[Q_e[\epsilon],Q_m[\eta]]=0$. The central extension
\eqref{eq:maxwell-real-charge-algebra} instead appears in the
commutator with a generator changing the early fluxes,
\begin{equation}
 [Q_e[\epsilon]+Q_m[\eta],\cQ_{\boldsymbol{\zeta}}]
 =\frac{i}{2\pi}\oint_{S_-}
 (\eta\,\dd_S\zeta_1^{(e)}-\epsilon\,\dd_S\zeta_1^{(m)})\,\unit .
\label{eq:scri-anomaly}
\end{equation}
Here $\cQ_{\boldsymbol{\zeta}}$ is the full generator, including
the corner contribution
\[
 \frac{1}{2\pi}\oint_{S_-}
 (\widehat\varphi\,\dd_S\zeta_1^{(e)}
 -\varphi\,\dd_S\zeta_1^{(m)})
\]
in addition to \eqref{eq:maxwell-real-charges}. Thus the central
extension survives in the algebra including memory-changing
transformations, although the two asymptotic charges commute.

The commutativity of the electric and magnetic asymptotic
charges relies on taking $\epsilon$ and $\eta$ to be
smooth, globally defined functions on $S_-$, so that
$\oint_{S_-}\dd_S\epsilon\wedge\dd_S\eta=0$.
Singular or multivalued gauge parameters can instead
give rise to a nonvanishing central extension
\cite{FreidelPranzetti:2018,HosseinzadehSerajSheikhJabbari:2018}. These transformations
lie outside the phase space considered here.
We have thus identified the normalized fusion product in the
asymptotic Weyl algebra. This argument does not establish a strong
operator limit of the finite-radius defects or of their products.
We will use the asymptotic operators constructed
here to discuss the invertibility of defects at null infinity.

\subsection{Invertibility of defects at null infinity}
\label{sec:bf-asymptotic-invertibility}

The fusion product in \eqref{eq:scri-fusion} is invertible.
We now ask under which conditions a non-invertible defect
can act unitarily on the asymptotic degrees of freedom.
This phenomenon has recently been shown to occur in
axion electrodynamics \cite{BrennanEtAl:2026}.
Here we investigate it from the point of view of the SymTFT.
As above, we take $\Sigma_3$ to be a ball with boundary
$S\simeq S^2$ and no charged insertions. The total electric
and magnetic fluxes vanish, but the memory on $S_-$ need not
vanish. The SymTFT determines which contributions to the
fusion of a defect with its reverse can survive in this
geometry. To decide whether the defect acts as an invertible
asymptotic symmetry, we must also determine how it acts on
the charges and states of the asymptotic theory.

\paragraph{Gauging and invertibility.}
Suppose that a finite symmetry is gauged on the symmetry
boundary $\Bsym$. Denote by $\cG$ the group of residual gauge
transformations on the slice after imposing the conditions
on $\Gamma$ and $S$. For a one-form symmetry, with the
boundary gauge field fixed, the corresponding symmetry
surfaces are closed and can be contracted inside the ball.
For a zero-form symmetry, on the other hand, a constant
gauge transformation acts on the entire slice and remains
a gauge redundancy if the gauge field is free on $S$.
If the boundary gauge field is fixed together with its
trivialization, this transformation acts instead as a global
symmetry. The construction of categorical symmetries by subgroup
gauging, including coset non-invertible symmetries, has
been studied in \cite{BartschEtAl:2022,HsinKobayashiZhang:2024}.

Let $\mathsf w$ be a codimension-one parent defect which
is invertible before gauging and acts on the reduced BF
phase space as $x\mapsto gx+f$. Here $g$ is a linear
transformation preserving the symplectic pairing $\omega$,
such as an electromagnetic duality rotation, and $f$ is a
shift generated by the enhanced charges. We require this
action to preserve the Maxwell and junction conditions.
For crossing the parent defect to be compatible with gauging,
the defect must map gauge transformations to gauge
transformations. This requires $\mathsf w$ to belong to
the normalizer of $\cG$, i.e.
\begin{equation}
 \boxed{\quad \mathsf w^{-1}\cG\,\mathsf w=\cG .\quad}
 \label{eq:bf-asymptotic-normalizer}
\end{equation}
For the affine transformations considered here, this is
the criterion for the parent action to descend to a single
invertible transformation of the full gauge-invariant Weyl
algebra. Indeed, gauge-invariant Weyl operators are obtained
by summing over the action of $\cG$. If the condition fails,
the different terms in the sum give in general inequivalent
transformations.

Equation \eqref{eq:bf-asymptotic-normalizer} is a necessary
condition for this single action on the full algebra, but
it does not by itself establish the existence of a unitary
operator on the asymptotic Hilbert space. One must check
that the transformation preserves the asymptotic phase
space and is unitarily implemented in the chosen quantum
representation, including the memory sectors. Conversely,
if only a subset of the asymptotic states and observables
is retained, the different transformations may act identically
on that subset.

\paragraph{Gauged charge conjugation.}
As an example, gauge charge conjugation of Maxwell theory,
so that the physical gauge group is $O(2)$
\cite{HeidenreichEtAl:2021,HsinKobayashiZhang:2024}. If the $\bZ_2$
gauge field is free on $S$, charge conjugation exchanges
$\cU_{\boldsymbol{\zeta}}$ and $\cU_{-\boldsymbol{\zeta}}$.
The gauge-invariant orbit sum and its fusion are, with an
unnormalized sum \cite{HofmanVitouladitis:2025},
\begin{equation}
 \begin{aligned}
 \cD_{\boldsymbol{\zeta}}&=\cU_{\boldsymbol{\zeta}}+
                          \cU_{-\boldsymbol{\zeta}},\\
 \cD_{\boldsymbol{\zeta}}^\dagger\cD_{\boldsymbol{\zeta}}
 &=2\unit+\cD_{2\boldsymbol{\zeta}} .
 \end{aligned}
 \label{eq:bf-asymptotic-orbit-fusion}
\end{equation}
For smearings supported in the interior of $\Sigma_3$, the symplectic
pairing of the corresponding shifts is
$\omega(\boldsymbol{\zeta},\boldsymbol{\zeta}')=-K_{\Sigma_3}(f,h)$
in the notation of \eqref{eq:bf-pairing}, with
$f=(\dd\zeta_1^{(e)},\dd\zeta_1^{(m)})$ and similarly for $h$ with primed smearings.
Using the fusion relations, we compute the commutator of
this fusion product with another gauge-invariant operator
$\cD_{\boldsymbol{\zeta}'}$,
\begin{equation}
 [\cD_{\boldsymbol{\zeta}}^\dagger\cD_{\boldsymbol{\zeta}},
  \cD_{\boldsymbol{\zeta}'}]
 =2i\sin\omega(\boldsymbol{\zeta},\boldsymbol{\zeta}')
 \left(
 \cD_{2\boldsymbol{\zeta}+\boldsymbol{\zeta}'}
 -\cD_{2\boldsymbol{\zeta}-\boldsymbol{\zeta}'}
 \right).
 \label{eq:wall-obstruction}
\end{equation}
This commutator is generically nonzero when the two smearings
generate transformations of the propagating Maxwell fields.
They can be chosen to have support in the interior of
$\Sigma_3$, without involving the corner fields.
If the defect were a unitary transformation of the Maxwell
fields times a defect of an independent TFT, its fusion with
its adjoint would commute with all Maxwell observables.
Equation \eqref{eq:wall-obstruction} excludes this possibility,
even in the sector with vanishing electric and magnetic memory.

At null infinity, charge conjugation reverses both fluxes
in \eqref{eq:scri-fusion}. The gauge-invariant orbit sum thus
pairs the operators with parameters $(\epsilon,\eta)$ and
$(-\epsilon,-\eta)$. On a charge-conjugation-invariant representation of
the memory sectors, the resulting defect is
$\cD_{\rm soft}=2\cos(Q_e[\epsilon]+Q_m[\eta])$.
Its fusion with the orientation-reversed defect gives
\begin{equation}
 \cD_{\rm soft}^\dagger\cD_{\rm soft}
 =4\cos^2\!\big(Q_e[\epsilon]+Q_m[\eta]\big).
 \label{eq:bf-memory-orbit-fusion}
\end{equation}
In the zero-memory sector, $\cD_{\rm soft}/2=\unit$. It instead vanishes in memory sectors
with $Q_e[\epsilon]+Q_m[\eta]=\pi/2+n\pi$, $n\in\bZ$.
On the full space of memories, the fusion product is
not generally proportional to the identity.

To see its action on the extended asymptotic algebra,
consider $\cU_{\boldsymbol{\zeta}'}=\exp(i\cQ_{\boldsymbol{\zeta}'})$,
where $\cQ_{\boldsymbol{\zeta}'}$ includes the corner term and
generates a memory translation, as in \eqref{eq:scri-anomaly}.
The gauge-invariant combination is
$\cU_{\boldsymbol{\zeta}'}+\cU_{-\boldsymbol{\zeta}'}$.
Its two terms shift the argument of the cosine in
\eqref{eq:bf-memory-orbit-fusion} by opposite amounts, given
by the integral in \eqref{eq:scri-anomaly}. For generic
translations the shifted cosine squared differs from the
original one, and the two terms connect distinct memory
configurations. Thus the fusion product does not in general
commute with this gauge-invariant combination, provided the
memory translations are represented on the Hilbert space.
At fixed memory the orbit sum acts by a scalar on the
radiative states.
If instead the $\bZ_2$ gauge field is fixed on $S$ with its
trivialization, the two operators
$e^{\pm i(Q_e[\epsilon]+Q_m[\eta])}$ are separately gauge
invariant and invertible.

\paragraph{Axion electrodynamics.}
For comparison, the rational axial defects of axion--Maxwell
theory \cite{Choi:2022jqy,Cordova:2022ieu,BrennanEtAl:2026}
involve a one-form gauging. With the boundary gauge field fixed,
the condensation surfaces contract on the ball. The projection
in the fusion rule depends on the total quantized magnetic flux,
which vanishes here, and not on its angular distribution.
With a compatible continuation of the defect along the boundary,
the remaining three-dimensional TFT decouples and has one state
on $S^2$. The axial shift can then act invertibly on the dynamical
fields, including configurations with nonzero magnetic memory.
In contrast to gauged charge conjugation, the one-form gauging
does not identify distinct smooth memory configurations in this
sector. This explains the different behaviour of the two
examples at the level of the SymTFT. The implementation of the
axial shift on the interacting asymptotic Hilbert space still
requires the corresponding dynamical analysis; we do not
establish its full quantum limit here. For a complementary discussion of soft theorems
associated with non-invertible symmetries in axion
electrodynamics, see \cite{BereanDutcherCastetParraMartinez:2026}.

\paragraph{Intrinsic non-invertibility.}
A defect which cannot be made invertible by changing the global
form of the theory need not have an invertible parent wall
$\mathsf w$. Nevertheless, there is a geometric test for simple
topological defects $\cD$ of finite unitary symmetries in four
dimensions. We assume reflection positivity, no nontrivial
topological point operators in the symmetry sector, and that
the defect can be deformed up to the boundary of the ball.
After inserting $\cD$ on $\Sigma_3$, let it continue just
inside $S$ in time. This construction maps states satisfying the original
boundary condition on $S$ to states satisfying the
boundary condition obtained by fusing $\cD$ with it.
To compute the norm of the resulting state, we glue
the defect configuration to its orientation-reversed
copy along $S$. The two configurations form a closed
defect on $S^3$, with no operator insertions inside.
Since $\cD$ is topological, the sphere can be contracted
to a point, giving an overall numerical factor, independent
of the state. By reflection positivity this factor is
positive for a nonzero defect state. We can therefore
normalize the map so that it preserves the norm of every
state, i.e.\ it defines an isometry
\cite{BartschGaiSchaferNameki:2026}.

To check whether the map reaches all states in the new Hilbert
space, we shrink the part of the defect supported on
$S^2\times\bR$ towards the centre of the ball. This gives a
topological line, denoted by $\cD(S^2)$
\cite{PutrovRadhakrishnan:2026}. In general it is a sum of
simple topological lines. The identity line occurs once for
a simple defect, and its sector is the image of the normalized
map. The other lines can give additional sectors of states
with those lines inserted through $\Sigma_3$. Thus
\begin{equation}
 \boxed{\quad \cD(S^2)=\unit \quad}
 \label{eq:bf-asymptotic-spherical-reduction}
\end{equation}
is sufficient for the normalized map between the two
finite-radius Hilbert spaces to be unitary. If nontrivial
lines occur, one must check whether the boundary condition
and the spectrum of states admit the corresponding charged
sectors. To obtain a unitary symmetry on the original Hilbert
space, the defect must also admit a compatible identification
with the original boundary condition on $S$.

The topological lines that necessarily appear in the spherical
reduction can in some cases be read directly from the SymTFT.
Suppose its topological lines form $\mathrm{Rep}(G)$, the
representations of a finite group $G$, and the symmetry boundary
has lines in $\mathrm{Rep}(\cG)$ for a subgroup $\cG\subset G$.
We assume the bosonic finite symmetry setting in which the
boundary restriction is the restriction of representations to
$\cG$. Here $\cG$ is the full subgroup specified by the symmetry
boundary, before imposing the conditions on $S$. Classes of
codimension-one defects related by condensation are labelled by
double cosets $\cG\mathsf w\cG$, with $\mathsf w\in G$ now a
representative of a class, not necessarily an invertible defect.
The number of distinct images of $\mathsf w\cG$ under left
multiplication by $\cG$ is
\begin{equation}
 [\cG:\cG\cap\mathsf w\cG\mathsf w^{-1}].
\end{equation}
Decomposing the permutation representation on these images
into irreducible representations of $\cG$ determines the
topological lines that necessarily appear in $\cD(S^2)$ for
every simple defect in the same double coset. A minimal
representative is one for which these are precisely the lines
in its spherical reduction. The permutation representation
is trivial and one-dimensional if and only if
\eqref{eq:bf-asymptotic-normalizer} holds for the full subgroup.
Thus, for a minimal representative, we recover the normalizer
condition without requiring an invertible parent defect.
Other representatives can contain extra lines, and the
conditions on $S$ determine which of the corresponding sectors
are admitted. This argument concerns finite symmetries, rather
than a classification of defects of the continuous real BF theory.

\paragraph{Electromagnetic duality.}
We can illustrate the distinction between intrinsic and
asymptotic non-invertibility within Maxwell theory itself.
At $\tau=3i$ the rational transformation
\[
 g=G_3 S=\begin{pmatrix}0&-3\\1/3&0\end{pmatrix}
\]
fixes the coupling and defines a duality defect of the type
discussed in section~\ref{sec:maxwell-duality}. It is intrinsically
non-invertible with respect to finite changes of the charge
lattice: an invariant self-dual lattice commensurable with the
original one would require $3$ to be a sum of two rational
squares, which is impossible \cite{SunZheng:2023}.
Its fusion with its reverse contains a condensation of
one-form symmetry surfaces \cite{Choi:2021kmx,Cordova:2023ent}.
In the electromagnetic symmetry sector these surfaces contract
on the ball without charged insertions, and the spherical
reduction leaves only the identity line. The obstruction in
the fusion rules of the defect therefore does not imply an
obstruction to unitarity on the neutral states.

We must still check its action on the asymptotic charges. Across the defect the early fluxes transform as
$(\widehat b_R,b_R)=(-3b_L,\widehat b_L/3)$. Since
\[
 \epsilon\,\widehat b_L-\eta\,b_L
 =\frac{\eta}{3}\,\widehat b_R+3\epsilon\,b_R,
\]
\eqref{eq:scri-generators} gives the candidate crossing relation
at null infinity,
\begin{equation}
 \cD_g\,e^{i(Q_e[\epsilon]+Q_m[\eta])}
 =e^{i(Q_e[\eta/3]+Q_m[-3\epsilon])}\,\cD_g .
\end{equation}
This transformation preserves the vanishing total fluxes and
rotates the scalars introduced above as
\[
 (\psi_e,\psi_m)\mapsto(-\psi_m,\psi_e).
\]
The same rotation acts on their early values and on the
zero-memory radiation $\psi_{e,m}^h$. It preserves the
radiative symplectic form and has a canonical action on the
conjugate memory variables in \eqref{eq:scri-dressed}.
In the zero-memory photon Fock representation the rotation
acts by opposite phases on the two helicities and is unitary.
The duality transformation is also unitarily implemented
on the memory sectors, provided the measure on these
sectors is invariant under it. In this representation the rotation can be implemented
unitarily on the memory wave functions as well.
The measure is not selected by the SymTFT. This gives a
unitary implementation of the induced Maxwell transformation
in a specified representation. One must also check that the defect preserves the
junction conditions and acts unitarily on the
asymptotic Hilbert space.

Thus the SymTFT criteria determine whether there is an
obstruction from gauging or from the lines that remain upon
shrinking a topological defect on $S$. They do not determine
the full action on asymptotic states. One must separately
check the boundary conditions, which charged sectors occur,
and the action of the defect on the asymptotic charges and
the Hilbert space representing them. Intrinsic non-invertibility
and non-invertibility on asymptotic states need not coincide.

\Needspace{10\baselineskip}
\section{Conclusions}
\label{sec:conclusions}

In this paper we have investigated how higher gauging
can give rise to symmetry enhancement.
While ordinary higher-form symmetry operators act
on extended objects, we have shown how their condensation
can be used to construct symmetry operators acting
on local fields.
In Maxwell theory, the enhanced symmetry operators
are obtained by half-space higher gauging, exploiting
the freedom in the choice of boundary conditions of the
higher-form gauge fields.
The SymTFT provides a natural description of this
construction in terms of flat higher gauging: the
operators arise from the fusion of condensation defects
with different phase dressing insertions in the gauging
procedure.
The mixed anomaly of the higher-form symmetries
is responsible for the central extension of the
enhanced symmetry algebra. The fusion rule \eqref{eq:intro-main-result}
illustrates how symmetry enhancement can emerge from
higher gauging. By modifying charge conjugation through
a phase dressing insertion in the gauging procedure,
we obtain condensation defects whose fusion generates
continuous shifts of the conserved currents.

This perspective also provides a connection between
higher gauging and asymptotic symmetries.
By allowing the spatial slice to have a boundary,
we have also constructed both electric and magnetic corner
symmetries and recovered the asymptotic symmetry
operators from the fusion of condensation defects
in the representations considered here.
We have also seen how the SymTFT can identify topological
obstructions to non-invertible defects acting unitarily
on asymptotic states. Whether they do so also depends
on the asymptotic phase space and its quantization.

Several questions remain open.
A natural next step is to extend our construction
to non-Abelian SymTFTs and investigate the emergence
of more general infinite-dimensional symmetry algebras.
Another interesting direction is to understand the
interplay between symmetry enhancement, the global
structure of the theory and its spectrum of extended
operators. In particular, how much of the enhanced
symmetry survives in the presence of charged objects
and interactions?
More broadly, our results suggest that the SymTFT
may provide a useful framework for understanding
infinite-dimensional symmetries and their realization
on asymptotic states.

\Needspace{4\baselineskip}
\subsection*{Acknowledgments}
\noindent We thank Daniel Brennan, Federico Bonetti, Luigi Tizzano, Stathis Vitouladitis for useful discussions. At various stages of this project we made use of the AI systems GPT Sol, 6.2 and ASTRA 6.2 and 6.3 (OpenAI) and Claude Opus 5.6 and Fable 5.2 (Anthropic): in navigating the literature, in the derivation of the asymptotic charges at null infinity and in checking the other explicit calculations. The authors have independently checked the identities derived with the help of AI, and take full responsibility for the content of the paper. This work was supported in part by the Italian MUR Departments of Excellence grant
2023-2027 “Quantum Frontiers”. The work of FA and ND is partially supported by the Italian MUR FIS3 grant ``Topological calculus for quantum fields, strings and gravity" (TOPHOLOGR) FIS-2024-04390, and FA is partially supported by the University of Padua under the 2023 STARS Grants@Unipd programme (GENSYMSTR – Generalized Symmetries from Strings and Branes). 
\label{sec:acknowledgments}

\ifreviewred
\begingroup
\setlength{\emergencystretch}{3em}
\appendix


\Needspace{8\baselineskip}
\bibliographystyle{ytphys}
\small 
\bibliography{ref}
\endgroup

\end{document}